\documentclass[11pt]{article}
\usepackage[a4paper,margin=1in]{geometry}
\usepackage{mathptmx}
\usepackage{amsmath,amssymb,amsthm,graphicx,array,url}
\usepackage[round]{natbib}
\usepackage{titlesec}
\usepackage[labelsep=period,font=small,skip=4pt]{caption}
\usepackage[colorlinks=true,linkcolor=black,citecolor=black,urlcolor=black]{hyperref}
\hypersetup{pdftitle={On a two-way TRIP: triply robust interaction estimation with proxies for panel data},pdfauthor={Eric J. Tchetgen Tchetgen}}
\titleformat{\section}{\normalfont\large\bfseries}{\thesection}{0.6em}{}
\titlespacing*{\section}{0pt}{14pt plus 2pt minus 2pt}{7pt}
\titleformat{\subsection}{\normalfont\normalsize\bfseries}{\thesubsection}{0.6em}{}
\titlespacing*{\subsection}{0pt}{9pt plus 2pt minus 1pt}{5pt}
\titleformat{\paragraph}[runin]{\normalfont\itshape}{}{0pt}{}
\newtheoremstyle{trip}{6pt}{6pt}{\itshape}{0pt}{\bfseries}{.}{0.5em}{}
\theoremstyle{trip}
\newtheorem{proposition}{Proposition}
\newtheorem{theorem}{Theorem}
\newtheorem{lemma}{Lemma}
\newtheorem{corollary}{Corollary}
\newtheorem{assumption}{Assumption}
\def\T{{ \mathrm{\scriptscriptstyle T} }}
\newcommand{\cM}{\mathcal M}
\newcommand{\cO}{\mathcal O}
\newcommand{\cC}{\mathcal C}
\newcommand{\cT}{\mathcal T}
\newcommand{\indep}{\perp\!\!\!\perp}
\newcommand{\E}{E}
\begin{document}
\begin{center}
{\Large On a two-way TRIP: triply robust interaction estimation with proxies for panel data\par}
\vskip 12pt
{\normalsize Eric J. Tchetgen Tchetgen\par}
\vskip 4pt
{\small\itshape Department of Statistics and Data Science, The Wharton School, University of Pennsylvania,\\ Philadelphia, Pennsylvania 19104, U.S.A.\par}
{\small\texttt{etchetgen@gmail.com}\par}
\end{center}
\vskip 6pt
\begin{abstract}
\noindent We show that a large class of existing estimators for panel data, including synthetic control (Abadie, Diamond and Hainmueller, \citeyear{abadie2010}), synthetic difference-in-differences (Arkhangelsky, Athey, Hirshberg, Imbens and Wager, \citeyear{ark2021}), the doubly robust proximal synthetic control estimator of Qiu, Shi, Miao, Dobriban and Tchetgen Tchetgen (\citeyear{qiu}) and the triply robust panel estimator of Athey, Imbens, Qu and Viviano (\citeyear{trop}), is of the form of a multiply robust estimating equation due to Vansteelandt, VanderWeele, Tchetgen Tchetgen and Robins (\citeyear{vvtr}) for an additive interaction between two independent binary exposures, with specific unit and time weights in place of exposure odds. Among estimators of this form we propose TRIP, a triply robust interaction estimator with proxies, under the nonparametric panel model of Athey and Imbens (\citeyear{ai2025}). The outcomes of the same unit in other periods, and of other units in the same period, serve as proxies for latent unit and time components, and the weights and outcome models are estimated from them with cross-fitting. The estimator is triply robust when units and periods are both many and doubly robust when only one dimension is large. We derive its limiting distribution and a single variance estimator for these cases. With many units and a fixed number of periods, weights that balance earlier outcomes do not in general balance the latent component; we show that weights constructed from two sets of proxies can. Simulations and a study of school openings during the COVID-19 pandemic illustrate its finite-sample performance.
\end{abstract}
{\small\noindent\textit{Keywords:} difference-in-differences; interaction; multiple robustness; panel data; proximal causal inference; synthetic control.\par}
\vskip 6pt

\section{Introduction}\label{sec:intro}

Panel data are widely used to estimate the effect of an intervention that some units receive from a known date onwards. The main methods differ in how they construct the untreated outcomes of the treated units. Difference-in-differences assumes that, on average, treated and untreated units would have changed by the same amount. Synthetic control reproduces the path of a treated unit by a weighted average of untreated units \citep{abadie2010}, and synthetic difference-in-differences weights periods as well as units \citep{ark2021}. Most recently, \citet{trop} combined unit weights, time weights and a low-rank outcome model. They showed that the bias of the resulting estimator is bounded by a product of three terms, the imbalance left by each set of weights and the error of the outcome model, and called this property triple robustness.

In all of these methods treatment is the product of two binary factors, membership of the treated group and observation after the date. The average effect on the treated cells is therefore the additive interaction between the two factors, provided that they do not interact in the untreated outcome. Difference-in-differences makes this assumption outright \citep{meyer1995,angrist2009}; the other methods make it given latent unit and time components.

This paper uses the connection to relate panel estimators to the semiparametric theory of additive interactions. For independent data, \citet{vvtr} derived a multiply robust estimating equation for such an interaction. We show that each of the estimators above has the form of its solution, with the cells of the panel as the observations and the unit and time weights in place of the odds of the two exposures, and we call estimators of this form triply robust interaction estimators. Neither ingredient is new: that the parameter is an interaction is standard, and the bound on the bias is due to \citet{trop}, whose estimator, developed independently, is the member of the class with a low-rank outcome model and kernel weights. The correspondence is one of form, since the cells of a panel are dependent and the exposures depend on latent variables; thus what it contributes is an account, without a factor model, of where the product form of the bias comes from and of what the weights must balance.

Our main proposal is TRIP, a member of this class for the nonparametric model of \citet{ai2025}, in which the untreated outcome is an unrestricted function of a latent unit component, a latent time component and noise. The outcomes of a unit in other periods are proxies for its component, as in the proxy controls of \citet{deaner} and \citet{ikm}, and the outcomes of other units in the same period are proxies for the time component, as in proximal synthetic control \citep{shi,qiu}. Each of these methods uses one direction; TRIP uses both. It sets aside blocks of periods and groups of untreated units as proxies, estimates the unit weights, the time weights and the outcome model from them, and averages the estimate over the assignments of units and blocks to their roles. By default the weights are functions of one proxy and balance a second, so that no weight is a function of the outcomes that it is required to balance; a direction with too few units or periods for such weights uses weights of the kind employed in synthetic difference-in-differences. \citet{trop} list the integration of their estimator with ``proxy-variable strategies'' among the questions that their paper leaves open, and TRIP provides one answer.

Three sets of results are new. First, when units and periods are both many, TRIP is consistent if any one of its three nuisance functions is correctly specified, and in this sense it is triply robust; when only one dimension is large, it is consistent if either the weights of that dimension or the outcome model is correct, whatever weights are used in the other. By comparison, the results of \citet{ark2021} require both dimensions to be large and a linear factor model, and \citet{trop} bound the bias for fixed weights. Second, we derive the limiting distribution of TRIP in each of the three limits and give one variance estimator that serves all of them, so that the confidence interval does not require knowing which nuisance function is correct or which dimension is large.

Third, we study panels with many units and few periods, which are common in applications. Balancing earlier outcomes is then not the same as balancing the latent component, because the earlier outcomes of a unit measure its component with noise that does not average out as the number of units increases. We show that, when the noise has a positive density, weights that balance the distribution of the earlier outcomes, as matching on them does, balance the latent component only if its distribution is the same in the two groups. \citet{fermanpinto} and \citet{ferman2021} give related results for synthetic control. The weights of TRIP are functions of one block of earlier outcomes and balance another, whose noise is independent of the first, and with informative proxies and overlap they can balance the latent component itself.

Other methods for a fixed number of periods assume a linear factor model \citep{als2013,brownbutts2025} and, in one case, a covariate whose effect on the outcome does not change over time \citep{callawaykarami2023}. TRIP does not require linearity in the unit component and can be computed from the outcomes alone.

A key advantage of TRIP is in panels with many units. In calibrated designs with strong selection, its 95\% intervals cover in 90 to 96\% of samples, against 0 to 22\% for synthetic difference-in-differences and at most 3\% for the estimator of \citet{trop}, and in a study of school openings and COVID-19 in about 1,000 U.S. counties it passes a placebo check that difference-in-differences and synthetic difference-in-differences fail. It is not uniformly better: in the benchmark designs of \citet{ark2021}, where control units are few, it performs much like synthetic difference-in-differences and the estimator of \citet{trop} is the most accurate of the three; and with weak proxies, for which we give a diagnostic statistic, or in small panels, its coverage can fall below nominal level.

Section~\ref{sec:vvtr2} reviews the multiply robust estimator of \citet{vvtr} for an additive interaction with independent data and extends it to unmeasured confounders by means of proxies. Section~\ref{sec:panel} defines the class of triply robust interaction estimators for panels, lists its members and treats the estimator of \citet{trop} and general assignment, and Section~\ref{sec:general} places the matched-units estimator of \citet{ai2025} and single proxy control in the class. Section~\ref{sec:twodir} defines TRIP, its default nuisance estimators and its assumptions. Sections~\ref{sec:consistency} and~\ref{sec:inference} give the results on consistency and on the limiting distribution, Section~\ref{sec:numerical} the numerical studies, and Section~\ref{sec:discussion} a discussion.

Appendix~\ref{app:proofs} gives the proofs of Theorems~\ref{th:NT} to~\ref{thm:clt} and of Proposition~\ref{pr:onedim}, Appendix~\ref{app:penalized} the proof of Proposition~\ref{prop:ridge} on the penalties, Appendix~\ref{app:anyweights} the proofs of Proposition~\ref{prop:anyweights} and of Theorem~\ref{thm:cf}, and Appendix~\ref{app:fallback} the results for the fallback weights. Appendix~\ref{sec:scores} describes the computation of the unit proxies, Appendix~\ref{sec:earlier} gives the proof of Proposition~\ref{prop:earlier}, Appendix~\ref{sec:cfsim} the designs of the simulations, and Appendix~\ref{sec:schools} the details of the application.

\section{Multiply robust estimation of an additive interaction}\label{sec:vvtr2}

This section concerns independent observations and follows the notation of \citet{vvtr}. In this section only, the subscripts 1 and 2 refer to the two exposures, and $q_j$, $h$, $g$, $V_j$ and $L_j$ have the meanings given here; from Section~\ref{sec:panel} onwards these letters are used for panels as defined there.

\subsection{Measured covariates}

\citet{vvtr} observe independent copies of an outcome $Y$, two exposures $A=(A_1,A_2)$ and covariates $X$. They ask whether the effect of one exposure, on the additive scale, depends on the level of the other. Their model is
\begin{equation}\label{eq:modelA}
\E(Y\mid A,X)=q_3(A,X;\tau)+q_1(X,A_1)+q_2(X,A_2)+h(X),\qquad q_1(X,0)=q_2(X,0)=0.
\end{equation}
Here $q_3$ encodes the interaction and vanishes when either exposure is at its reference level. The main effects $q_1$ and $q_2$, the function $h$ and the law of $(A,X)$ are unrestricted. For two binary exposures and a constant interaction, $q_3=\tau A_1A_2$.

By Theorem 1 of \citet{vvtr}, every regular asymptotically linear estimator of $\tau$ in this semiparametric model has an influence function of the form $d(A,X)\{Y-\E(Y\mid A,X)\}$, where $\E\{d\mid A_1,X\}=\E\{d\mid A_2,X\}=0$. When the exposures are conditionally independent given $X$, they show that these functions are
\begin{equation}\label{eq:vvtr}
\bigl[d(A,X)-\E\{d\mid A_1,X\}-\E\{d\mid A_2,X\}+\E\{d\mid X\}\bigr]\,\{Y-q_3(A,X;\tau)-\tilde m(A,X)\},
\end{equation}
with $d$ an arbitrary function, the conditional expectations taken under the true law of the exposures and $\tilde m$ the true $q_1+q_2+h$. Expression (\ref{eq:vvtr}) is thus the generic form of an influence function for $\tau$. In an estimating function the unknown quantities are replaced by working models: the index function $d$ is chosen by the analyst, the conditional expectations are taken under working models for $f(A_1\mid X)$ and $f(A_2\mid X)$, and $\tilde m$ is a working model for $q_1+q_2+h$. For binary exposures with working propensities $p_1(X)$ and $p_2(X)$, and $d=d^\dagger(X)A_1A_2$, the bracket is $d^\dagger(X)\{A_1-p_1(X)\}\{A_2-p_2(X)\}$, and the estimator $\hat\tau$ solves
\begin{equation}\label{eq:vvtr13}
0=\sum_cd^\dagger(X_c)\{A_{c1}-p_1(X_c)\}\{A_{c2}-p_2(X_c)\}\{Y_c-\tau A_{c1}A_{c2}-\tilde m_c\},
\end{equation}
where $c$ indexes observations. \citet{vvtr} show that $\hat\tau$ is consistent and asymptotically normal if one of the following holds:
(a) the models for $f(A_1\mid X)$ and $f(A_2\mid X)$ are both correct; (b) the models for $q_1$, $q_2$ and $h$ are all correct; (c) the models for $f(A_1\mid X)$ and $q_1$ are correct; (d) the models for $f(A_2\mid X)$ and $q_2$ are correct. The estimating equation is thus multiply robust, and more specifically quadruply robust.
For (c), an error in $h+q_2$ is a function of $(X,A_2)$, and $A_1-p_1(X)$ has mean zero given $(X,A_2)$ at the true $p_1$; (d) is symmetric. A sandwich variance estimator is valid under the union of the four conditions.

Two features of the theory matter for panels. First, when the law of the exposures given the covariates is known, as in a designed study, (a) holds by construction and no outcome model is needed. Second, when the exposures are dependent given $X$, the bracket in (\ref{eq:vvtr}) is replaced by a function that does not factor into a term for each exposure \citep[Section~4]{vvtr}.

\subsection{Unmeasured confounders}\label{sec:unmeasured}

The weights of (\ref{eq:vvtr13}) also protect against confounders that are not measured. Conditions (a) to (d) do not show this, because they are stated for models of observed variables. This subsection gives the general statement, with its proof and its consequences.

Let $L_j=(A_j,U_j,V_j)$ for $j=1,2$, where $U_j$ is not observed and $V_j$ is observed, and suppose that $L_1$ and $L_2$ are independent given $X$, written $L_1\indep L_2\mid X$. The working propensity $p_j$ may depend on $(X,V_j)$. Let $w_j=p_j/(1-p_j)$ be the corresponding odds and take $d^\dagger=\{(1-p_1)(1-p_2)\}^{-1}$. Since $(A_j-p_j)/(1-p_j)=A_j-(1-A_j)w_j$, the estimating equation (\ref{eq:vvtr13}) is
\begin{equation}\label{eq:Rform}
0=\sum_cR_{c1}R_{c2}\,(Y_c-\tau A_{c1}A_{c2}-\tilde m_c),\qquad R_j=A_j-(1-A_j)w_j.
\end{equation}
Exposure $j$ enters only through $R_j$, which is one for the exposed and $-w_j$ for the unexposed. Because $R_jA_j=A_j$, the solution is $\hat\tau=\sum_cR_{c1}R_{c2}(Y_c-\tilde m_c)/\sum_cA_{c1}A_{c2}$. For a function $f$ of $(X,L_j)$ let
$$
\Delta_j(f)=\E(R_jf\mid X)=\E(A_jf\mid X)-\E\{(1-A_j)w_jf\mid X\}
$$
be the imbalance of $f$ between the exposed and the weighted unexposed, and call the weights of exposure $j$ calibrated if $\Delta_j(1)=0$. Let $\tilde m$ and the weights be fixed functions, or the limits of fitted ones, let $\tau$ be a constant, and let
$$
e(X,L_1,L_2)=\E(Y\mid X,L_1,L_2)-\tau A_1A_2-\tilde m
$$
be what the working model leaves. A square-integrable function of $(X,L_1,L_2)$ can always be written
\begin{equation}\label{eq:egen}
e(X,L_1,L_2)=e_1(X,L_1)+e_2(X,L_2)+\sum_{k=1}^{r_0}\sigma_k\phi_k(X,L_1)\psi_k(X,L_2),
\end{equation}
with $r_0$ possibly infinite, for instance by a singular value decomposition given $X$.

\begin{proposition}[The product rule]\label{prop:iid}
Suppose that $L_1$ and $L_2$ are independent given $X$, that $R_1R_2$, $Y$ and $\tilde m$ have finite second moments, that (\ref{eq:egen}) converges in mean square and that $\E(A_1A_2)>0$. Then $\hat\tau$ converges in probability to
$$
\tau+\frac{\E\{\Delta_1(e_1)\Delta_2(1)+\Delta_1(1)\Delta_2(e_2)+\sum_{k=1}^{r_0}\sigma_k\Delta_1(\phi_k)\Delta_2(\psi_k)\}}{\E(A_1A_2)}.
$$
If the weights of both exposures are calibrated, the terms in $e_1$ and $e_2$ vanish, and the bias is zero if, for each $k$, $\Delta_1(\phi_k)=0$ or $\Delta_2(\psi_k)=0$ with probability one.
\end{proposition}

\paragraph{Proof.} By the law of large numbers, $\hat\tau$ converges in probability to $\E\{R_1R_2(Y-\tilde m)\}/\E(A_1A_2)$. Since $R_1R_2$ is a function of $(X,L_1,L_2)$ and $R_1R_2A_1A_2=A_1A_2$, the numerator is $\tau\E(A_1A_2)+\E(R_1R_2\,e)$. For a function $f_1$ of $(X,L_1)$ and a function $f_2$ of $(X,L_2)$, the conditional independence gives $\E(R_1f_1R_2f_2\mid X)=\Delta_1(f_1)\Delta_2(f_2)$. Apply this to each term of (\ref{eq:egen}), with $f_2=1$ for the first and $f_1=1$ for the second, and take the expectation over $X$. The sum and the expectation may be exchanged by the Cauchy--Schwarz inequality and the convergence in mean square.

\paragraph{Unmeasured confounding of product form.} Suppose now that
\begin{equation}\label{eq:modelU}
\E(Y\mid A,X,U,V)=\tau A_1A_2+q_1(X,A_1,U_1)+q_2(X,A_2,U_2)+h(X)+g(X,U_1,U_2),
\end{equation}
so that $U_j$ confounds exposure $j$ and may modify its main effect. Write $g=g_1(X,U_1)+g_2(X,U_2)+\sum_k\sigma_k\phi_k(X,U_1)\psi_k(X,U_2)$ as in (\ref{eq:egen}). A working model cannot depend on $U_j$. Let $\tilde m=\tilde q_1(X,A_1)+\tilde q_2(X,A_2)+\tilde h(X)$ be any working model of this form. Then $e=g+(q_1-\tilde q_1)+(q_2-\tilde q_2)+(h-\tilde h)$. The errors of the main effects are functions of the variables of one exposure, and so join the additive terms of (\ref{eq:egen}): $e_1=g_1+q_1-\tilde q_1+h-\tilde h$ and $e_2=g_2+q_2-\tilde q_2$, with $\phi_k$ and $\psi_k$ as in the decomposition of $g$. With calibrated weights Proposition~\ref{prop:iid} then shows that neither the main effects nor $g_1$ and $g_2$ cause bias, whatever the working model. Consider first the observed odds $w_j=\pi_j/(1-\pi_j)$, which are calibrated and are the weights of an analysis that ignores the confounders. Then
$$
\Delta_j(f)=\frac{\mathrm{cov}(A_j,f\mid X)}{1-\pi_j}=\pi_j\{\E(f\mid A_j=1,X)-\E(f\mid A_j=0,X)\}.
$$
Let $\bar g(a_1,a_2,X)=\E(g\mid A_1=a_1,A_2=a_2,X)$ be the part of the observed mean that is due to the confounders, and $\iota(X)=\bar g(1,1,X)-\bar g(1,0,X)-\bar g(0,1,X)+\bar g(0,0,X)$ its interaction contrast. The main effects do not enter this contrast, since by the independence $\E\{q_1(X,A_1,U_1)\mid A,X\}$ depends on $A_1$ alone, and likewise for $q_2$. By the independence, $\E(\phi_k\psi_k\mid A,X)=\E(\phi_k\mid A_1,X)\E(\psi_k\mid A_2,X)$, so that $\sum_k\sigma_k\Delta_1(\phi_k)\Delta_2(\psi_k)=\pi_1\pi_2\,\iota(X)$ and
$$
\hat\tau\to\tau+\frac{\E\{\pi_1\pi_2\,\iota(X)\}}{\E(\pi_1\pi_2)}
$$
in probability. Two known results follow. If the confounders do not interact, $r_0=0$, then $\iota=0$ and the interaction is unconfounded although each main effect is confounded; this is Corollary 1C of \citet{vmc2012}, who take binary confounders. More generally the interaction given $X$ is unconfounded if and only if $\iota(X)=0$, that is, if and only if $\bar g$ is additive in the two exposures, which is the condition that Theorem 1 of \citet{ttvw2012} shows to be necessary and sufficient, without the independence assumed here. When the confounders interact, the bias is a sum of products of the association of $A_1$ with $\phi_k(X,U_1)$ and of $A_2$ with $\psi_k(X,U_2)$.

\paragraph{What the weights add.} The observed odds are one choice of weights. Proposition~\ref{prop:iid} holds for any weights, and the condition $\Delta_1(\phi_k)=0$ concerns the weights of the first exposure alone. The odds given the confounder, $w_1^*=\mathrm{pr}(A_1=1\mid X,U_1)/\mathrm{pr}(A_1=0\mid X,U_1)$, satisfy $\Delta_1(f)=0$ for every function $f$ of $(X,U_1)$. They cannot be computed, but weights that are built from measured proxies of $U_1$ can stand in their place. Let $V_1=(Z_1,W_1)$ consist of two proxies, let the weights be a function $w_1(Z_1,X)$ of the first, and suppose that $0<\mathrm{pr}(A_1=1\mid X,U_1)<1$.

\begin{proposition}[Balance through proxies]\label{prop:proxybal}
(a) If $\E\{w_1(Z_1,X)\mid A_1=0,U_1,X\}=w_1^*$, then $\Delta_1(f)=0$ for every function $f$ of $(X,U_1)$. Suppose that $Z_1\indep W_1\mid(A_1,U_1,X)$, that $W_1\indep A_1\mid(U_1,X)$, and that $\E\{f(X,U_1)\mid W_1,X\}=0$ implies $f=0$ for square-integrable $f$. Then the condition holds for any square-integrable $w_1$ that solves
\begin{equation}\label{eq:qbridge}
\E\{(1-A_1)\,w_1(Z_1,X)-A_1\mid W_1,X\}=0,
\end{equation}
that is, for weights under which the unexposed match the exposed in every function of $W_1$.

(b) Suppose that $r_0$ is finite, that $\E(W_1\mid A_1,U_1,Z_1,X)=\Lambda(X)\phi(X,U_1)$ with $\phi=(\phi_1,\ldots,\phi_{r_0})^\T$ the functions of (\ref{eq:egen}) and $\Lambda(X)$ a matrix of full column rank, and that the weights balance the mean of $W_1$, $\E\{(1-A_1)w_1(Z_1,X)W_1\mid X\}=\E(A_1W_1\mid X)$. Then $\Delta_1(\phi_k)=0$ for $k=1,\ldots,r_0$.
\end{proposition}

\paragraph{Proof.} (a) Since $w_1$ is a function of $(Z_1,X)$, $\Delta_1(f)=\E[f(X,U_1)\{\mathrm{pr}(A_1=1\mid U_1,X)-\mathrm{pr}(A_1=0\mid U_1,X)\E(w_1\mid A_1=0,U_1,X)\}\mid X]$, which is zero when $\E(w_1\mid A_1=0,U_1,X)=w_1^*$. By the two independences, $W_1\indep(A_1,Z_1)\mid(U_1,X)$, so that the left side of (\ref{eq:qbridge}) equals $\E\{k(U_1,X)\mid W_1,X\}$ with $k(U_1,X)=\mathrm{pr}(A_1=0\mid U_1,X)\E(w_1\mid A_1=0,U_1,X)-\mathrm{pr}(A_1=1\mid U_1,X)$. By completeness $k=0$, which is the condition. (b) Since $R_1$ is a function of $(A_1,Z_1,X)$, $\E(R_1W_1\mid X)=\E\{R_1\E(W_1\mid A_1,U_1,Z_1,X)\mid X\}=\Lambda(X)\Delta_1(\phi)$. The balance condition makes the left side zero, and since $\Lambda(X)$ has full column rank, $\Delta_1(\phi)=0$.

By symmetry the proposition holds for the second exposure. The panel supplies the proxies without further measurement, because a confounder is shared by all the cells of a row or of a column. For the unit weights, $W_1$ is the vector of outcomes of the unit before the date, whose mean under the interactive fixed effects model is linear in the loadings, with the factors before the date as $\Lambda$, and each unit has a weight of its own. Part (b) is then the argument of \citet{abadie2010} for synthetic control, and it requires that there be at least $r_0$ periods before the date. Because the weights are fitted to the outcomes that they balance, they depend on the errors of these outcomes, which is the source of the bias found by \citet{fermanpinto}. For the time weights, $Z_2$ and $W_2$ are the outcomes in a period of two disjoint groups of untreated units, and (\ref{eq:qbridge}) defines the bridge $q$ of doubly robust proximal synthetic control \citep{qiu}. For an interaction, unlike a main effect, it is enough that the weights of one of the two exposures balance its confounder, whatever the weights of the other, provided that both are calibrated.

\paragraph{Proxies in the outcome model and in both sets of weights.} Proposition~\ref{prop:proxybal} concerns the weights of one exposure. Proximal estimators in the panel, among them the estimator proposed in Section~\ref{sec:twodir}, use proxies in three places, and the form of that use in independent data is as follows. Let $V_2=(Z_2,W_2)$, where $Z_2$ is a treatment proxy and $W_2$ an outcome proxy of $U_2$, in that $W_2$ is independent of $(A_2,Z_2)$ given $(U_2,X)$. The weights of the second exposure are a function $w_2(Z_2,X)$ of the treatment proxy. The working model is a function $\tilde m=b(W_2,A_1,V_1,X)$ of the outcome proxy, which may depend on the first exposure and its measured variables. The weights of the first exposure are a function $w_1(V_1,X)$. Let $\bar b(X,A_1,V_1,U_2)$ be the mean of $b(W_2,A_1,V_1,X)$ given $(A_1,V_1,U_2,X)$, and write what the working model leaves of $g$ as
\begin{equation}\label{eq:bridgeerr}
g(X,U_1,U_2)-\bar b(X,A_1,V_1,U_2)=e_1(X,L_1)+e_2(X,U_2)+\sum_{k=1}^{r_0}\sigma_k\phi_k(X,L_1)\psi_k(X,U_2).
\end{equation}

\begin{corollary}[Proximal triple robustness]\label{cor:proxiid}
Suppose that (\ref{eq:modelU}) holds, that $L_1\indep L_2\mid X$, that $W_2\indep(A_2,Z_2)\mid(U_2,X)$, and that both sets of weights are calibrated. Then the solution of (\ref{eq:Rform}) with $\tilde m=b(W_2,A_1,V_1,X)$, $w_1=w_1(V_1,X)$ and $w_2=w_2(Z_2,X)$ converges in probability to $\tau+\E\{\sum_k\sigma_k\Delta_1(\phi_k)\Delta_2(\psi_k)\}/\E(A_1A_2)$, with $\phi_k$ and $\psi_k$ as in (\ref{eq:bridgeerr}). The bias is zero if one of the following holds.

(i) The working model is an outcome bridge given the measured variables of the first exposure: $\bar b$ equals $\E\{g(X,U_1,U_2)\mid A_1,V_1,U_2,X\}$ up to the sum of a function of $(X,A_1,V_1)$ and a function of $(X,U_2)$.

(ii) The weights of the second exposure are a treatment bridge: $\E\{w_2(Z_2,X)\mid A_2=0,U_2,X\}=\mathrm{pr}(A_2=1\mid X,U_2)/\mathrm{pr}(A_2=0\mid X,U_2)$.

(iii) The weights of the first exposure balance what the working model leaves: $\Delta_1(\phi_k)=0$ for every $k$.
\end{corollary}

\paragraph{Proof.} As in Proposition~\ref{prop:iid}, the limit is $\E\{R_1R_2(Y-\tilde m)\}/\E(A_1A_2)$. Here $R_1R_2$ is a function of $(X,A_1,V_1,A_2,Z_2)$. By the independence of $L_1$ and $L_2$ given $X$ and that of $W_2$ and $(A_2,Z_2)$ given $(U_2,X)$, the mean of $b$ given $(X,L_1,A_2,U_2,Z_2)$ is $\bar b$, so that $\E(R_1R_2\,b)=\E(R_1R_2\,\bar b)$. The limit is therefore that of Proposition~\ref{prop:iid} with $e=q_1+q_2+h+g-\bar b$, in which $q_1$ is a function of $(X,L_1)$, $q_2$ a function of $(X,L_2)$ and the remainder is (\ref{eq:bridgeerr}). With calibrated weights this gives the stated limit. Under (i), $g-\bar b=\rho$ plus additive terms, where $\rho=g-\E(g\mid A_1,V_1,U_2,X)$. Since $R_1$ is a function of $(X,A_1,V_1)$, $R_2$ a function of $(X,L_2)$ and $\E(\rho\mid A_1,V_1,L_2,X)=\E(\rho\mid A_1,V_1,U_2,X)=0$, we have $\E(R_1R_2\,\rho)=0$. Under (ii), $\Delta_2(f)=0$ for every function $f$ of $(X,U_2)$ by Proposition~\ref{prop:proxybal}(a) written for the second exposure. Under (iii) every term of the sum is zero.

The three conditions use the proxies in three ways. For (ii), the weights solve (\ref{eq:qbridge}) with $(A_2,Z_2,W_2)$ in the place of $(A_1,Z_1,W_1)$: the treatment proxy enters the weights and the outcome proxy is balanced. For (i), the working model can be fitted among the observations that are unexposed to $A_2$, from
$$
\E\{Y-b(W_2,A_1,V_1,X)\mid Z_2,A_1,V_1,X,A_2=0\}=0,
$$
which is the equation of the outcome confounding bridge of \citet{miao2018} with $(A_1,V_1,X)$ as covariates. If $Z_2$ and $W_2$ are independent given $(A_2,U_2,X)$ and $\E\{f(X,U_2)\mid Z_2,A_2=0,X\}=0$ implies $f=0$, the mean $\bar b$ of a solution is the mean of the outcome of the unexposed given $(A_1,V_1,U_2,X)$, which is $\E(g\mid A_1,V_1,U_2,X)+\E(q_1\mid A_1,V_1,X)+q_2(X,0,U_2)+h(X)$, so that (i) holds. The bridge must be fitted given the variables that the weights of the first exposure use. If it is fitted given $A_1$ alone while $w_1$ depends on $V_1$, what it leaves, $g-\E(g\mid A_1,U_2,X)$, has mean zero given $(A_1,U_2,X)$ but not given $(A_1,V_1,U_2,X)$, and the bridge can introduce a bias where the weights alone had none. Condition (iii) covers a working model that is not a bridge. The weights of the first exposure then need balance only the components of what it leaves, which Proposition~\ref{prop:proxybal}(b) delivers from a proxy $W_1$ whose mean is linear in them, as synthetic control weights are fitted to outcomes.

In the panel the second exposure is the period. The proxies $Z_2$ and $W_2$ are the outcomes in the period of two disjoint groups of untreated units. The function $b$ is the outcome bridge $h_i(W_t)$ fitted to each unit on the periods before the date, with the unit in the place of $(A_1,V_1)$; when it is linear, it is a set of weights on the donor units. The weights $w_2$ are the time weights $q(Z_s)$, and the weights $w_1$ are those of the control units, which like synthetic control weights are calibrated on outcomes before the date. Corollary~\ref{cor:proxiid} is thus the form for independent data of the robustness of proximal estimators with control units.

A simulation illustrates the corollary. Take $n=20\,000$ independent observations with no covariates, standard normal $U_1$ and $U_2$, exposures that follow logistic models in their confounders, $g=U_1U_2$, main effects that depend on the confounders, and proxies equal to the confounder plus normal error. Weights are either the observed odds or log-linear in $Z_j$ and fitted to balance $W_j$, and the working model is absent or a bridge linear in $W_2$ fitted as above. Over 300 replications the estimator with observed odds and no bridge has bias 0.59. With the bridge given $(A_1,V_1)$, the proxy weights of either exposure, or any combination of the three, the absolute bias is at most 0.015, with standard errors at most 0.013. With the bridge fitted given $A_1$ alone, proxy weights for the first exposure and observed odds for the second, the bias is $-0.57$.

\paragraph{Main effects that depend on the confounders.} In (\ref{eq:modelU}) the main effect $q_j$ depends on $U_j$ and cannot be modelled. With calibrated weights it need not be: any term of the mean that depends on the variables of one exposure alone is harmless, and the working model may err by any function of $(X,A_1,V_1)$ plus any function of $(X,A_2,V_2)$. Without calibration such a term is multiplied by the calibration error of the weights of the other exposure, as Proposition~\ref{prop:iid} shows. What requires balance is a product across the two exposures. If, for instance, $U_1$ modifies the effect of $A_2$, the mean contains a term $A_2\phi(X,U_1)$, and since $\Delta_2(A_2)=\pi_2$ is not zero, the weights of the first exposure must balance $\phi$.

\section{The panel as an interaction}\label{sec:panel}

\subsection{The nonparametric panel model and the estimands}\label{sec:npm}

Units are $i=1,\ldots,N$ and periods are $t=1,\ldots,T$. The $N_1$ units of a set $\cT$ are treated in the $T_1$ periods $\cM$ after a date, and no unit is treated before it. Let $A_i=1(i\in\cT)$ and $P_t=1(t\in\cM)$. The observed outcome $Y_{it}$ equals the untreated potential outcome $Y_{it}(0)$ except on the treated cells, where it is $Y_{it}(1)$. Following \citet{ai2025}, we suppose that
\begin{equation}\label{eq:npm}
Y_{it}(0)=g(\eta_i,\xi_t,\varepsilon_{it}),
\end{equation}
where $\eta_i$ is a unit component, $\xi_t$ a time component and $\varepsilon_{it}$ noise, and $g$ is otherwise unrestricted. Let $\mu(\eta,u)=E\{g(\eta,u,\varepsilon)\mid\eta,u\}$, and write $\mu(i,t)=\mu(\eta_i,\xi_t)$. The two-way model and the linear factor model are special cases. Latent factor ignorability states that whether a cell is treated is independent of its untreated outcome given the components. Unobserved confounders may thus belong to the unit or to the period, but not to the cell. \citet{amjad} used the mean structure $\mu(\eta_i,\xi_t)$ with additive noise for synthetic control, and noted that for a large class of functions $\mu$ the array of means is well approximated by one of low rank.

The target is the average effect on the treated cells. Three versions of it arise, according to which dimension of the panel is regarded as sampled:
\begin{equation}\label{eq:targets}
\begin{aligned}
\tau_U&=(N_1T_1)^{-1}\textstyle\sum_{i\in\cT}\sum_{t\in\cM}E\{Y_{it}(1)-Y_{it}(0)\mid A_i=1,\xi\},\\
\tau_T&=(N_1T_1)^{-1}\textstyle\sum_{i\in\cT}\sum_{t\in\cM}E\{Y_{it}(1)-Y_{it}(0)\mid P_t=1,\eta\},\\
\tau_{UT}&=(N_1T_1)^{-1}\textstyle\sum_{i\in\cT}\sum_{t\in\cM}E\{Y_{it}(1)-Y_{it}(0)\mid A_i=1,P_t=1\}.
\end{aligned}
\end{equation}
In $\tau_U$ the units are sampled and the time components are held at their realized values; in $\tau_T$ the periods are sampled and the unit components are held fixed; and in $\tau_{UT}$ both are sampled. The three coincide when the expected effect given the components is the same in all treated cells. We write $\tau$ for the version that corresponds to the limit considered (Table~\ref{tab:estimands}).

\subsection{Triply robust interaction estimators}\label{sec:vvtr}

Let $m(i,t)$ be a model for the untreated mean of cell $(i,t)$, fitted without the treated cells, with residual $r_{it}=Y_{it}-m(i,t)$. Untreated units receive weights $\omega_j$ and periods before the treatment date receive weights $\lambda_s$, some of which may be zero. Let $\pi^\omega_i=1/N_1$ $(i\in\cT)$ and $\pi^\omega_j=-\omega_j$ $(j\notin\cT)$, and let $\pi^\lambda_t=1/T_1$ $(t\in\cM)$ and $\pi^\lambda_s=-\lambda_s$ $(s\notin\cM)$. We call
\begin{equation}\label{eq:tau}
\hat\tau=\sum_{i=1}^N\sum_{t=1}^T\pi^\omega_i\,\pi^\lambda_t\,r_{it}
\end{equation}
a triply robust interaction estimator. With a single treated unit, unit $1$, it is
\[
\hat\tau=\frac1{T_1}\sum_{t\in\cM}\Bigl(r_{1t}-\sum_{j\ge2}\omega_jr_{jt}\Bigr)-\sum_{s\notin\cM}\lambda_s\Bigl(r_{1s}-\sum_{j\ge2}\omega_jr_{js}\Bigr),
\]
the mean residual of the treated unit after the date, minus that of the weighted untreated units, minus the same difference before the date. Difference-in-differences, synthetic control, synthetic difference-in-differences and the estimator of \citet{trop} are members of the class, as are proximal synthetic control \citep{shi} and its doubly robust variant \citep{qiu}, single proxy control \citep{prt2024,parktt} and the matched-units estimator of \citet{ai2025} (Table~\ref{tab:members} and Section~\ref{sec:general}).

To compare (\ref{eq:tau}) with the estimating equation (\ref{eq:vvtr13}) of \citet{vvtr}, regard the panel as $NT$ observations, one for each cell $c=(i,t)$, with exposures $A_i$ and $P_t$, outcome $Y_{it}$ and $\tilde m_c=m(i,t)$, and let the propensities depend on the cell only through its unit and its period.

\begin{proposition}\label{prop:id}
Let $\omega_j>0$ and $\lambda_s>0$, let $p_1(j)=N_1\omega_j/(1+N_1\omega_j)$ for $j\notin\cT$ and $p_2(s)=T_1\lambda_s/(1+T_1\lambda_s)$ for $s\notin\cM$, with any values in $(0,1)$ for the treated units and the periods after the date, and let $d^\dagger=\{(1-p_1)(1-p_2)\}^{-1}$. Then the solution of (\ref{eq:vvtr13}) is $\hat\tau$ of (\ref{eq:tau}). Conversely, for any working propensities in $(0,1)$ and this $d^\dagger$, the solution of (\ref{eq:vvtr13}) is (\ref{eq:tau}) with weights equal to the propensity odds divided by $N_1$ and $T_1$.
\end{proposition}

\paragraph{Proof.} As in (\ref{eq:Rform}), equation (\ref{eq:vvtr13}) with this $d^\dagger$ reads $\sum_cR_{c1}R_{c2}(Y_c-\tau A_{c1}A_{c2}-\tilde m_c)=0$, where $R_{c1}$ is $1$ for a treated unit and minus the odds $p_1(j)/\{1-p_1(j)\}$ for an untreated unit $j$, and $R_{c2}$ is $1$ after the date and minus the odds of $p_2(s)$ before it. Since $R_{c1}R_{c2}A_{c1}A_{c2}=A_{c1}A_{c2}$ and $\sum_cA_{c1}A_{c2}=N_1T_1$, the solution is $\sum_{i,t}(R_{i1}/N_1)(R_{t2}/T_1)r_{it}$, which is (\ref{eq:tau}) with $N_1\omega_j$ and $T_1\lambda_s$ equal to the odds.

Thus $N_1\omega_j$ takes the place of the odds that unit $j$ belongs to the treated group, as in \citet{aill2024}, and $T_1\lambda_s$ that of the odds that period $s$ falls after the date. Both are obtained by balancing rather than by regression, because the variables on which the propensities depend are latent, and the weight of a cell is a product because all treated units share a date.

The proposition is an algebraic identity: $p_1$ and $p_2$ are defined from the weights rather than fitted as models for the exposures, and the cells of a panel are not independent, so that the results for independent data do not carry over without the arguments of Sections~\ref{sec:consistency} and~\ref{sec:inference}.

\subsection{The product form of the bias}\label{sec:robust}

Let $e(i,t)=\mu(i,t)-m(i,t)$ be the error of the outcome model for the untreated mean of cell $(i,t)$. Any such array may be written
\begin{equation}\label{eq:esvd}
e(i,t)=\alpha_i+\beta_t+\sum_{k=1}^{r_0}\sigma_k\phi_k(i)\psi_k(t),
\end{equation}
with possibly infinite $r_0$.

\begin{proposition}\label{prop:bias}
Suppose that the outcome model and the weights are fixed and that the weights sum to one in each direction. Then, with expectation taken given the components and $\tau$ the average over the treated cells of the expected effect given the components,
\begin{equation}\label{eq:bias}
E(\hat\tau)-\tau=\sum_{k=1}^{r_0}\sigma_k\Delta^\omega_k\Delta^\lambda_k,
\end{equation}
where $\Delta^\omega_k=N_1^{-1}\sum_{i\in\cT}\phi_k(i)-\sum_j\omega_j\phi_k(j)$ and $\Delta^\lambda_k=T_1^{-1}\sum_{t\in\cM}\psi_k(t)-\sum_s\lambda_s\psi_k(s)$.
\end{proposition}

The additive terms vanish because $\sum_i\pi^\omega_i=\sum_t\pi^\lambda_t=0$, and each product term factorizes. The bias is therefore zero in three cases: if the error of the outcome model is additive (i.e. $\sigma_k=0$ for all $k$), if the unit weights balance every $\phi_k$, or if the time weights balance every $\psi_k$. These cases constitute the triple robustness of \citet{trop}, who bound the bias by a product of this form under a linear factor model. Without an outcome model, (\ref{eq:bias}) is the formula of \citet{iv2023}. Difference-in-differences relies on additivity of the untreated mean alone, which is also necessary for the bias to vanish for every choice of weights \citep{ttvw2012}.

Proposition~\ref{prop:bias} treats the outcome model and the weights as fixed, and leaves open how to obtain weights that balance functions of a latent variable. For independent data with unmeasured confounders of the two exposures, such weights can be constructed from a pair of proxies of each confounder, as in proximal causal inference \citep{miao2018,cui2024,tt2024}, and the solution of (\ref{eq:vvtr13}) is then consistent for the interaction (Proposition~\ref{prop:proxybal} and Corollary~\ref{cor:proxiid}). The weights must be functions of one proxy and balance the other, since weights that are functions of the variables that they balance also balance the noise in those variables \citep{fermanpinto,shi,qiu}.

\subsection{Members of the class and relation to earlier work}\label{sec:members}

An estimator of the form (\ref{eq:tau}) has three components, an outcome model, unit weights and time weights, and a member of the class is a choice of the three. Any of them may be left trivial: no model, or weights that are uniform or zero. Every member estimates an interaction, its weights are the odds of the two exposures (Proposition~\ref{prop:id}), and it can be unbiased in three ways, through its model, its unit weights or its time weights (Proposition~\ref{prop:bias}). These properties belong to the form (\ref{eq:tau}) and not to a particular model or set of weights. Table~\ref{tab:members} lists members. Difference-in-differences is the member with the three components trivial. Synthetic control fits the unit weights alone, and synthetic difference-in-differences fits both sets of weights. The triply robust panel estimator of \citet{trop} is the member with a low-rank model, unit weights that are a kernel in the distance between units and time weights that decay with the distance from the date. Its authors analyse it in the form (\ref{eq:tau}) and define it as a weighted regression with unit effects, period effects and a low-rank term; Section~\ref{sec:tropfit} shows that the two agree exactly. Section~\ref{sec:general} places two further estimators in the class. A member is protected only through the components that it fits: difference-in-differences fits none, and relies on additivity of the untreated mean alone.

\emph{Relation to the triply robust panel estimator.} Two lines of work meet here. \citet{vvtr} derived the estimating equation (\ref{eq:vvtr13}) and its multiple robustness for independent observations with measured covariates. \citet{trop}, independently and for panels with latent factors, proposed an estimator that combines a low-rank model with unit and time weights, bounded its bias by the product of the two imbalances and the error of the low-rank adjustment, under a linear factor model and with fixed weights (their Theorem~5.1), and named the property triple robustness. They note that the weights can take many forms and that the low-rank term can be estimated in several ways. They state that their weighted regression contains difference-in-differences and matrix completion, and synthetic control and synthetic difference-in-differences for particular weights. They also treat general assignment patterns and covariates, and give a tuning procedure and extensive calibrated simulations. Proposition~\ref{prop:id} shows that their estimator solves (\ref{eq:vvtr13}) exactly, so that their three conditions are (b), (c) and (d) of Section~\ref{sec:vvtr2}. Neither paper contains the step that connects the two. The theory of \citet{vvtr} assumes that the covariates are measured, and why the same equation is robust when they are latent is the product rule of Proposition~\ref{prop:iid}, which was not stated there.

The correspondence enlarges the set of multiply robust panel estimators in three ways. First, the outcome model is arbitrary. It need not be of low rank or common to the units, and it may be a regression or a bridge fitted for each unit on the outcomes of donors (Section~\ref{sec:general}); the mean need not follow a linear factor model. Doubly robust proximal synthetic control and doubly robust single proxy control are members of this kind. They are not among the special cases that \citet{trop} list, and the combination of their estimator with proxy methods is among the questions that they leave open. Second, the weights are odds, so that they can be fitted as exposure models when the covariate of a period is observed, and control units can be added to estimators that have none. Third, the bias is an identity for an arbitrary error and not a bound (Proposition~\ref{prop:bias}), which shows that an additive error of the outcome model suffices and that additivity is necessary for the bias to vanish for every choice of weights.

\emph{Earlier readings of the weights.} That unit weights stand for an assignment model is not new either. \citet{ascm} treat synthetic control weights as balancing weights and discuss their connection with inverse propensity weighting. \citet{ai2022} propose to identify effects in panels through assumptions on the relation between the assignment and unobserved confounders, as an alternative to a model for the outcome, and combine the two. \citet{aill2024} weight the two-way regression by unit weights derived from an assignment model and show that it is consistent if that model or the two-way model is correct; the counterpart here is that an additive error or unit weights that balance suffice. \citet{ah2023} study synthetic control when the assignment depends on unobserved heterogeneity, and \citet{sxz2025} give an estimand that is identified under parallel trends or under a synthetic control condition. \citet{qiu} write time weights as a likelihood ratio between the periods after and before the date. We have not found an earlier statement that these estimators solve the interaction estimating equation, in which unit and time weights have the same standing, or of the product rule of Proposition~\ref{prop:iid}. A search of the literature cannot establish that none exists.

\begin{table}[!htp]
\centering
\caption{Triply robust interaction estimators (\ref{eq:tau}). With zero time weights no difference before the date is subtracted, and with zero unit weights no untreated unit is}\label{tab:members}
\small
\begin{tabular}{p{0.27\textwidth}p{0.22\textwidth}p{0.22\textwidth}p{0.19\textwidth}}

Estimator & Model $m(i,t)$ & Unit weights & Time weights\\
\noalign{\vskip 3pt}
Difference-in-differences & None & Uniform & Uniform\\
Synthetic control \citep{abadie2010} & None & Fitted to pre-treatment outcomes & Zero\\
Robust synthetic control \citep{amjad} & None & Fitted to denoised outcomes & Zero\\
Matched units \citep{ai2025} & None & Uniform on a matched set & Zero\\
Proximal synthetic control \citep{shi} & None, or a bridge $h(W_t)$ & Solving proxy moments, or zero & Zero\\
Synthetic difference-in-differences \citep{ark2021} & None & Fitted, with intercept & Fitted\\
Augmented synthetic control \citep{ascm} & Regression on pre-treatment outcomes & Fitted & Zero\\
Matrix completion \citep{abdik} & Low rank & Uniform & Uniform\\
Doubly robust proximal \citep{qiu} & Bridge $h(W_t)$ & Zero & Bridge $q(Z_s)$\\
Single proxy synthetic control \citep{parktt} & Bridge $h(W_t)$ & Zero & Zero\\
Doubly robust single proxy \citep{prt2024} & Bridge $h(W_t)$ & Zero & Odds $q(Y_{1s})$\\
Triply robust panel \citep{trop} & Low rank & Kernel in distance between units & Decay in time\\
TRIP & Two-way bridge $h(W_i,W_t)$ & Bridge $q_U(Z_i)$ & Bridge $q_T(Z_t)$\\

\end{tabular}
\end{table}

\subsection{The triply robust panel estimator}\label{sec:tropfit}

\paragraph{Its definition and the form (\ref{eq:tau}).} Take a single treated unit, unit $1$, with untreated units $j\ge2$, and let $\cO$ denote the periods before the date. For a treated cell $(1,t)$, \citet{trop} minimize
\begin{equation}\label{eq:tropfit}
\sum_{j,s}\theta_s\,\omega_j\,(1-D_{js})\,(Y_{js}-\alpha_j-\beta_s-L_{js})^2+\lambda_{nn}\|L\|_*
\end{equation}
over unit effects $\alpha$, period effects $\beta$ and a matrix $L$, where $D_{js}$ indicates a treated cell and $\|L\|_*$ is the nuclear norm. The weights are $\theta_s=\exp(-\lambda_{time}|t-s|)$ and $\omega_j=\exp\{-\lambda_{unit}\,\mathrm{dist}(j,1)\}$, with the distance between units the root mean squared difference of their outcomes over periods in which both are untreated, and the three tuning parameters are chosen by leave-one-out prediction of untreated cells. The estimate is $Y_{1t}-\hat\alpha_1-\hat\beta_t-\hat L_{1t}$. In this subsection $\theta_s$, $\lambda_{nn}$, $\lambda_{time}$ and $\lambda_{unit}$, and $B$, $\Gamma$ and $\Lambda$ below, are in the notation of \citet{trop}.

Fix $\hat L$ and write $r=Y-\hat L$ and $e_{js}=r_{js}-\hat\alpha_j-\hat\beta_s$. The first-order condition for $\alpha_1$ is $\sum_{s\in\cO}\theta_se_{1s}=0$, and that for $\beta_t$ is $\sum_{j\ge2}\omega_je_{jt}=0$. With $\tilde\theta$ and $\tilde\omega$ the weights normalized to sum to one over $\cO$ and over the untreated units, these give $\hat\alpha_1=\sum_s\tilde\theta_s(r_{1s}-\hat\beta_s)$ and $\hat\beta_t=\sum_j\tilde\omega_j(r_{jt}-\hat\alpha_j)$. The conditions for $\beta_s$, $s\in\cO$, are $\sum_i\omega_ie_{is}=0$; multiplying by $\theta_s$, summing over $\cO$ and using the condition for $\alpha_1$ gives $\sum_{s\in\cO}\sum_{j\ge2}\theta_s\omega_je_{js}=0$, that is, $\sum_j\tilde\omega_j\hat\alpha_j+\sum_s\tilde\theta_s\hat\beta_s=\sum_{j,s}\tilde\omega_j\tilde\theta_sr_{js}$. Therefore
$$
Y_{1t}-\hat\alpha_1-\hat\beta_t-\hat L_{1t}=r_{1t}-\sum_s\tilde\theta_sr_{1s}-\sum_j\tilde\omega_jr_{jt}+\sum_{j,s}\tilde\omega_j\tilde\theta_sr_{js},
$$
which is (\ref{eq:tau}) with $m=\hat L$ and the normalized weights.

\paragraph{The low-rank term as an outcome model.} In the correspondence, $\alpha_i+\beta_t+L_{it}$ is a working model for $h(X)$ at $X=(\eta_i,\xi_t)$, and the low-rank term is its interaction part: under (\ref{eq:npm}), $\mu(\eta_i,\xi_t)$ less its additive part has an expansion $\sum_k\sigma_k\phi_k(\eta_i)\psi_k(\xi_t)$, and a model of a given rank is correct if the expansion has no more terms than that rank, and otherwise fits the leading ones. For a complete matrix $R$ with singular value decomposition $\sum_kd_ku_kv_k^\T$, the minimizer of $\|R-L\|_F^2+\lambda_{nn}\|L\|_*$ is $\sum_k(d_k-\lambda_{nn}/2)_+u_kv_k^\T$: singular values below the threshold are set to zero and the others are reduced \citep{mazumder}. The fit is therefore biased even when the model holds, which \citet{trop} summarize by a matrix $B$ with $\E(\hat L\mid L)=\Gamma(I+B)\Lambda^\T$; the error lies in the span of the fitted loadings and factors, so that weights that balance loadings or factors protect against the shrinkage as well as against omitted components. The model should do well with a few strong components, many units and periods relative to their number, and noise close to independent across cells; and poorly in short panels with few units, with weak or many components, or with strongly autocorrelated noise, where the leading singular vectors of the noise are not separated from those of the mean.

\subsection{General assignment}\label{sec:assignment}

\citet{trop} define their estimator for any pattern of treated cells: several treated units, adoption at different dates, units that enter and leave treatment. They also allow covariates. This section brings these cases into the correspondence. As they do, we assume that treatment affects only the outcome of the cell that receives it.

Let $D_{it}$ indicate the treated cells, $n_1$ in number. For each treated cell $c^*=(i^*,t^*)$, \citet{trop} fit their weighted regression (Section~\ref{sec:tropfit}) to the untreated cells, with time weights that decay in the distance from $t^*$ and unit weights that decay in the distance from unit $i^*$. The residual of the cell is its estimated effect $\hat\tau_{c^*}$, and the $n_1$ estimates are averaged. No treated cell serves as a control for another.

\begin{proposition}[Weight arrays]\label{prop:arrays}
Let $r=Y-m$ for an outcome model $m$. Let unit and period effects be fitted to the untreated cells by weighted least squares, with weights such that the fitted value $\hat\alpha_i+\hat\beta_t$ is uniquely determined for every cell, as it is when the untreated cells of positive weight connect all the units and periods.
\begin{enumerate}
\item[(a)] The estimate for cell $c^*$ is $\hat\tau_{c^*}=\sum_c\Pi^{c^*}_c\,r_c$. The array $\Pi^{c^*}$ equals one at $c^*$ and zero at the other treated cells, and each of its rows and columns sums to zero.
\item[(b)] The average $\hat\tau=n_1^{-1}\sum_{c^*}\hat\tau_{c^*}$ is $\sum_c\Pi_c\,r_c$ for an array $\Pi$ that equals $1/n_1$ on every treated cell and whose rows and columns sum to zero. With the model and the weights fixed, its bias given the components is $\sum_c\Pi_c\,e(c)$, which under (\ref{eq:esvd}) is $\sum_k\sigma_k\,\phi_k^\T\Pi\,\psi_k$.
\item[(c)] The bias is zero if the model is correct; or if its error is additive; or if every column of $\Pi$ balances the unit loadings of the error, $\sum_i\Pi_{it}\phi_k(i)=0$ for all $t$ and $k$; or if every row balances its time factors, $\sum_t\Pi_{it}\psi_k(t)=0$ for all $i$ and $k$.
\end{enumerate}
\end{proposition}

\paragraph{Proof.} The fitted unit and period effects are linear in the residuals $r$ on the untreated cells, so $\hat\tau_{c^*}=r_{c^*}-\hat\alpha_{i^*}-\hat\beta_{t^*}$ is a linear function of $r$ on $c^*$ and the untreated cells, with coefficient one on $c^*$. Adding a constant to every $r$ in one row, the target included, adds that constant to the fitted values of the row and leaves those of the other rows unchanged, so that $\hat\tau_{c^*}$ is unchanged; hence the coefficients in each row sum to zero, and likewise in each column. This is (a). Averaging gives (b), the weight on treated cell $c^*$ being $1/n_1$ from its array and zero from the others. For (c), zero row and column sums remove an additive error; under (\ref{eq:esvd}) the rest of the bias is $\sum_k\sigma_k\sum_{i,t}\phi_k(i)\Pi_{it}\psi_k(t)$, which vanishes if $\Pi^\T\phi_k=0$ for all $k$ or $\Pi\psi_k=0$ for all $k$. 

When the model differs from one treated cell to another, as when the low-rank term is fitted anew for each, (b) and (c) apply cell by cell. For one treated unit and one date, $\Pi=\pi^\omega\pi^{\lambda\top}$, and $\phi_k^\T\Pi\psi_k$ is the product of imbalances of Proposition~\ref{prop:bias}. In general $\Pi$ is not a product.

\citet{vvtr} identify the reason. For a target cell, the two exposures are the indicators of its unit and of its period. Among the cells that are retained, namely the target and the untreated cells, these indicators are dependent: under staggered adoption, a unit that adopted before $t^*$ contributes cells in earlier periods and none at $t^*$. The retained cells are not a product set. With dependent exposures, the estimating functions of \citet[Section~4]{vvtr} do not factor. They are characterized by having mean zero given each exposure; for an array, this means that its rows and columns sum to zero. The conditions under which the bias (\ref{eq:bias}) vanishes survive in the form (c). The product of two imbalances becomes a sum of such products, one for each rank-one component of $\Pi$. Under staggered adoption with some units never treated and an initial period without treatment, model (\ref{eq:modelA}) also applies directly, with the unit and the period as exposures of several levels and the interaction confined to the treated cells.

Proposition~\ref{prop:arrays} describes a class that contains much of the recent literature on staggered designs. Imputation estimators \citep{bjs,gardner,lwx} fit a two-way model to the untreated cells without weights and take residuals on the treated cells; they are members with $m=0$. Comparisons of each adoption cohort with units not yet treated \citep{cs2021} are averages of product arrays. The regression of the outcome on unit effects, period effects and a treatment indicator is also linear in the outcomes, with an array whose rows and columns sum to zero. But its values on the treated cells are not $1/n_1$ and may be negative \citep{gb2021,dcdh2023}: its index function does not fix the intended target. The triply robust panel estimator adds weights and a low-rank model to the imputation estimators, and (c) shows what each addition protects against.

The cell estimates $\hat\tau_{c^*}$ allow effects to differ from cell to cell, and other averages of them estimate other targets. \citet{trop} leave open how to combine them efficiently when effects are homogeneous. In the theory of \citet{vvtr} this is the choice of the index function. Its optimal form is known for independent observations, but not for panels.

\section{Proximal members of the class}\label{sec:general}

This section places the matched-units estimator of \citet{ai2025} and single proxy control in the class. There is a single treated unit, unit $1$, and $\cO$ denotes the periods before the date. The untreated units are divided into three groups according to their use:
\emph{donors}, whose outcomes $W_t$ in period $t$ enter the outcome model as covariates; \emph{proxies}, with outcomes $Z_t$, used as instruments or in the time weights, where a second group is needed; \emph{control units} $k\in\cC$, which receive the unit weights and are subtracted from the treated unit, as in (\ref{eq:tau}).
The estimators of this section are triply robust interaction estimators with units $\{1\}\cup\cC$,
\begin{equation}\label{eq:general}
\hat\tau=\sum_t\pi^\lambda_t\Bigl\{r_{1t}-\sum_{k\in\cC}\omega_kr_{kt}\Bigr\},\qquad r_{it}=Y_{it}-\hat m_i(W_t),
\end{equation}
with a model $\hat m_i$ fitted for each unit on the periods before the date.

\subsection{The matched-units estimator of Athey and Imbens as proximal estimation}\label{sec:aiprox}

\citet{ai2025} estimate the untreated mean of unit $1$ by the average outcome of matched units. Unit $j$ is matched if
\begin{equation}\label{eq:aicrit}
\max_{k\ne1,j}\Bigl|\frac1{T_0}\sum_{s\in\cO}(Y_{1s}-Y_{js})\,Y_{ks}\Bigr|\le\nu .
\end{equation}
They compare units through products with third units, and not through the distance $T_0^{-1}\sum_s(Y_{1s}-Y_{js})^2$, because the distance contains the variance of the noise, which differs between units when the noise is not additive \citep[Remark~9]{ai2025}. This is proximal estimation, in three respects.

\emph{The criterion is a proximal moment condition.} Under (\ref{eq:npm}) with noise independent across units, for distinct units $i$, $j$ and $k$,
\begin{equation}\label{eq:aimoment}
\E\{(Y_{it}-Y_{jt})\,Y_{kt}\mid\eta,\xi_t\}=\{\mu(\eta_i,\xi_t)-\mu(\eta_j,\xi_t)\}\,\mu(\eta_k,\xi_t).
\end{equation}
The noise of unit $k$ is independent of the noise of the two units compared, so it drops out. The outcome $Y_{kt}$ acts as a proxy for $\xi_t$, as $Z_t$ does in proximal synthetic control and as the second proxy does in the identification result of \citet{miao2018}, whose moment condition for an outcome bridge this is. \citet{shi} choose weights $\omega$ on units with outcomes $W_t$ to solve $\sum_sZ_s(Y_{1s}-\omega^\T W_s)=0$. The criterion (\ref{eq:aicrit}) is this condition with a single unit, $W_s=Y_{js}$, with weight one, and with the third units as proxies, required to hold approximately. The matched-units estimator averages the single-unit synthetic controls that pass. Proximal synthetic control extends it from single units to weighted combinations.

\emph{Matching establishes a bridge.} By (\ref{eq:aimoment}), a unit $j$ that meets the criterion in the population has $\E\,[\{\mu(\eta_1,\xi)-\mu(\eta_j,\xi)\}\mu(\eta_k,\xi)]=0$ for every third unit $k$. \citet[Lemma~1]{ai2025} show that, when the third units include units like $1$ and like $j$, this implies $\mu(\eta_j,\cdot)=\mu(\eta_1,\cdot)$ in mean square. Then $h(W_t)=Y_{jt}$ satisfies $\E\{h(W_t)\mid \xi_t\}=\mu_1(\xi_t)$: it is an outcome bridge for unit $1$. Proximal synthetic control assumes that a bridge exists, as a weighted combination or a more general function of other units' outcomes, with the number of units fixed. \citet{ai2025} prove that one exists in a narrower class, a single unit's outcome, without restricting $g$, by letting the number of units grow until some unit resembles the treated one. Their argument also delivers the completeness that proximal identification assumes \citep{miao2018}: the proxies include near copies of the two units compared, so a difference that is orthogonal to every proxy is orthogonal to itself.

\emph{What each gives the other.} The proximal approach contributes weighted combinations in place of single matched units, which require fewer units; inference, which \citet{ai2025} do not give; and the treatment bridge and the control units, which add two further ways for the estimate to be valid. \citet{ai2025} contribute a bridge that needs no functional form, for panels with many units. Neither is affected by noise that is not additive, since both rest on conditional means given $\xi_t$ and on the independence of the noise across units.

\subsection{Single proxy control}\label{sec:spc}

Proximal estimation takes the latent covariate of a period to be the time component $\xi_t$, and needs two groups of proxies. Single proxy control \citep{prt2024,parktt} takes the covariate to be the treated unit's untreated outcome $Y_{1t}(0)$. It assumes that the donors are related to that outcome in the same way before and after the date:
\begin{equation}\label{eq:spc}
W_t\ \text{is independent of}\ A_t\ \text{given}\ Y_{1t}(0),\qquad A_t=1\{t\in\cM\}.
\end{equation}
This covariate is observed before the date. That is why one group of proxies suffices: functions of $Y_{1s}$ serve where proximal synthetic control uses $Z_s$.

There are two working models. The outcome bridge solves $\E\{h(W_t)\mid Y_{1t}(0)\}=Y_{1t}(0)$ and is estimated from $\sum_{s\in\cO}g(Y_{1s})\{Y_{1s}-h(W_s)\}=0$. It inverts a regression of the donors on the treated unit, where regression on donors regresses the treated unit on the donors. The time odds $q(y)$ are the odds that a period with $Y_{1t}(0)=y$ falls after the date. They are estimated from $\sum_t\{A_t-(1-A_t)q(Y_{1t})\}b(W_t)=0$, which uses the treated unit's outcome only before the date. Single proxy synthetic control \citep{parktt} is (\ref{eq:general}) with $\hat m_1=\hat h$, no control units and no time weights. The doubly robust estimator of \citet{prt2024}, proposed for independent observations and written here for the panel, adds the time weights $T_1\lambda_s=\hat q(Y_{1s})$. Under (\ref{eq:spc}) it is consistent if the bridge or the odds are correct. In the correspondence it is the interaction estimator with $Y_{1t}(0)$ as the covariate of the period. It has no control units.

Two points of comparison with the proximal estimators.

\emph{What is conditioned on.} The bridge is defined given $Y_{1t}(0)$, not given $\xi_t$. Under (\ref{eq:npm}) with noise in the treated unit, the bridge does not reproduce $\mu_1(\xi_t)$: given $\xi_t$ it has an error, which averages to zero before the date and, under (\ref{eq:spc}), after it. In (\ref{eq:aimoment}) the noise of the proxy is independent of the noise of the units compared, and drops out. Here the instrument is the treated unit's outcome. Its noise stays in the moment, and the bridge allows for it.

\emph{When the assumption holds.} Under (\ref{eq:npm}), (\ref{eq:spc}) holds if the law of $\xi_t$ given $Y_{1t}(0)$ is the same before and after the date: if the time component is stationary across the date, or if the treated unit's outcome determines the part of $\xi_t$ whose law changes. Regression on donors needs the mirror image, a stable law of $\xi_t$ given $W_t$. So regression on donors allows noise in the treated unit but not in the donors; single proxy control allows noise in the donors but not in the treated unit; and proximal synthetic control allows both, at the price of a second group of proxies.

\section{TRIP: triply robust interaction with proxies}\label{sec:twodir}

\subsection{Layout, estimating equation and cross-fitting}\label{sec:layout}

Under model (\ref{eq:npm}), the outcomes of a unit in other periods are proxies for its component $\eta_i$, and the outcomes of other units in a period are proxies for the time component $\xi_t$. TRIP uses both facts, and we refer to them as the unit direction and the time direction.

The periods before the treatment date are divided into three blocks, $\mathcal B_Z$, $\mathcal B_W$ and $\cO$, with $\cO$ adjacent to the date, and the untreated units into three groups, $\mathcal H_Z$, $\mathcal H_W$ and $\cC$. The effect is estimated from the cells of $(\cC\cup\cT)\times(\cO\cup\cM)$, which we call the contrast. All other cells are used only as proxies, as shown in Table~\ref{tab:layout}.

Let $N_0$ and $T_0$ be the sizes of $\cC$ and $\cO$. For $i\in\cC\cup\cT$ let $Z^+_i$ and $W^+_i$ be the vectors of the unit's outcomes in $\mathcal B_Z$ and in $\mathcal B_W$, and for $t\in\cO\cup\cM$ let $Z^+_t$ and $W^+_t$ be the vectors of the outcomes in the period of the units of $\mathcal H_Z$ and of $\mathcal H_W$. The proxies $Z_i$, $W_i$, $Z_t$ and $W_t$ are functions of these vectors, of a small fixed dimension.

\begin{table}[t]
\caption{Layout of the panel. Rows are groups of units and columns are blocks of periods}\label{tab:layout}
\centering\footnotesize
\begin{tabular}{lcccc}
 & $\mathcal B_Z$ & $\mathcal B_W$ & $\cO$ & $\cM$\\[3pt]
$\mathcal H_Z$ & not used & not used & $Z_t$ & $Z_t$\\
$\mathcal H_W$ & not used & not used & $W_t$ & $W_t$\\
$\cC$ & $Z_i$ & $W_i$ & control, before & control, after\\
$\cT$ & $Z_i$ & $W_i$ & treated, before & treated, after\\
\end{tabular}
\end{table}

TRIP is the member of the class (\ref{eq:tau}) defined on the contrast by
\begin{equation}\label{eq:est2}
\hat\tau=\sum_{i\in\cC\cup\cT}\ \sum_{t\in\cO\cup\cM}\pi^\omega_i\,\pi^\lambda_t\,\{Y_{it}-h(W_i,W_t;\hat\Theta)\},
\end{equation}
with $\pi^\omega_i=-\omega_i$ on $\cC$ and $\pi^\lambda_t=-\lambda_t$ on $\cO$, where the three nuisance functions have the following form. The unit weights are $\omega_i=q_U(Z^+_i;\hat\theta_U)/N_0$, with $\hat\theta_U$ computed from the outcomes in the proxy blocks. The time weights are $\lambda_t=q_T(Z^+_t;\hat\theta_T)/T_0$, with $\hat\theta_T$ computed from the outcomes of the proxy units. Each set of weights sums to one. The outcome model $h$, called a bridge function, is a function of the second proxies, with $\hat\Theta$ fitted to the untreated cells of the contrast. Thus no weight is a function of the outcomes of the cells to which it is applied, and under the assumptions of Section~\ref{sec:assump} the noise in the first proxies is independent of the noise in those cells.

Each untreated unit serves either as a control unit or as a proxy unit, and the estimate depends on which. We therefore divide the untreated units at random into three groups, let each serve in turn as $\cC$ with the other two as $\mathcal H_Z$ and $\mathcal H_W$ in either order, and also exchange $\mathcal B_Z$ and $\mathcal B_W$. TRIP is the average of (\ref{eq:est2}) over the resulting twelve splits.

As in double machine learning \citep{chernozhukov2018}, the estimating equation, the layout and the splitting define the method, and the choice of estimators of the three nuisance functions is left to the analyst.

\subsection{Default nuisance estimators}\label{sec:trip}

The results of Sections~\ref{sec:consistency} and~\ref{sec:inference} hold for any nuisance estimators of the form of Section~\ref{sec:layout}; the default choices described here are made for accuracy in finite samples.

\paragraph{Proxies.} The unit proxies $Z_i$ and $W_i$ are linear combinations of $Z^+_i$ and of $W^+_i$, and the time proxies $Z_t$ and $W_t$ of $Z^+_t$ and of $W^+_t$, with coefficients computed from cells outside the contrast. By default they are the $r$ linear combinations of $Z^+_i$ and of $W^+_i$ that best predict, among the proxy units, their outcomes in the periods outside the two blocks, obtained by a reduced-rank regression \citep{izenman1975} on the leading principal components of the block (Appendix~\ref{sec:scores}). The time proxies $Z_t$ and $W_t$ are the scores of $Z^+_t$ and $W^+_t$, centred over the group, on the first $r$ left singular vectors of the group's outcomes in the proxy blocks. A block of a single period gives the outcome in that period as the proxy. By default $r=2$. Proxies other than blocks of the outcome are discussed in Section~\ref{sec:otherproxies}.

\paragraph{Proxy weights.} The unit weights are log-linear in $Z_i$, $\omega_i(\gamma)=\exp(\gamma^\T Z_i)/\sum_{j\in\cC}\exp(\gamma^\T Z_j)$ for $i\in\cC$, with $\gamma$ chosen so that the weighted control units and the treated units have the same mean of $W_i$:
\begin{equation}\label{eq:balU}
\sum_{i\in\cC}\omega_i\,b(W_i)=\frac1{N_1}\sum_{i\in\cT}b(W_i),\qquad b(w)=(1,w^\T)^\T.
\end{equation}
The time weights $\lambda_t$ $(t\in\cO)$ are log-linear in $Z_t$ and solve
\begin{equation}\label{eq:balT}
\sum_{t\in\cO}\lambda_t\,d(W_t)=\frac1{T_1}\sum_{t\in\cM}d(W_t),\qquad d(v)=(1,v^\T)^\T.
\end{equation}
Both are computed with a small ridge penalty, which keeps them defined when the balance equations have no solution. For the unit weights, $\hat\gamma$ minimizes
\begin{equation}\label{eq:ridge}
\Big\|D_U\Big\{\sum_{i\in\cC}\omega_i(\gamma)\,W_i-\frac1{N_1}\sum_{i\in\cT}W_i\Big\}\Big\|^2+\varpi_U\,\|S_U\gamma\|^2,
\end{equation}
where the diagonal matrices $D_U$ and $S_U$ hold the reciprocal standard deviations of the components of $W_i$ and the standard deviations of those of $Z_i$ over $\cC$, and the proxy weights are $\omega^{\rm P}_i=\omega_i(\hat\gamma)$. With $\varpi_U=0$ the weights solve the balance equations (\ref{eq:balU}) whenever a solution exists; as $\varpi_U\to\infty$ they tend to equal weights. By default $\varpi_U=1/N_0$, and by Proposition~\ref{prop:ridge} the estimator with the penalized weights differs by $o_p(N_0^{-1/2})$ from that with weights that solve the balance equations exactly. The time weights $\lambda^{\rm P}_t$ $(t\in\cO)$ are defined in the same way from $Z_t$ and $W_t$, with the balance equations (\ref{eq:balT}) and penalty $\varpi_T=1/T_0$. In the notation of Section~\ref{sec:layout}, $\theta_U=\gamma$, and $\theta_T$ is the corresponding parameter of the time weights.

For the units, the log-linear form is correct if $Z_i$ given $\eta_i$ is normal with constant variance and mean linear in a function of $\eta_i$, and the log odds of treatment are linear in the same function. An analogous statement holds for the periods.

\paragraph{Computation of the weights.} The criterion (\ref{eq:ridge}) is minimized over $\gamma_1$ by the Levenberg--Marquardt method, started from equal weights; the intercept is $\gamma_0=-\log\{N_0^{-1}\sum_{j\in\cC}\exp(\gamma_1^\T Z_j)\}$, so that the first balance equation holds exactly. Write $f(\gamma)$ for the left side minus the right side of (\ref{eq:balU}), $J$ for its derivative with respect to $\gamma=(\gamma_0,\gamma_1)$, and $D=\mathrm{diag}(1,D_U)$. The penalized parameter solves $f_0(\gamma)=0$ and $\tilde J^\T D_U\{Df(\gamma)\}_{1:r}+\varpi_U S_U^2\gamma_1=0$, where $\tilde J$ is the derivative of $\{Df(\gamma)\}_{1:r}$ with respect to $\gamma_1$ with $\gamma_0$ profiled out. These equations are $Mf(\gamma)$ plus the penalty, with $M=\mathrm{diag}(1,\tilde J^\T D_U)$, and their derivative is $\Psi=MJ+\varpi_U\,\mathrm{diag}(0,S_U^2)$ to first order. The unit totals of Section~\ref{sec:inference} therefore use $\Psi^{-1}M$ in place of $J_U^{-1}$; when $\varpi_U=0$ and $J$ is nonsingular, $\Psi^{-1}M=J^{-1}$. With $\varpi_U=0$ the estimates agree with those of exact weights to numerical precision. A spectral alternative, which solves the balance equations only along the singular directions of $DJ$ whose singular values exceed a fraction of the largest, behaved like a large ridge penalty in the applications and is not reported further.

\paragraph{Outcome bridge.} The outcome model is $m(i,t)=h(W_i,W_t;\hat\Theta)$ with $h(w,v;\Theta)=\chi(w)^\T\Theta\,\upsilon(v)$, where $\hat\Theta$ solves
\begin{equation}\label{eq:mom}
\sum_{(i,t)\ \mathrm{untreated}}\tilde\chi(Z_i)\,\{Y_{it}-\chi(W_i)^\T\Theta\,\upsilon(W_t)\}\,\tilde\upsilon(Z_t)^\T=0,
\end{equation}
where the sum is over the untreated cells of the contrast, after removal of additive unit and period effects, which do not affect (\ref{eq:tau}). Equation (\ref{eq:mom}) uses the first proxies as instruments for the second. Let $\chi(W_i)$ and $\tilde\chi(Z_i)$ be the $r$ pairs of canonical variates of $W_i$ and $Z_i$ over the control units, scaled to have unit sums of squares over those units, and let $\upsilon(W_t)$ and $\tilde\upsilon(Z_t)$ be those of $W_t$ and $Z_t$ over the $T=T_0+T_1$ periods of the contrast. In these coordinates (\ref{eq:mom}) is the linear system $\Xi\,\mathrm{vec}(\Theta)=\Xi_Y$, with
\[
\Xi=\sum_{(i,t)\ \mathrm{untreated}}\{\tilde\upsilon(Z_t)\upsilon(W_t)^\T\}\otimes\{\tilde\chi(Z_i)\chi(W_i)^\T\},\qquad \Xi_Y=\sum_{(i,t)\ \mathrm{untreated}}Y_{it}\,\tilde\upsilon(Z_t)\otimes\tilde\chi(Z_i),
\]
and the coefficients are
\[
\mathrm{vec}(\hat\Theta)=(\Xi^\T\Xi+\varpi_\Theta I)^{-1}\Xi^\T\Xi_Y,\qquad \varpi_\Theta=\frac{10}{N_0+9-r}\cdot\frac{10}{T+9-r}.
\]
The cells of the control units contribute to $\Xi$ the diagonal matrix of the products $\rho_{Uj}\rho_{Tk}$ of the canonical correlations of the two directions, and the cells of the treated units before the date add to it. If only the former were present, the coefficient of the pair $(j,k)$ would be multiplied by $\rho_{Uj}^2\rho_{Tk}^2/(\rho_{Uj}^2\rho_{Tk}^2+\varpi_\Theta)$: by one half when the statistics $(N_0-r-1)\rho_{Uj}^2/(1-\rho_{Uj}^2)$ and $(T-r-1)\rho_{Tk}^2/(1-\rho_{Tk}^2)$ of the pair are both 10, by more when they are larger and by less when they are smaller. No pair is selected, and the bridge is fitted whenever each direction has at least $r+3$ observations. By Proposition~\ref{prop:ridge}(c) the penalty changes the estimator by a term of smaller order when the proxies have fixed strength.

\paragraph{Small directions.} Proxy weights are poorly determined when a direction has few units or periods so that asymptopia in that direction is not a good approximating regime. By default a direction with fewer than 20 control units, or fewer than 20 periods in $\cO$, uses instead weights of the kind used in synthetic difference-in-differences \citep{ark2021}, computed from the cells that supply the first proxies. We call these fallback weights and denote them by $\omega^{\rm S}$ and $\lambda^{\rm S}$; they are
\begin{align}
\omega^{\rm S}&=\arg\min_{\omega_0,\ \omega\in\Delta(\cC)}\ \sum_{t\in\mathcal B_Z}\Big(\omega_0+\sum_{j\in\cC}\omega_jY_{jt}-\frac1{N_1}\sum_{i\in\cT}Y_{it}\Big)^2+\zeta_U^2\,|\mathcal B_Z|\,\|\omega\|^2,\label{eq:w}\\
\lambda^{\rm S}&=\arg\min_{\lambda_0,\ \lambda\in\Delta(\cO)}\ \sum_{j\in\mathcal H_Z}\Big(\lambda_0+\sum_{t\in\cO}\lambda_tY_{jt}-\frac1{T_1}\sum_{t\in\cM}Y_{jt}\Big)^2+\zeta_T^2\,|\mathcal H_Z|\,\|\lambda\|^2,\label{eq:l}
\end{align}
where $\Delta(\mathcal S)$ is the set of nonnegative weights on $\mathcal S$ that sum to one and $\zeta_U$ and $\zeta_T$ are the penalties of \citet{ark2021}. These are the unit-weight problem of synthetic difference-in-differences with $\mathcal B_Z$ as the periods before the date, and its time-weight problem with $\mathcal H_Z$ as the control units and $\cO$ as the periods before the date. The choice depends on the layout alone and not on the outcomes, and the analyst is free to choose an alternative fallback threshold according to their setting. The value 20 is a convention.

\paragraph{Covariates.} A covariate of the units that does not change over time, $X_i$, is added to both unit proxies, which become $(Z_i,X_i)$ and $(W_i,X_i)$. The proxy unit weights then depend on $X_i$ and, by (\ref{eq:balU}), balance its mean between the treated and the weighted control units, and the outcome bridge has $X_i$ among its regressors and its instruments, so that the association of $X_i$ with the untreated outcome may vary with the time proxies. A covariate of the periods, such as a seasonal term, is added to both time proxies in the same way. Formally $X_i$ is a part of the unit component that is observed without error, and the results of Sections~\ref{sec:consistency} and~\ref{sec:inference} apply with bridges that are functions of the covariates as well, overlap being required given them. In a direction that uses the fallback weights, which are computed from outcomes alone, a covariate enters through the outcome bridge only. Covariates that vary over both units and periods, which the intervention may affect, are not considered.

\paragraph{Proxy strength.} As a diagnostic we report for each direction a statistic, $F_{U1}$ for the units and $F_{T1}$ for the periods, computed outside the contrast from the leading canonical correlation between the two sets of proxies, on the scale of the first-stage $F$ statistic of instrumental variables \citep{staigerstock}. Let $\rho_{U1}$ be the leading canonical correlation between $Z_i$ and $W_i$ over the proxy units $\mathcal H_Z\cup\mathcal H_W$, and let $F_{U1}=(N_0-r-1)\rho_{U1}^2/(1-\rho_{U1}^2)$, the value that this correlation would give among the $N_0$ control units; $F_{T1}$ is defined in the same way from $Z_t$ and $W_t$ over the periods of $\mathcal B_Z\cup\mathcal B_W$. A value below about 10 indicates that the proxy weights of that direction may leave appreciable bias; a larger value does not by itself ensure accurate coverage (Section~\ref{sec:strengthnum}). We also give the number of canonical correlations with a statistic of at least 10; if it is smaller than the number of proxies, a dimension of the latent component may not be fully adjusted for.

With equal weights and no bridge, (\ref{eq:est2}) is difference-in-differences, and with fallback weights in both directions and no bridge it is synthetic difference-in-differences computed within the layout.

\subsection{Assumptions}\label{sec:assump}

Let $G_a$ be the law of $\eta_i$ given $A_i=a$ and $F_p$ the law of $\xi_t$ in periods with $P_t=p$. Write $\xi=(\xi_1,\ldots,\xi_T)$, $\eta=(\eta_1,\ldots,\eta_N)$ and $A=(A_1,\ldots,A_N)$. The record of unit $i$ is $(A_i,\eta_i,\varepsilon_{i1},\ldots,\varepsilon_{iT})$ and that of period $t$ is $(\xi_t,\varepsilon_{1t},\ldots,\varepsilon_{Nt})$. For sets $\mathcal S$ of periods and $\mathcal G$ of units, $\varepsilon_{i,\mathcal S}=(\varepsilon_{is}:s\in\mathcal S)$ and $\varepsilon_{\mathcal G,t}=(\varepsilon_{jt}:j\in\mathcal G)$. The time components of the proxy periods and the unit components of the proxy units are held fixed. Where both dimensions are sampled (Proposition~\ref{pr:twoway}(c), Theorem~\ref{th:NT}, the first part of Proposition~\ref{prop:anyweights} and parts (iii) and (iv) of Theorem~\ref{thm:clt}), $(\eta,A)$ is taken to be independent of $\xi$, as in the model of \citet{ai2025}, so that $G_a$ and $F_p$ do not depend on the components of the other dimension.

\begin{assumption}[Independent units]\label{as:units}
Given $\xi$, the unit records are independent and, given $A_i$, identically distributed.
\end{assumption}

\begin{assumption}[Independent periods]\label{as:periods}
Given $(\eta,A)$, the period records are independent, with one law before the treatment date and one law after it.
\end{assumption}

\begin{assumption}[Unit direction]\label{as:U}
For every $i\in\cC\cup\cT$: (a) $(\varepsilon_{i1},\ldots,\varepsilon_{iT})\indep A_i\mid(\eta_i,\xi)$; (b) $\varepsilon_{i,\mathcal B_Z}\indep(\varepsilon_{i,\mathcal B_W},\varepsilon_{i,\cO\cup\cM})\mid(\eta_i,A_i,\xi)$; and (c) $G_1$ has a density with respect to $G_0$ and there is a function $q_U^*$ with $E\{q_U^*(Z^+_i)\mid\eta_i,A_i=0,\xi\}=dG_1/dG_0(\eta_i)$.
\end{assumption}

\begin{assumption}[Time direction]\label{as:T}
For every $t\in\cO\cup\cM$: (a) the law of $(\varepsilon_{1t},\ldots,\varepsilon_{Nt})$ given $(\xi_t,\eta,A)$ is the same before and after the date; (b) $\varepsilon_{\mathcal H_Z,t}\indep(\varepsilon_{\mathcal H_W,t},\varepsilon_{\cC\cup\cT,t})\mid(\xi_t,\eta,A)$; and (c) $F_1$ has a density with respect to $F_0$ and there is a function $q_T^*$ with $E\{q_T^*(Z^+_t)\mid \xi_t,P_t=0,\eta,A\}=dF_1/dF_0(\xi_t)$.
\end{assumption}

Assumptions~\ref{as:U}(a) and~\ref{as:T}(a) together express latent factor ignorability; in particular, Assumption~\ref{as:U}(a) excludes selection into treatment on transitory shocks before the date. Parts (b) state that the noise in the first proxies is independent of that in the second proxies and in the contrast; they hold when the noise is independent across cells given the components and the assignment, as Assumptions~\ref{as:units} and~\ref{as:periods} together imply. Parts (c) require overlap and first proxies that are informative enough to recover a density ratio. The functions $q_U^*$ and $q_T^*$, which we call weighting bridges, are treatment confounding bridges in the sense of \citet{cui2024}, divided by the marginal odds. Assumption~\ref{as:periods} excludes dependence between the time components.

For a function $h(w,v)$ let $(Kh)(\eta,u)=E\{h(W_i,W_t)\mid\eta_i=\eta,\xi_t=u\}$. We call $h$ a two-way outcome bridge up to additive terms if $Kh-\mu$ is the sum of a function of $\eta$ and a function of $u$, terms that cancel in (\ref{eq:est2}); in the linear factor model such a bridge is bilinear. In a limit in which one dimension is fixed, the proxies of that dimension are held fixed and the expectation in $K$ is over those of the other dimension only: with the periods fixed, for example, $E\{h(W_i,W_t)\mid\eta_i,W_t\}-\mu(\eta_i,\xi_t)$ is to be the sum of a function of $\eta_i$ and a constant, for each period $t$ of the contrast. We say that the outcome bridge is correct if the limit of the fitted bridge has this property in the limit considered. A two-way bridge satisfies the conditional moment equation of which (\ref{eq:mom}) is the sample version and, under completeness conditions, is identified by it; unlike a weighting bridge, it requires overlap in only one direction (Proposition~\ref{pr:twoway}).

\paragraph{Comparison with the conditions of earlier analyses.} The assumptions can be compared with those of the two closest analyses. In the nonparametric panel model of \citet{ai2025} the unit components, the time components and the noise are mutually independent, the unit components are independent across units, and the time components and the noise may be autocorrelated if they are stationary; latent factor ignorability is stated for each cell, $D_{it}\indep Y_{it}(0)\mid(\eta_i,\xi_t)$ in our notation, with $D_{it}$ the indicator of a treated cell. Assumption~\ref{as:units} then holds if the noise and the assignment are also independent across units, and Assumption~\ref{as:T}(a) holds because the noise is stationary and independent of the components. Assumption~\ref{as:U}(a) is stronger than their condition: it makes the assignment of a unit independent of its noise in every period, the proxy blocks included, and so excludes selection on transitory shocks before the date. Assumptions~\ref{as:U}(b) and~\ref{as:T}(b) require the noise in the proxy blocks to be independent of that in the contrast, which holds in their model if the noise is independent over time and across units, and approximately if the blocks are separated by gaps and the dependence decays; Assumption~\ref{as:periods} requires time components that are independent across periods, which they do not, and Section~\ref{sec:inference} indicates what changes for dependent series. Parts (c) have no counterpart, because their identification uses no proxies. The theory of the triply robust panel estimator \citep{trop} asks less of the noise, only that it have mean zero given a low-rank component, with treatment in a fixed block and serial correlation allowed, and it treats the weights as fixed, interpreting them as probability limits of estimated weights; its bootstrap resamples units. The weights of TRIP are computed from the panel itself, and parts (a) and (b) of Assumptions~\ref{as:U} and~\ref{as:T} are what allow the proofs to treat them as fixed: the noise that determines the weights is independent of the noise to which they are applied. In return TRIP requires no factor model.

\subsection{The weighting bridges and the two-way outcome bridge}\label{sec:bridgesid}

This subsection gives the results on which the three nuisance functions rest: that a weighting bridge balances the second proxy and is characterized by doing so, and that a two-way outcome bridge exists in models of finite rank, satisfies a conditional moment equation and is identified by it. Here and in the proofs $Z_i$, $W_i$, $Z_t$ and $W_t$ denote any functions of $Z^+_i$, $W^+_i$, $Z^+_t$ and $W^+_t$, so that a weighting bridge may be a function of the whole vector.

\begin{lemma}\label{le:bal}
Let $(\zeta,Z,R)$ have laws $L_0$ and $L_1$ in two populations, the law of $\zeta$ under $L_1$ having density $\ell(\zeta)$ with respect to that under $L_0$. If $\E_1(R\mid\zeta)=\E_0(R\mid\zeta,Z)$ and $\E_0\{q(Z)\mid\zeta\}=\ell(\zeta)$, then $\E_0\{q(Z)R\}=\E_1(R)$.
\end{lemma}

\paragraph{Proof.} Let $r(\zeta)$ be the common conditional mean. Then $\E_0\{q(Z)R\}=\E_0\{q(Z)r(\zeta)\}=\E_0\{\ell(\zeta)r(\zeta)\}=\E_1\{r(\zeta)\}=\E_1(R)$.

\begin{lemma}\label{le:id}
Suppose that Assumption \ref{as:U}(a) and (b) hold, and write $\E_a$ for expectation given $A_i=a$. (a) The function $q_U^*$ of Assumption \ref{as:U}(c) satisfies $\E_0\{q_U^*(Z_i)b(W_i)\}=\E_1\{b(W_i)\}$ for every integrable $b$. (b) If $G_1$ has a density with respect to $G_0$, a function $q$ satisfies these equations for every bounded $b$, and $\E_0\{f(\eta_i)\mid W_i\}=0$ implies $f=0$ for integrable $f$, then $q$ satisfies Assumption \ref{as:U}(c). The same holds in the time direction under Assumption \ref{as:T}(a) and (b), with the periods before and after the date as the two populations.
\end{lemma}

\paragraph{Proof.} (a) Apply Lemma~\ref{le:bal} with $\zeta=\eta_i$ and $R=b(W_i)$. Given $\eta_i$, $W_i$ is a function of the unit's noise in $\mathcal B_W$, whose law does not depend on $A_i$ by Assumption \ref{as:U}(a) and which is independent of $Z_i$ by Assumption \ref{as:U}(b). (b) Let $\bar q(\eta)=\E_0\{q(Z_i)\mid\eta_i=\eta\}$ and $\ell=dG_1/dG_0$. By Assumption \ref{as:U}(b), $\E_0\{q(Z_i)b(W_i)\}=\E_0\{\bar q(\eta_i)b(W_i)\}$, and by Assumption \ref{as:U}(a), $\E_1\{b(W_i)\}=\E_0\{\ell(\eta_i)b(W_i)\}$. Hence $\E_0[\{\bar q(\eta_i)-\ell(\eta_i)\}b(W_i)]=0$ for every $b$, so that $\E_0\{\bar q(\eta_i)-\ell(\eta_i)\mid W_i\}=0$ and $\bar q=\ell$.

Part (b) is Theorem 1.1(i) of \citet{deaner}, whose equation is $\E_0\{q(Z)\mid W\}=f_1(W)/f_0(W)$, read for a treated and an untreated group. With a linear family, $q(z;\gamma)=\gamma^\T\tilde\chi(z)$, the solution of the balance equations gives the weights $\omega=\tilde Z_\cC(\tilde W_\cC^\T\tilde Z_\cC)^{-1}\bar b_\cT$, where $\tilde Z_\cC$ and $\tilde W_\cC$ have rows $\tilde\chi(Z_i)^\T$ and $b(W_i)^\T$ and $\bar b_\cT$ is the mean of $b(W_i)$ over $\cT$.

Let $(Kh)(\eta,u)=\E\{h(W_i,W_t)\mid\eta_i=\eta,\xi_t=u\}$, and let $\E_{ap}$ be expectation over a contrast cell with $A_i=a$ and $P_t=p$.

\begin{proposition}\label{pr:twoway}
Suppose that Assumptions~\ref{as:units}, \ref{as:periods}, \ref{as:U}(a) and~\ref{as:T}(a) hold.

(a) If $\mu(\eta,u)=\alpha(\eta)+\beta(u)+\sum_{k\le r_0}\sigma_k\phi_k(\eta)\psi_k(u)$ with $r_0$ finite, and there are functions $h^U_k$ and $h^T_k$ with $E\{h^U_k(W_i)\mid\eta_i\}=\phi_k(\eta_i)$ and $E\{h^T_k(W_t)\mid \xi_t\}=\psi_k(\xi_t)$, then $h(w,v)=\sum_k\sigma_kh^U_k(w)h^T_k(v)$ is a two-way outcome bridge up to additive terms.

(b) A two-way outcome bridge, that is, a function $h$ with $Kh=\mu$, satisfies
\begin{equation}\label{eq:cmr}
E_{ap}\{Y_{it}-h(W_i,W_t)\mid Z_i,Z_t\}=0\qquad\text{for }(a,p)=(0,0),(0,1),(1,0).
\end{equation}

(c) Suppose that $h$ satisfies (\ref{eq:cmr}), that $Z_i$ is complete for $\eta_i$ in each group of units, and that $Z_t$ is complete for $\xi_t$ before and after the date. Then $Kh=\mu$ almost everywhere under $G_a\times F_p$ for the three untreated blocks. If also $G_1$ has a density with respect to $G_0$, or $F_1$ has a density with respect to $F_0$, then $Kh=\mu$ almost everywhere under $G_1\times F_1$, and the mean of the untreated outcome over the treated cells is that of $h(W_i,W_t)$.
\end{proposition}

\paragraph{Proof.} (a) Under Assumption \ref{as:units}, $W_i$ and $W_t$ are independent given the components, so that $\E\{h^U_k(W_i)h^T_k(W_t)\mid\eta_i,\xi_t\}=\phi_k(\eta_i)\psi_k(\xi_t)$, and $Kh-\mu=-\alpha-\beta$. (b) Fix an untreated block. Given $(\eta_i,\xi_t)$, the noise of the cell and the proxy $W_i$ are independent of $Z_i$ by Assumption \ref{as:periods}, since they come from other periods, and of $Z_t$ by Assumption \ref{as:units}, since it comes from other units; $W_t$ is independent of $Z_t$ and of $Z_i$ by Assumption \ref{as:units}. By Assumptions \ref{as:U}(a) and \ref{as:T}(a) these laws do not depend on $(a,p)$. Hence $\E_{ap}\{Y_{it}-h(W_i,W_t)\mid Z_i,Z_t,\eta_i,\xi_t\}=(\mu-Kh)(\eta_i,\xi_t)$, which is zero for a bridge. (c) By the same calculation, the conditional moment equation gives $\E_{ap}\{(\mu-Kh)(\eta_i,\xi_t)\mid Z_i,Z_t\}=0$. Since $(\eta_i,Z_i)$ and $(\xi_t,Z_t)$ are independent, this conditional expectation is the tensor product of the operators $f\mapsto\E_a\{f(\eta_i)\mid Z_i\}$ and $f\mapsto\E_p\{f(\xi_t)\mid Z_t\}$. Each is one-to-one by the completeness conditions, and so is the product: if it annihilates $f(\eta,u)$, the second operator applied to $f(\eta,\cdot)$ is annihilated by the first for almost every value of $Z_t$, hence vanishes, and then $f(\eta,\cdot)=0$ for almost every $\eta$. So $\mu=Kh$ almost everywhere under $G_a\times F_p$. If $G_1$ has a density with respect to $G_0$, a null set of $G_0\times F_1$ is a null set of $G_1\times F_1$; if $F_1$ has a density with respect to $F_0$, the same holds with $G_1\times F_0$. Finally $\E_{11}\{h(W_i,W_t)\}=\E_{11}\{(Kh)(\eta_i,\xi_t)\}=\E_{11}\{\mu(\eta_i,\xi_t)\}$.

In the linear factor model $\mu(\eta,u)=\eta^\T u$ with $\E(W_i\mid\eta_i)=\Lambda_W\eta_i$ and $\E(W_t\mid \xi_t)=\Gamma_W\xi_t$, the bridge is $h(w,v)=w^\T\Theta v$ with $\Lambda_W^\T\Theta\,\Gamma_W=I$, which requires at least as many proxy periods and proxy units as components.

\begin{proposition}\label{pr:bil}
Let $h(w,v;\Theta)=\chi(w)^\T\Theta\,\upsilon(v)$, let $\hat\Theta$ solve (\ref{eq:mom}) over the block $\cC\times\cO$ alone, and let $\tilde W_\cC$, $\tilde Z_\cC$, $\tilde W_\cO$, $\tilde Z_\cO$ have rows $\chi(W_i)^\T$, $\tilde\chi(Z_i)^\T$, $\upsilon(W_t)^\T$, $\tilde\upsilon(Z_t)^\T$, with $\tilde Z_\cC^\T\tilde W_\cC$ and $\tilde W_\cO^\T\tilde Z_\cO$ nonsingular. Then $\hat\Theta=(\tilde Z_\cC^\T\tilde W_\cC)^{-1}\tilde Z_\cC^\T Y_{\cC\cO}\tilde Z_\cO(\tilde W_\cO^\T\tilde Z_\cO)^{-1}$, and the predicted mean over the treated cells is
\[
\bar\chi_\cT^\T\,\hat\Theta\,\bar\upsilon_\cM=\omega^{L\T}\,Y_{\cC\cO}\,\lambda^L,\qquad \omega^L=\tilde Z_\cC(\tilde W_\cC^\T\tilde Z_\cC)^{-1}\bar\chi_\cT,\quad\lambda^L=\tilde Z_\cO(\tilde W_\cO^\T\tilde Z_\cO)^{-1}\bar\upsilon_\cM ,
\]
where $\bar\chi_\cT$ and $\bar\upsilon_\cM$ are the means of $\chi(W_i)$ over $\cT$ and of $\upsilon(W_t)$ over $\cM$.
\end{proposition}

\paragraph{Proof.} Over a rectangular block the moment equation reads $\tilde Z_\cC^\T Y_{\cC\cO}\tilde Z_\cO=\tilde Z_\cC^\T\tilde W_\cC\,\Theta\,\tilde W_\cO^\T\tilde Z_\cO$. Solve for $\Theta$ and multiply by $\bar\chi_\cT^\T$ on the left and $\bar\upsilon_\cM$ on the right.

The weights $\omega^L$ and $\lambda^L$ balance $\chi(W_i)$ and $\upsilon(W_t)$ exactly. In the linear factor model the estimator $\bar Y_{\cT\cM}-\omega^{L\T}Y_{\cC\cO}\lambda^L$ has error close to $\bar\eta_\cT^\T\Delta^T+\Delta^{U\T}\bar \xi_\cM-\Delta^{U\T}\Delta^T$, where $\Delta^U$ and $\Delta^T$ are the imbalances of the unit and time components left by the two sets of weights. It is of first order in each imbalance, so that both directions must be right, whereas the interaction form keeps only the product. In general the moment equation is linear in $\Theta$: with $\otimes$ the Kronecker product, it reads $\sum\{\tilde\upsilon(Z_t)\otimes\tilde\chi(Z_i)\}\{\upsilon(W_t)\otimes\chi(W_i)\}^\T\mathrm{vec}(\Theta)=\sum\{\tilde\upsilon(Z_t)\otimes\tilde\chi(Z_i)\}Y_{it}$, the sums being over the untreated contrast cells. With more instruments than basis functions, or a system that is close to singular, one may minimize the squared norm of the moment plus a ridge penalty, as \citet{deaner} and \citet{ikm} do in one direction.

\subsection{Other proxies}\label{sec:otherproxies}

Blocks of the outcome are one source of proxies, convenient because their noise is independent of that of the contrast by construction, but they are not the only one. The proofs use the proxies only through parts (a) and (b) of Assumptions~\ref{as:U} and~\ref{as:T} and through Assumptions~\ref{as:units} and~\ref{as:periods}, with the records of the units and periods extended to include the proxies. For general proxies parts (a) and (b) read $(Z_i,W_i,\varepsilon_{i,\cO\cup\cM})\indep A_i\mid(\eta_i,\xi)$ and $Z_i\indep(W_i,\varepsilon_{i,\cO\cup\cM})\mid(\eta_i,A_i,\xi)$ for units, and the corresponding statements for periods, with $(Z_t,W_t,\varepsilon_{\cC\cup\cT,t})$, $P_t$ and $\xi_t$ in place of $(Z_i,W_i,\varepsilon_{i,\cO\cup\cM})$, $A_i$ and $\eta_i$. Any variables with these properties may serve. A unit proxy may be a covariate measured before the date, another outcome of the unit, or the outcome in other periods; a time proxy may be another variable of the proxy units in the period, or an aggregate series from outside the panel. Two requirements matter in practice. The proxies must not be affected by the treatment, so that unit proxies are measured before the date and time proxies on untreated units. And the noise of $Z$ must be independent of that of $W$ and of the contrast, so that $Z$ and $W$ are different variables, or the same variable in different periods for units or on different units for periods; a covariate measured without error, such as the population of a county, may enter both as part of the component. Proxies of another kind can help when blocks of the outcome are weak, for example when the components that drive selection are poorly measured by the outcome in the proxy blocks, provided that they are themselves related to those components. The application of Section~\ref{sec:apps} adds covariates to the unit proxies in this way.

\subsection{TRIP and the other members of the class}\label{sec:tripmembers}

In its default form TRIP has the shape of synthetic difference-in-differences, and differs from it and from the other members of Table~\ref{tab:members} in how each part is obtained and in what is known about it. Synthetic control and synthetic difference-in-differences fit weights by constrained least squares to the outcomes that the weights are then applied to. Such weights also fit the noise, they are restricted to the convex hull of the untreated units, and their theory assumes a linear factor model with both dimensions large. The weights of TRIP are functions of one set of proxies that balance a second set with independent noise, so that they balance the latent component itself; the mean $\mu$ is unrestricted; and one large dimension suffices. Log-linear weights are positive and sum to one, so that, like synthetic control weights, they can balance only proxy means of the treated units that lie within the convex hull of those of the control units. The triply robust panel estimator combines kernel weights and a low-rank model with tuning parameters chosen by cross-validation, and its triple robustness is a bound on the bias under a linear factor model. Each part of TRIP has a condition under which it identifies the effect in the nonparametric model and a parametric working model, nothing is tuned, and Section~\ref{sec:inference} gives a limiting distribution under the union of the working models. Proxy controls use the unit direction only and proximal synthetic control the time direction only, and each is TRIP with the other weights equal. TRIP has costs. Cells are reserved for proxies, which is wasteful in small panels; weighting bridges must exist, which requires overlap and proxies that are informative about every component; the noise in the proxy blocks must be independent of the noise in the contrast, which with serially dependent noise requires blocks that are separated in time; and with weak proxies the balance equations can be unstable or have no solution.

\section{Consistency}\label{sec:consistency}

\subsection{Three limits}\label{sec:limits}

The results of this section are for nuisance estimators of the form of Section~\ref{sec:layout}. The default estimators, with either kind of weights, have this form (Lemma~\ref{le:kkt}).

\begin{assumption}[Regularity]\label{as:R}
In the limit considered, $(\hat\theta_U,\hat\theta_T,\hat\Theta)$ converges in probability to a limit $(\theta_U^\dagger,\theta_T^\dagger,\Theta^\dagger)$; $q_U$, $q_T$ and $h$ are continuous in their parameters with envelopes that have finite second moments, and the sample means in the proofs converge uniformly in a neighbourhood of the limit; the residuals have bounded conditional variances; and the average over the treated cells of the deviations of the effects from their expectations given the components converges to zero in probability.
\end{assumption}

The limits need not be bridge functions; that is, the nuisance models may be misspecified.

\begin{theorem}[Many units and periods]\label{th:NT}
Suppose that Assumptions~\ref{as:units}, \ref{as:periods}, \ref{as:U}(a), \ref{as:T}(a) and~\ref{as:R} hold, and let $N_0$, $N_1$, $T_0$ and $T_1$ increase. Let $\bar q_U(\eta)=E\{q_U(Z^+_i;\theta_U^\dagger)\mid\eta_i=\eta,A_i=0\}$ and $\bar q_T(u)=E\{q_T(Z^+_t;\theta_T^\dagger)\mid \xi_t=u,P_t=0\}$, and suppose that $\mu-Kh(\cdot,\cdot\,;\Theta^\dagger)=\alpha(\eta)+\beta(u)+\sum_{k\le r_0}\sigma_k\phi_k(\eta)\psi_k(u)$ with $r_0$ finite and finite second moments. Then
\[
\hat\tau-\tau_{UT}\to\sum_{k\le r_0}\sigma_k\,\Delta^U_k\,\Delta^T_k\quad\text{in probability},
\]
where $\Delta^U_k=E_{G_1}(\phi_k)-E_{G_0}(\bar q_U\phi_k)$ and $\Delta^T_k=E_{F_1}(\psi_k)-E_{F_0}(\bar q_T\psi_k)$. The limit is zero if the outcome bridge is correct, or $\bar q_U=dG_1/dG_0$, or $\bar q_T=dF_1/dF_0$.
\end{theorem}

Theorem~\ref{th:NT} is the large-sample counterpart of (\ref{eq:bias}) when the three nuisance functions are estimated from proxies. When only one dimension is large, the weights of the other can no longer be relied upon, and what remains is double robustness. The estimator is then consistent if the weights of the large dimension are correct, by Theorems~\ref{th:N} and~\ref{th:T}, or if the outcome bridge is correct, by Proposition~\ref{prop:anyweights}.

\begin{theorem}[Many units]\label{th:N}
Suppose that Assumptions~\ref{as:units}, \ref{as:U} and~\ref{as:R} hold, with $q_U^*=q_U(\cdot\,;\theta_U^\dagger)$, and let $N_0$ and $N_1$ increase with the periods fixed. Then $\hat\tau-\tau_U$ converges to zero in probability, for any time weights that sum to one and are functions of the outcomes of the proxy units, and for any limit $\Theta^\dagger$.
\end{theorem}

\begin{theorem}[Many periods]\label{th:T}
Suppose that Assumptions~\ref{as:periods}, \ref{as:T} and~\ref{as:R} hold, with $q_T^*=q_T(\cdot\,;\theta_T^\dagger)$, and let $T_0$ and $T_1$ increase with the units fixed. Then $\hat\tau-\tau_T$ converges to zero in probability, for any unit weights that sum to one and are functions of the outcomes in the proxy blocks, and for any limit $\Theta^\dagger$.
\end{theorem}

Theorem~\ref{th:N} places no restriction on $g$, makes no assumption about the time direction and allows the outcome bridge to be misspecified; $\cO$ and $\cM$ may each consist of a single period. In each theorem the condition on the weights is that their limit is a weighting bridge, which for the default proxy weights is the log-linear model of Section~\ref{sec:trip}.

\begin{proposition}[Outcome route]\label{prop:anyweights}
Suppose that the outcome bridge is correct in the limit considered. Then $\hat\tau$ is consistent for $\tau_{UT}$ under Assumptions~\ref{as:units}, \ref{as:periods}, \ref{as:U}(a), \ref{as:T}(a) and~\ref{as:R} when $N_0$, $N_1$, $T_0$ and $T_1$ increase; for $\tau_U$ under Assumptions~\ref{as:units}, \ref{as:U}(a) and (b) and~\ref{as:R} when $N_0$ and $N_1$ increase with the periods fixed; and for $\tau_T$ under Assumptions~\ref{as:periods}, \ref{as:T}(a) and (b) and~\ref{as:R} when $T_0$ and $T_1$ increase with the units fixed. This holds for any unit weights that sum to one and are functions of $(Z^+_i)$ and any time weights that sum to one and are functions of $(Z^+_t)$, provided that, in a dimension that increases, the sum of the squares of the weights converges to zero and the sum of their absolute values is bounded, in probability; in particular for the proxy weights with any penalties and, under this proviso, for the fallback weights and for any rule that chooses between them on the basis of the proxies.
\end{proposition}

When the proxy weights of a direction solve their balance equations exactly, the default bridge drops out of (\ref{eq:est2}), and a further route to consistency is available. We say that the outcome model is correct in the unit direction if, up to additive terms, $\mu(\eta,u)=\sum_{k\le r_0}\sigma_k\phi_k(\eta)\psi_k(u)$ with each $\phi_k$ a linear combination of the components of $E\{b(W_i)\mid\eta_i=\eta\}$, and in the time direction if the same holds for the $\psi_k$ and $E\{d(W_t)\mid \xi_t=u\}$. The estimator is then consistent in a limit in which that direction is large, whether or not the limit of its weights is a weighting bridge. The following results make this precise; their proofs are in Appendix~\ref{app:proofs}.

\begin{proposition}\label{pr:collapse}
Let $h(w,v;\Theta)=\chi(w)^\T\Theta\,\upsilon(v)$. If the unit weights balance $\chi$ exactly, $\sum_{i\in\cC}\omega_i\chi(W_i)=N_1^{-1}\sum_{i\in\cT}\chi(W_i)$, or the time weights balance $\upsilon$ exactly, then (\ref{eq:est2}) equals $\sum_{i,t}\pi^\omega_i\pi^\lambda_tY_{it}$ for every $\Theta$.
\end{proposition}

\begin{proposition}\label{pr:onedim}
Suppose that Assumptions~\ref{as:units}, \ref{as:U}(a) and (b) and~\ref{as:R} hold, that $\mu(\eta,u)=\alpha(\eta)+\beta(u)+\sum_{k\le r_0}\sigma_k\phi_k(\eta)\psi_k(u)$ with $r_0$ finite, that each $\phi_k$ is a linear combination of the components of $E\{b(W_i)\mid\eta_i\}$, that the unit weights solve (\ref{eq:balU}), and that the bridge is $\chi(w)^\T\Theta\,\upsilon(v)$ with the components of $\chi$ linear combinations of those of $b$, as for the default estimators, so that by Proposition~\ref{pr:collapse} it drops out of the estimator. Let $N_0$ and $N_1$ increase with the periods fixed. Then $\hat\tau-\tau$ converges to zero in probability, for any time weights as in Theorem~\ref{th:N}, whether or not $q_U(\cdot\,;\theta_U^\dagger)$ is a weighting bridge. The same holds with units and periods exchanged, if each $\psi_k$ is a linear combination of the components of $E\{d(W_t)\mid \xi_t\}$, the time weights solve (\ref{eq:balT}) and the components of $\upsilon$ are linear combinations of those of $d$.
\end{proposition}

These results explain the use of fallback weights. The weighting bridge of a direction can be recovered only as the number of its units or periods increases, so that no weights for a small direction carry a large-sample guarantee, and Theorems~\ref{th:N} and~\ref{th:T} allow any weights of the form of Section~\ref{sec:layout} there. A direction whose size increases eventually uses the proxy weights, so that TRIP with its default estimators satisfies whichever of Theorems~\ref{th:NT} to~\ref{th:T} corresponds to the limit.

The penalties of the default estimators change the estimator by terms of smaller order under the conditions of the following proposition, which is proved in Appendix~\ref{app:penalized}.

\begin{proposition}[Penalized weights and bridge]\label{prop:ridge}
(a) If $\varpi_U>0$ and no component of $Z_i$ is constant over $\cC$, then (\ref{eq:ridge}) has a minimizer, and the weights are positive and sum to one. (b) Suppose that Assumption~\ref{as:R} holds for the penalized weights, that the derivative of the limiting balance equations is nonsingular at the limit $\gamma^\dagger$ of their parameter, and that $N_0^{1/2}\varpi_U\to0$ as $N_0$ increases. Then $\gamma^\dagger$ solves the limiting balance equations, (\ref{eq:balU}) has, with probability tending to one, a solution that converges to $\gamma^\dagger$, and the estimators with the penalized weights and with that solution differ by $o_p(N_0^{-1/2})$; the same holds for the time weights. (c) Let $\Xi$, $\Xi_Y$ and $\varpi_\Theta$ be as in Section~\ref{sec:trip}, with $r\le9$, and let $N=N_0+N_1$. Suppose that the smallest singular value of $\Xi$ exceeds a constant $c>0$ with probability tending to one; that $\sum_{i,t}Y_{it}^2=O_p(NT)$, the sum being over the cells of the contrast after removal of the unit and period effects; that $N_1/N_0$ is bounded and $\sum_{i\in\cT}\{\|\chi(W_i)\|^2+\|\tilde\chi(Z_i)\|^2\}=O_p(N_1/N_0)$; and that $\sum_{i\in\cC}\omega_i^2=O_p(N_0^{-1})$ and $\sum_{t\in\cO}\lambda_t^2=O_p(T_0^{-1})$. Then the estimators with the penalized coefficients of the bridge and with the solution of (\ref{eq:mom}) differ by $O_p\{N_0^{-1}T^{-1/2}(T_0^{-1/2}+T_1^{-1/2})\}$.
\end{proposition}

Two qualifications apply. The results for the bridge are for proxies of fixed strength; when they are weak, the penalty shrinks the bridge towards zero and its correction is incomplete. And when the proxies of a large direction are weak, the estimator relies on the bridge.

\subsection{A fixed number of periods}\label{sec:fixedT}

We now consider many units and a fixed number of periods. Theorem~\ref{th:N} requires unit weights whose conditional mean given the latent component is the density ratio $dG_1/dG_0$, and weights obtained by balancing a unit's earlier outcomes do not in general have this property. Let $Y^-_i$ be the vector of the outcomes of unit $i$ in the periods before the date, or in any subset of them, and let $E_a$ denote expectation given $A_i=a$ and the time components.

\begin{proposition}[Balancing earlier outcomes]\label{prop:earlier}
Suppose that Assumptions~\ref{as:units} and~\ref{as:U}(a) hold and that the periods are fixed. Let $\ell=dG_1/dG_0$, let $q$ be a function with $E_0\{q(Y^-_i)^2\}<\infty$, let $\bar q(\eta)=E_0\{q(Y^-_i)\mid\eta_i=\eta\}$, and suppose that $E_0\{\ell(\eta_i)^2\}<\infty$.

(a) For every $\phi$ with $E_0\{\phi(\eta_i)^2\}<\infty$, $E_1\{\phi(\eta_i)\}-E_0\{q(Y^-_i)\phi(\eta_i)\}=E_0[\{\ell(\eta_i)-\bar q(\eta_i)\}\phi(\eta_i)]$, which vanishes for all such $\phi$ if and only if $\bar q=\ell$.

(b) If $q$ balances the distribution of the earlier outcomes, that is, $E_0\{q(Y^-_i)b(Y^-_i)\}=E_1\{b(Y^-_i)\}$ for every bounded $b$, then $\bar q=\ell$ if and only if $\ell(\eta_i)$ is, with probability one, a function of $Y^-_i$.

(c) If, given $\eta_i$, $Y^-_i$ has a density that is positive everywhere, the condition in (b) holds only if $G_1=G_0$.

\end{proposition}

Part (b) covers methods that adjust for earlier outcomes as if they were the confounder: matching on them, as in the matched-units estimator of \citet{ai2025} when the number of periods is fixed; weighting by the odds of treatment given them; and kernel weights centred at each treated unit, such as those of \citet{trop}, as their bandwidth decreases. Such weights estimate the density ratio of the earlier outcomes, which by (b) and (c) is not that of the latent component unless the earlier outcomes determine the component, as they do when their number increases. By (a), a component $\phi(\eta_i)$ of the untreated mean that is present only after the treatment date then adds $E_0\{(\ell-\bar q)\phi\}$ to the limiting error of an estimator of the form (\ref{eq:tau}) with such unit weights and no outcome model, whatever its time weights.

The proxy weights of TRIP are functions of $Z_i$ and balance $W_i$, whose noise is independent of that of $Z_i$; when their limit is a weighting bridge, their conditional mean given $\eta_i$ is $\ell$, and Theorem~\ref{th:N} applies with $\phi$ unrestricted. The kernel weights and the low-rank term of the estimator of \citet{trop} are functions of earlier outcomes when the number of periods is fixed. We have not derived its limit, but in the simulations of Section~\ref{sec:calib} with a component that is present only after the treatment date its error was almost entirely bias at every tuning value tried.

\section{Asymptotic distribution and inference}\label{sec:inference}

We first consider a single split, and suppose that the nuisance estimators are defined by estimating equations. That is, $(\hat\theta_U,\hat\theta_T,\hat\Theta)$ solves
\begin{equation}\label{eq:ee}
\sum_{i\in\cC\cup\cT}\Phi_{U,i}(\theta_U)=0,\qquad\sum_{t\in\cO\cup\cM}\Phi_{T,t}(\theta_T)=0,\qquad\sum_{(i,t)\ \mathrm{untreated}}\Phi_{\Theta,it}(\Theta)=0,
\end{equation}
where $\Phi_{U,i}$ is a function of $A_i$ and of the outcomes of unit $i$ in the proxy blocks, $\Phi_{T,t}$ is a function of $P_t$ and of the outcomes of the proxy units in period $t$, and $\Phi_{\Theta,it}$ is a function of $Y_{it}$ and of the proxies of unit $i$ and of period $t$, the third sum being over the untreated cells of the contrast. The default estimators have this form, with $\Phi_{U,i}=\omega_i(\gamma)b(W_i)$ for $i\in\cC$ and $\Phi_{U,i}=-b(W_i)/N_1$ for $i\in\cT$, $\Phi_{T,t}$ defined in the same way from (\ref{eq:balT}), and $\Phi_{\Theta,it}$ the summand of (\ref{eq:mom}). So do weights with another link or other balance functions, and bridges that are not linear in their parameters (Appendix~\ref{sec:generalee}).

Let $J_U$, $J_T$ and $J_\Theta$ be the derivative matrices of the left sides of (\ref{eq:ee}), let $r_{it}=Y_{it}-h(W_i,W_t;\hat\Theta)$, and let $H_{U,t}$, $H_{T,i}$ and $H_\Theta$ be the derivatives of $\sum_i\pi^\omega_ir_{it}$ with respect to $\theta_U$, of $\sum_t\pi^\lambda_tr_{it}$ with respect to $\theta_T$ and of $\hat\tau$ with respect to $\Theta$. To first order, the contribution of cell $(i,t)$ to the error of $\hat\tau$ is
\begin{equation}\label{eq:cell}
x_{it}=\pi^\omega_i\pi^\lambda_tr_{it}-H_\Theta^\T J_\Theta^{-1}\Phi_{\Theta,it}-\pi^\lambda_tH_{U,t}^\T J_U^{-1}\Phi_{U,i}-\pi^\omega_iH_{T,i}^\T J_T^{-1}\Phi_{T,t},
\end{equation}
with $\Phi_{\Theta,it}=0$ in a treated cell. The first term is the direct contribution of the cell, and the others account for estimation of the bridge, of the unit weights and of the time weights. The unit total and the period total are the row and column sums,
\begin{equation}\label{eq:totals}
a_i=\sum_tx_{it},\qquad b_t=\sum_ix_{it},
\end{equation}
in which, by (\ref{eq:ee}), the last term of (\ref{eq:cell}) does not enter $a_i$ and the third does not enter $b_t$. For weights that are not defined by an estimating equation, such as the fallback weights, the corresponding term of (\ref{eq:cell}) is omitted. Under the default rule such weights are used only in a direction that the limit holds fixed; they are then fixed given what Theorem~\ref{thm:clt} conditions on, and no correction is needed (Appendix~\ref{sec:fixedw}).

Let
\begin{align*}
\hat V_U&=\sum_{a=0}^1\frac{N_a}{N_a-1}\sum_{i:A_i=a}(a_i-\bar a_a)^2,\qquad\hat V_T=\sum_{p=0}^1\frac{T_p}{T_p-1}\sum_{t:P_t=p}(b_t-\bar b_p)^2,\\
\hat V_C&=\sum_{a=0}^1\sum_{p=0}^1\frac{N_aT_p}{N_aT_p-1}\sum_{i:A_i=a}\ \sum_{t:P_t=p}(x_{it}-\bar x_{ap})^2,
\end{align*}
where $\bar a_a$, $\bar b_p$ and $\bar x_{ap}$ are the means over the corresponding groups of units, of periods and of cells. Here $\hat V_U$ estimates the variance of a sum over units and $\hat V_T$ that of a sum over periods, while $\hat V_C$ estimates the variance of the part of the error that is specific to cells, which $\hat V_U$ and $\hat V_T$ both include. The variance estimator is
\begin{equation}\label{eq:vhat}
\hat V=\hat V_U+\hat V_T-\min(\hat V_U,\hat V_T,\hat V_C),
\end{equation}
the largest of $\hat V_U$, $\hat V_T$ and the two-way form $\hat V_U+\hat V_T-\hat V_C$ familiar from inference with two-way clustering \citep{cgm2011}. The interval is $\hat\tau\pm z_{1-\alpha/2}\hat V^{1/2}$. In the implementation $\hat V_T$ and $\hat V_C$ are computed with Bartlett weights at lags up to two, within the periods before and after the date, as a precaution against weak dependence between periods, which the theory given here does not cover. Without the lagged terms the two are the expressions displayed above. With independent periods the autocovariances that this adds converge to zero, and Theorem~\ref{thm:clt} is unaffected. With few periods the estimate of the variance over periods is smaller on average with the lagged terms than without them, so that the interval, which is never shorter than that based on $\hat V_U$, is less conservative.

The next theorem shows that this one variance calculation serves the three limits. We say that the unit direction is correct if the limit of the unit weights is a weighting bridge, or if the unit weights solve balance equations of the form (\ref{eq:balU}) and the outcome model is correct in that direction (Section~\ref{sec:limits}); the time direction is defined likewise. Assumption~\ref{as:R} is strengthened by differentiability and moment conditions given in Appendix~\ref{sec:proofclt}. The proxies are taken to be given functions of the cells from which they are computed; the estimation of their loadings is treated below.

\begin{table}[t]
\caption{Estimands, conditions for consistency and variance estimators of TRIP in the three limits. A direction is correct if its weights or the outcome model in that direction is correct}\label{tab:estimands}
\centering\footnotesize
\begin{tabular}{llll}
Limit & Estimand & Consistent if one is correct & Variance\\[3pt]
Both many & $\tau_{UT}$ & unit direction, time direction, bridge & $\hat V_U+\hat V_T-\hat V_C$\\
Many units & $\tau_U$ & unit direction, bridge & $\hat V_U$, given time components\\
Many periods & $\tau_T$ & time direction, bridge & $\hat V_T$, given unit components\\
\end{tabular}
\par\smallskip{\footnotesize The interval uses $\hat V$ of (\ref{eq:vhat}), which is at least each of these. Coverage given the components of the fixed dimension implies coverage of the same estimand unconditionally. With one treated unit the placebo variance is used.}
\end{table}

\begin{theorem}\label{thm:clt}
Suppose that the nuisance estimators solve equations of the form (\ref{eq:ee}), under the assumptions of Section~\ref{sec:consistency} for the limit concerned and the regularity conditions of Appendix~\ref{sec:proofclt}.

(i) Many units. If the unit direction is correct, or the outcome bridge is correct, then $\hat V_U^{-1/2}(\hat\tau-\tau_U)$ converges in law to a standard normal variable, given the time components and the outcomes of the proxy units, as $N_0$ and $N_1$ increase with the periods fixed.

(ii) Many periods. If the time direction is correct, or the outcome bridge is correct, the same holds for $\hat V_T^{-1/2}(\hat\tau-\tau_T)$, given the unit components and the outcomes in the proxy blocks, as $T_0$ and $T_1$ increase with the units fixed.

(iii) Many units and periods. Suppose that the noise is independent across cells given the components and that the unit direction, the time direction or the outcome bridge is correct. Then $\hat\tau-\tau_{UT}=\sum_ia^\circ_i+\sum_tb^\circ_t+x^\circ_{NT}$ up to terms of smaller order, where $a^\circ_i$ is a function of the record of unit $i$ and $b^\circ_t$ of the record of period $t$; the three terms have mean zero and are uncorrelated, with variances $V_a=O(N^{-1})$, $V_b=O(T^{-1})$ and $V_x=O\{(NT)^{-1}\}$; and $\hat V_U/(V_a+V^U_x)$ and $\hat V_T/(V_b+V^T_x)$ converge in probability to one, where $V^U_x$ and $V^T_x$ are the conditional variances of $x^\circ_{NT}$ given what (i) and (ii) condition on, each with expectation $V_x$. If the expected effect given the components is the same in all treated cells, then $V_b=0$ when the unit direction is correct and $V_a=0$ when the time direction is correct. If $NT(V_a+V_b)\to\infty$, then $\hat V/(V_a+V_b)$ converges in probability to one and $\hat V^{-1/2}(\hat\tau-\tau_{UT})$ converges in law to a standard normal variable.

(iv) Suppose, in (iii), that the unit direction and the time direction are both correct and that the expected effect given the components is the same in all treated cells, so that $V_a=V_b=0$ and the three estimands have a common value $\tau$, and that $NT\,V^U_x$ is bounded away from zero in probability. Then $\hat V_U^{-1/2}(\hat\tau-\tau)$ converges in law to a standard normal variable, although $(NT)^{1/2}(\hat\tau-\tau)$ need not have a normal limit; the same holds with $\hat V_T$ and $V^T_x$.

(v) The interval $\hat\tau\pm z_{1-\alpha/2}\hat V^{1/2}$ has limiting coverage at least $1-\alpha$ under the conditions of (i), of (ii) and of (iv), and equal to $1-\alpha$ under those of (iii) when $NT(V_a+V_b)\to\infty$.
\end{theorem}

Table~\ref{tab:estimands} summarizes the three limits. The results of \citet{ark2021} and \citet{trop} are conditional on the systematic part of the panel: the former let the numbers of control units and of periods before the treatment date increase at the same rate under a linear factor model, and the latter bound the conditional bias for fixed weights and propose a bootstrap, without a limiting distribution.

When both dimensions are large and the expected effect is constant, a correct direction removes the contribution of the other dimension. Both dimensions contribute when the expected effect varies over units and periods or when only the bridge is correct, and the larger of $\hat V_U$ and $\hat V_T$ can then understate the variance by a factor of up to two. If both directions are correct and the expected effect is constant, $\hat\tau$ converges at the rate $(NT)^{-1/2}$ and its limit need not be normal \citep{menzel2021}. Given what (i) conditions on, however, the error is then a sum of independent terms over units whose conditional variance $\hat V_U$ estimates, so that by part (iv) the studentized statistic has a standard normal limit and the interval, for which $\hat V\ge\hat V_U$, has limiting coverage at least $1-\alpha$.

The average $\bar\tau$ over the twelve splits is treated in the same way. Let $\bar V_U$, $\bar V_T$ and $\bar V$ be computed as above from the averages over the splits of the totals (\ref{eq:totals}) and of the cell contributions (\ref{eq:cell}), set to zero outside the contrast of a split, with the treated and all untreated units as the groups of units. Under the conditions of Theorem~\ref{thm:clt} for each split and further conditions on the estimation of the proxies, its conclusions, apart from those of part (iv), which is proved for a single split only, hold for $\bar\tau$ with these variance estimators.

\begin{theorem}\label{thm:cf}
Let the untreated units be divided into three groups independently of the data, and let $\bar\tau$ be the average of the estimates of the twelve splits. Suppose that the conditions of Theorem~\ref{thm:clt} hold for each split; that the loadings from which the proxies are computed and, in parts (i) and (iii), the time weights converge to limits at the rate $N^{-1/2}$, or at the rate $T^{-1/2}$ in part (ii); that the condition under which the part concerned gives consistency holds for all loadings and time weights in a neighbourhood of these limits; and that the sum of the unit totals, or in part (ii) of the period totals, is stochastically equicontinuous there. Then the conclusions of parts (i) to (iii) of Theorem~\ref{thm:clt}, and those of its part (v) that concern them, hold for $\bar\tau$ with $\bar V_U$, $\bar V_T$ and $\bar V$ in place of $\hat V_U$, $\hat V_T$ and $\hat V$, and the average of the twelve standard errors is asymptotically at least $\max(\bar V_U,\bar V_T)^{1/2}$.
\end{theorem}

The cell term $\bar V_C$ computed from the averaged cell contributions is $O_p\{(NT)^{-1}\}$, as for a single split, so that $\bar V$ has the properties of $\hat V$ stated in part (v) of Theorem~\ref{thm:clt} for parts (i) to (iii), by the argument of Appendix~\ref{sec:generalee}. The proof is in Appendix~\ref{app:anyweights}.

These results are for proxies of fixed strength.

\section{Numerical studies}\label{sec:numerical}

In every simulation and placebo study the effect is zero in all treated cells. The three estimands (\ref{eq:targets}) are then zero, as are those of synthetic difference-in-differences and of the triply robust panel estimator, which their authors define given the systematic part of the panel. TRIP is computed with the default nuisance estimators of Section~\ref{sec:trip}.

\subsection{Triple and double robustness}\label{sec:threelim}

The first simulations examine Theorems~\ref{th:NT} to~\ref{th:T} when each of the three nuisance functions is correctly specified or not. The untreated outcome is $\alpha_i+\beta_t+S_{it}+0.3\,\varepsilon_{it}$, where $S_{it}=\eta_i^{\rm T}\xi_t/3$, $\eta_i$ and $\xi_t$ are bivariate normal, and $\alpha_i$, $\beta_t$ and $\varepsilon_{it}$ are standard normal. The log-linear unit weights are correct unless the log odds of treatment include a quadratic term in $\eta_i$; the log-linear time weights are correct unless the variance of $\xi_t$, as well as its mean, changes at the date; and the bilinear bridge is correct unless a term quadratic in $S_{it}$ is added to the outcome. The panels have 2000 units and 22 periods (many units), 50 units and 440 periods (many periods), or 600 units and 190 periods (both). TRIP uses the proxy weights in each direction that is large and the fallback weights in the other.

\begin{table}[t]
\caption{Triple and double robustness: bias, standard deviation (SD), and coverage (\%) and mean length of the 95\% interval of TRIP, with the proxy unit weights (U), the proxy time weights (T) and the outcome bridge (B) correctly specified ($+$) or not ($-$); 1000 replications}\label{tab:tripsim}
\centering\footnotesize\setlength{\tabcolsep}{3.4pt}
\begin{tabular}{cccc rrrr c rrrr c rrrr}
 & & & & \multicolumn{4}{c}{Many units} & & \multicolumn{4}{c}{Many periods} & & \multicolumn{4}{c}{Both}\\
U & T & B & & Bias & SD & Cov & Len & & Bias & SD & Cov & Len & & Bias & SD & Cov & Len\\[3pt]
$+$ & $+$ & $+$ &  & 0.000 & 0.020 & 97 & 0.097 &  & 0.000 & 0.019 & 96 & 0.075 &  & 0.000 & 0.007 & 96 & 0.028\\
$+$ & $+$ & $-$ &  & 0.000 & 0.026 & 97 & 0.127 &  & 0.002 & 0.031 & 95 & 0.112 &  & 0.000 & 0.008 & 95 & 0.030\\
$+$ & $-$ & $+$ &  & $-$0.001 & 0.023 & 96 & 0.111 &  & $-$0.001 & 0.020 & 95 & 0.075 &  & 0.000 & 0.007 & 96 & 0.029\\
$+$ & $-$ & $-$ &  & 0.001 & 0.038 & 98 & 0.184 &  & 0.138\rlap{$^\dagger$} & 0.074 & 49 & 0.274 &  & 0.003 & 0.013 & 93 & 0.047\\
$-$ & $+$ & $+$ &  & 0.001 & 0.024 & 95 & 0.103 &  & $-$0.002 & 0.021 & 97 & 0.081 &  & 0.000 & 0.008 & 94 & 0.029\\
$-$ & $+$ & $-$ &  & 0.040\rlap{$^\dagger$} & 0.068 & 84 & 0.205 &  & 0.005 & 0.038 & 96 & 0.140 &  & 0.002 & 0.012 & 90 & 0.040\\
$-$ & $-$ & $+$ &  & 0.000 & 0.024 & 98 & 0.113 &  & 0.000 & 0.021 & 96 & 0.080 &  & 0.000 & 0.007 & 96 & 0.029\\
$-$ & $-$ & $-$ &  & 0.084\rlap{$^\dagger$} & 0.121 & 83 & 0.290 &  & 0.173\rlap{$^\dagger$} & 0.086 & 40 & 0.312 &  & 0.044\rlap{$^\dagger$} & 0.020 & 26 & 0.069\\
\end{tabular}

\smallskip
{\footnotesize $^\dagger$The conditions for consistency in Table~\ref{tab:estimands} do not hold.}
\end{table}

Table~\ref{tab:tripsim} agrees with the theory. When both dimensions are large, the absolute bias is at most 0.003 if any one of the three nuisance functions is correct, and 0.044 if none is. When only the units are many, the unit weights or the outcome bridge must be correct, and when only the periods are many, the time weights or the outcome bridge. In the 19 designs that satisfy the conditions of their panel, the absolute bias is at most 0.005 and the interval covers in 90 to 98\% of samples; in the other five, the bias is 0.040 to 0.173 and the interval covers in 26 to 84\%.

Further simulations in these designs are reported in Appendix~\ref{sec:cfsim}. With proxies weakened by added noise, so that the leading strength statistics were about 10 or below, the intervals of TRIP covered in at most 79\% of samples (Appendix~\ref{app:weakproxies}). With an effect that varied over units and periods, the interval based on $\hat V$ covered in 92.5 and 94.5\% of samples, against 85 and 87\% for the larger of $\hat V_U$ and $\hat V_T$.

\subsection{Panels with many units}\label{sec:calib}

The designs are calibrated to real panels. The untreated outcome of a panel of 50 states (unemployment rate) or of countries (log output per head) is replaced by its fitted mean, a two-way model plus a term of rank four, plus noise from a fitted autoregression of order two. Units are treated with log odds $\log(1/3)+z_i$, where $z_i$ is the standardized leading loading, so that about a quarter of the units are treated; in variations the noise is doubled or the log odds include a quadratic term.

The panels with many units have 600 or 200 units whose unit effects and loadings are drawn from a kernel estimate of those fitted to the states; the panels of states and countries themselves, which have few units, are included for comparison. In a further design the untreated outcome receives, from the date, the additional term $-\sigma_L(z_i^2-1)$, where $\sigma_L$ is the standard deviation of the fitted interaction term: a shock whose impact is a nonlinear function of the latent component and which leaves no trace in the outcomes before the date. By Theorem~\ref{th:N} and Proposition~\ref{prop:earlier}, weights that balance the distribution of the latent component remove the resulting bias, and weights that balance earlier outcomes do not.

\begin{table}[t]
\caption{Calibrated designs: root mean square error (RMSE), and coverage (\%) and mean length of the 95\% interval, in percentage points except for the countries; median leading strength statistic of the unit proxies; 500 replications, or 200 for some intervals of the triply robust panel estimator (Appendix~\ref{sec:cfsim})}\label{tab:calib}
\centering\footnotesize\setlength{\tabcolsep}{2.2pt}
\begin{tabular}{lc rrr c rrr c rrr c r}
 & & \multicolumn{3}{c}{TRIP} & & \multicolumn{3}{c}{Synthetic DiD} & & \multicolumn{3}{c}{Triply robust panel} & & \\
 & & RMSE & Cov & Len & & RMSE & Cov & Len & & RMSE & Cov & Len & & $F_{U1}$\\[3pt]
600 units, as fitted & & 0.09 & 96 & 0.40 & & 0.24 & 2 & 0.23 & & 0.44 & 0 & 0.25 & & 95\\
600 units, nonlinear shock & & 0.22 & 90 & 0.73 & & 0.79 & 0 & 0.70 & & 1.08 & 0 & 0.69 & & 97\\
200 units, as fitted & & 0.15 & 95 & 0.61 & & 0.30 & 22 & 0.41 & & 0.43 & 3 & 0.43 & & 34\\
States, as fitted & & 0.44 & 87 & 1.29 & & 0.43 & 55 & 0.80 & & 0.48 & 54 & 0.87 & & 7\\
States, noise doubled & & 0.61 & 86 & 1.85 & & 0.62 & 62 & 1.22 & & 0.72 & 48 & 1.24 & & 2\\
States, nonlinear selection & & 0.39 & 91 & 1.27 & & 0.37 & 76 & 0.94 & & 0.42 & 72 & 0.99 & & 8\\
Countries, as fitted & & 0.061 & 97 & 0.236 & & 0.059 & 93 & 0.179 & & 0.082 & 85 & 0.234 & & 3405\\
Countries, noise doubled & & 0.082 & 83 & 0.219 & & 0.073 & 86 & 0.198 & & 0.091 & 63 & 0.187 & & 2381\\
Countries, nonlinear selection & & 0.055 & 98 & 0.226 & & 0.051 & 99 & 0.223 & & 0.065 & 98 & 0.244 & & 3693\\
\end{tabular}
\end{table}

Table~\ref{tab:calib} gives the results. With many units the unit proxies are informative and TRIP uses the proxy unit weights. It has the smallest root mean square error of the three estimators in each of these designs, and its intervals cover in 90 to 96\% of samples, against 0 to 22\% for synthetic difference-in-differences. The intervals differ because the errors do. With 600 units the error of synthetic difference-in-differences is mostly bias, $-$0.23 percentage points against a standard deviation of 0.06, and $-$0.78 under the nonlinear shock, whereas that of TRIP is mostly variance.

The ordering changes in the panels of states and countries, which have few units. Synthetic difference-in-differences then has the smaller root mean square error in five of the six designs, by 2 to 12\%, and the larger in the sixth, by 1\%; the intervals of TRIP cover in 86 to 91\% of samples for the states, against 55 to 76\%, and in 83 to 98\% for the countries, against 86 to 99\%.

The triply robust panel estimator of \citet{trop} is computed with tuning values chosen by the cross-validation of its authors. With many units its error is almost entirely bias, and its bootstrap intervals cover in at most 3\% of samples; they cover in 48 to 72\% for the states and in 63 to 98\% for the countries. Selection is stronger in these designs than in the fourteen placebo designs of \citet{ark2021}, with 50 states or 111 countries, in which this estimator is the most accurate of the three, as its authors report. In those designs the root mean square error of TRIP is between 9\% smaller and 19\% larger than that of synthetic difference-in-differences and its interval covers in 88 to 96\% of samples, against 87 to 96\%, so that the cost of reserving cells for proxies is small (Appendix~\ref{sec:bench}).

\subsection{School openings and COVID-19}\label{sec:apps}

\citet{cks2021} relate the opening of schools in the autumn of 2020 to the spread of COVID-19 in U.S. counties. From their replication files we take weekly new cases and the teaching mode of the school districts with most of each county's enrolment, and compare the 495 counties that opened fully in person with the 529 that opened with remote teaching only. The outcome is the logarithm of one plus weekly new cases per 100,000 residents. The proxy blocks are the six weeks from 30 March and the six from 11 May 2020, $\cO$ is the five weeks from 22 June, which end before the first openings, and $\cM$ is the nine weeks from 21 September. With five periods in $\cO$, TRIP uses the proxy unit weights, for which $F_{U1}=101$, and the fallback time weights. Only the leading canonical correlation of the unit proxies has a statistic above 10: the proxies carry one informative direction.

We compare TRIP with difference-in-differences over the same periods, and with synthetic difference-in-differences and the triply robust panel estimator fitted to all the weeks before the openings. In the placebo in time, the weeks of $\cO$ are treated as the weeks after the date; in the placebo in space, some of the counties with remote teaching are drawn as if they had opened in person, with probabilities that depend on their earlier cases and population (Appendix~\ref{sec:schools}).

The estimates range from 0.57 for TRIP to 1.43 for difference-in-differences (Table~\ref{tab:schools}). The placebo in time is within 1.6 standard errors of zero for TRIP, difference-in-differences and synthetic difference-in-differences; that of the triply robust panel estimator is $-$0.25 (0.09). The placebo in space separates them more clearly: over 200 draws, difference-in-differences and synthetic difference-in-differences have mean errors of 0.53 and 0.52 and their intervals cover in 2\% and 3\% of draws, whereas TRIP has mean error $-$0.02 and its interval covers in 98\%. The triply robust panel estimator, at tuning values chosen to minimize its root mean square in these same draws, has mean error 0.06 and coverage 98\%; at smaller values of its unit penalty, its mean error was 0.37 to 0.62.

The counties that opened in person are smaller and more rural, with a median population of about 10,000 against 52,000, and had fewer cases in the spring; the wave of the autumn of 2020 was strongest in such counties, in those with remote teaching as well. This is a component of the untreated outcome that arises after the date, the situation of Proposition~\ref{prop:earlier}.

Covariates of the units that do not change over time can be added to both unit proxies; formally they are parts of the latent component that are observed without error (Section~\ref{sec:trip}). With population, population density, median age, mask use, the vote ratio of 2016 and a rural--urban code, TRIP gives 0.13 (0.48), with coverage 94\% in the placebo; difference-in-differences adjusted for the same variables by regression gives 0.29 (0.10), with coverage 70\%. The estimated effect of in-person opening on later cases is thus positive in every analysis, but in the analyses that pass both placebo checks it is at most about two fifths of the difference-in-differences estimate, and it is not distinguishable from zero once the county characteristics are used. One qualification applies: the counties compared differ more than those of the placebo (Appendix~\ref{sec:schools}).

\begin{table}[t]
\caption{School openings: estimate (Est.) and standard error (SE) of the effect of opening fully in person on the logarithm of one plus weekly new cases of COVID-19 per 100,000 residents in the weeks of 21 September to 16 November 2020; the same with the weeks of $\cO$ treated as the weeks after the treatment date (placebo in time); mean, root mean square (RMS) and coverage (\%) of the 95\% interval over 200 placebo draws in space}\label{tab:schools}
\centering\footnotesize\setlength{\tabcolsep}{5pt}
\begin{tabular}{lrrcrrcrrr}
 & & & & \multicolumn{2}{c}{Placebo in time} & & \multicolumn{3}{c}{Placebo in space}\\
 & Est. & SE & & Est. & SE & & Mean & RMS & Cov\\[3pt]
\multicolumn{10}{l}{\emph{Cases alone}}\\
TRIP & 0.57 & 0.26 & & $-$0.20 & 0.13 & & $-$0.02 & 0.20 & 98\\
DiD & 1.43 & 0.10 & & 0.07 & 0.07 & & 0.53 & 0.55 & 2\\
Synthetic DiD & 1.41 & 0.09 & & 0.09 & 0.06 & & 0.52 & 0.53 & 3\\
Triply robust panel & 0.94 & 0.10 & & $-$0.25 & 0.09 & & 0.06 & 0.11 & 98\\
\multicolumn{10}{l}{\emph{With county characteristics}}\\
TRIP & 0.13 & 0.48 & & 0.03 & 0.13 & & 0.06 & 0.19 & 94\\
DiD, adjusted & 0.29 & 0.10 & & $-$0.10 & 0.09 & & 0.19 & 0.23 & 70\\
\end{tabular}
\par\smallskip{\footnotesize DiD, difference-in-differences of the weeks of $\cM$ against those of $\cO$, adjusted by regression of the change on the covariates where so marked; Synthetic DiD is fitted to the seventeen weeks before the openings. Standard errors: TRIP, Section~\ref{sec:inference}; adjusted DiD, heteroscedasticity-consistent; others, bootstrap over counties (Appendix~\ref{sec:schools}).}
\end{table}

\subsection{Strength of the proxies}\label{sec:strengthnum}

Table~\ref{tab:strength} gives, for the designs of Table~\ref{tab:calib} and for the application, the statistics of both canonical correlations of the default pair of proxies in each direction: $F_{U1}$ and $F_{T1}$, and $F_{U2}$ and $F_{T2}$, which are the same function of the second canonical correlation, computed in the same way. It also gives, for each direction, the number of canonical correlations whose statistic is at least 10 (No.). Both canonical correlations of the unit proxies are informative in the simulated panels with many units. One is in the panels of countries and in the school application; none is in the panels of states.

A second statistic that is small has two explanations, which the statistics do not distinguish. The latent component may have a single dimension that differs between the groups, and nothing is then lost. Or a second dimension may be measured poorly; the penalties then shrink the corresponding combination of the weights towards equal weights and the corresponding coefficients of the bridge towards zero, and it is not fully adjusted for. A small second statistic does not by itself indicate poor coverage: in the panels of countries as fitted and with nonlinear selection the interval of TRIP covers in 97\% and 98\% of samples with second statistics of 3.9 and 2.0, although with the noise doubled, where the second statistic is 0.91, it covers in 83\%. In the application, whether one direction suffices is assessed by the placebo checks of Section~\ref{sec:apps} and not by these statistics.

\begin{table}[!htbp]
\caption{Strength statistics of the leading and of the second canonical correlation between the two sets of proxies, for the units ($F_{U1}$, $F_{U2}$) and for the periods ($F_{T1}$, $F_{T2}$), and number (No.) of canonical correlations with a statistic of at least 10 in each direction: medians over 500 replications, or over the random divisions of the untreated units in the application, of the median over the twelve splits. Cov is the coverage (\%) of the 95\% interval of TRIP in Table~\ref{tab:calib}.}\label{tab:strength}
\centering\footnotesize
\begin{tabular}{l c rrr c rrr c r}
 & & $F_{U1}$ & $F_{U2}$ & No. & & $F_{T1}$ & $F_{T2}$ & No. & & Cov\\[3pt]
\multicolumn{11}{l}{\textit{Designs of Table~\ref{tab:calib}}}\\
\quad 600 units, as fitted & & 95 & 38 & 2 & & 26 & 6.9 & 1 & & 96\\
\quad 600 units, nonlinear shock & & 97 & 36 & 2 & & 25 & 5.6 & 1 & & 90\\
\quad 200 units, as fitted & & 34 & 10 & 2 & & 8.9 & 2.0 & 0 & & 95\\
\quad States, as fitted & & 7.0 & 0.24 & 0 & & 0.70 & 0.04 & 0 & & 87\\
\quad States, noise doubled & & 1.9 & 0.11 & 0 & & 0.43 & 0.02 & 0 & & 86\\
\quad States, nonlinear selection & & 7.6 & 0.25 & 0 & & 0.62 & 0.04 & 0 & & 91\\
\quad Countries, as fitted & & 3405 & 3.9 & 1 & & 131 & 1.1 & 1 & & 97\\
\quad Countries, noise doubled & & 2381 & 0.91 & 1 & & 35 & 0.35 & 1 & & 83\\
\quad Countries, nonlinear selection & & 3693 & 2.0 & 1 & & 87 & 1.1 & 1 & & 98\\
\multicolumn{11}{l}{\textit{Application}}\\
\quad School openings & & 101 & 0.75 & 1 & & 35 & 1.6 & 1 & & \\
\end{tabular}
\end{table}

\section{Discussion}\label{sec:discussion}

We have shown that several estimators for panel data share the form of the multiply robust estimating equation of \citet{vvtr} for an interaction, and that triple robustness is a property of this form rather than of a particular outcome model or set of weights. TRIP adds a layout in which the three nuisance functions are estimated from proxies and cross-fitted, without a factor model, together with the conditions under which each identifies the effect and a confidence interval that does not require knowing which is correct or which dimension is large. The results for a fixed number of periods have a practical implication: a close match of earlier outcomes shows that those outcomes are balanced, not that the latent component is, and the difference neither vanishes as the number of units increases nor appears in the standard error. With few periods a second measurement of the component is needed, with independent noise, and TRIP obtains one by dividing the periods before the treatment date into two blocks.

The choice between estimators depends on the panel. When control units are few and selection is moderate, TRIP performs much like synthetic difference-in-differences and the estimator of \citet{trop} is the most accurate of the three; and when the proxy cells are much noisier than the contrast, estimators that use every cell are more accurate than any estimator of the form (\ref{eq:est2}). When units are many and selection is strong, the interval of TRIP stays close to the nominal level where those of the other estimators do not. We suggest reporting the strength statistics, and placebo checks in time and in space, with any application.

Several limitations should be noted. First, the noise in the two proxy blocks and in the contrast must be independent, and selection on transitory shocks before the treatment date is excluded. Serial dependence of the noise and of the time components is not considered here; separating the blocks is a natural remedy when the dependence decays. Second, the results hold for proxies of fixed strength: with weak proxies the coverage of TRIP fell below nominal, and inference that is robust to weak proxies is an open problem, as is the combination of many weak proxies \citep{wcy2025}. Third, the limiting distribution is for nuisance estimators of fixed dimension, so that the working models are parametric; a theory for nonparametric bridges \citep{singh2020,kmu2021,mastouri2021,ghassami2022} with two large dimensions would be valuable. Fourth, the number of proxies, the division of the periods, the threshold for the proxy weights and the penalties are conventions, and the sensitivity of the results to them is not examined here. Finally, under staggered adoption the weight of a cell is no longer the product of a unit weight and a time weight; Section~\ref{sec:assignment} describes the corresponding class of estimators.

\section*{Data availability}
The data used in this paper are publicly available: the state and country panels from the R package \texttt{synthdid} and the school-openings panel from the replication files of \citet{cks2021}. Python code that implements TRIP and reproduces the numerical results is available from the author.

\section*{Declaration of the use of generative AI and AI-assisted technologies}
During the preparation of this work the author used Claude, developed by Anthropic, to suggest proofs and numerical work and to help draft the text. The author reviewed and edited the output and takes full responsibility for the content of the publication.

\clearpage
\appendix
\setcounter{equation}{0}\setcounter{table}{0}\setcounter{proposition}{0}\setcounter{theorem}{0}\setcounter{lemma}{0}\setcounter{corollary}{0}
\renewcommand{\theequation}{A\arabic{equation}}
\renewcommand{\thetable}{A\arabic{table}}
\renewcommand{\theproposition}{A\arabic{proposition}}
\renewcommand{\thetheorem}{A\arabic{theorem}}
\renewcommand{\thelemma}{A\arabic{lemma}}
\renewcommand{\thecorollary}{A\arabic{corollary}}

\section{Proofs of the results for TRIP}\label{app:proofs}

Section~\ref{sec:trip} defines TRIP with proxy weights or, in a direction with fewer than 20 control units or periods, fallback weights, and with a fitted outcome bridge; Appendix~\ref{app:fallback} gives the results that concern the fallback weights. In the proofs of this appendix and of Appendix~\ref{app:penalized}, which concern the proxy weights, TRIP denotes the estimator with proxy weights in both directions.

\subsection{Setting}\label{sec:setting}

This section gives the proofs for TRIP, the estimator with proxies in two directions of Sections \ref{sec:twodir} to \ref{sec:inference}, whose layout, notation and Assumptions \ref{as:units} to \ref{as:R} it uses. The periods before the date are divided into $\mathcal B_Z$, $\mathcal B_W$ and $\cO$, and the untreated units into $\mathcal H_Z$, $\mathcal H_W$ and $\cC$; the treated units are $\cT$ and the periods after the date $\cM$. For $i\in\cC\cup\cT$ the unit proxies $Z_i$ and $W_i$ are functions of the unit's outcomes in $\mathcal B_Z$ and $\mathcal B_W$, and for $t\in\cO\cup\cM$ the time proxies $Z_t$ and $W_t$ are functions of the outcomes in the period of the units in $\mathcal H_Z$ and $\mathcal H_W$. $G_a$ is the law of $\eta_i$ given $A_i=a$ and $F_p$ that of $\xi_t$ in periods with $P_t=p$; where both dimensions are sampled, $(\eta,A)$ is independent of $\xi$ (Section~\ref{sec:assump}). Write $\xi=(\xi_1,\ldots,\xi_T)$, $\eta=(\eta_1,\ldots,\eta_N)$ and $A=(A_1,\ldots,A_N)$, let $O_i=(A_i,\eta_i,\varepsilon_{i1},\ldots,\varepsilon_{iT})$ be the record of unit $i$ and $Q_t=(\xi_t,\varepsilon_{1t},\ldots,\varepsilon_{Nt})$ that of period $t$, and let $\varepsilon_{i,\mathcal S}=(\varepsilon_{is}:s\in\mathcal S)$ and $\varepsilon_{\mathcal G,t}=(\varepsilon_{jt}:j\in\mathcal G)$; $f$ denotes a density. The assumptions are as follows.

Assumption \ref{as:units}, independent units: $f(O_1,\ldots,O_N\mid \xi)=\prod_if(O_i\mid \xi)$ and $f(O_i\mid A_i=a,\xi)=f_a(O_i\mid \xi)$ for $a=0,1$.

Assumption \ref{as:periods}, independent periods: $f(Q_1,\ldots,Q_T\mid\eta,A)=\prod_tf(Q_t\mid\eta,A)$ and $f(Q_t\mid\eta,A)=f_{P_t}(Q_t\mid\eta,A)$ for $t\in\cO\cup\cM$.

Assumption \ref{as:U}, unit direction: for $i\in\cC\cup\cT$, (a) $(\varepsilon_{i1},\ldots,\varepsilon_{iT})\indep A_i\mid(\eta_i,\xi)$; (b) $\varepsilon_{i,\mathcal B_Z}\indep(\varepsilon_{i,\mathcal B_W},\varepsilon_{i,\cO\cup\cM})\mid(\eta_i,A_i,\xi)$; (c) $G_1$ has a density with respect to $G_0$ and there is $q_U^*$ with $\E\{q_U^*(Z_i)\mid\eta_i,A_i=0,\xi\}=dG_1/dG_0(\eta_i)$.

Assumption \ref{as:T}, time direction: for $t\in\cO\cup\cM$, (a) $(\varepsilon_{1t},\ldots,\varepsilon_{Nt})\indep P_t\mid(\xi_t,\eta,A)$, meaning that the law of the noise of a period given $(\xi_t,\eta,A)$ is the same before and after the date; (b) $\varepsilon_{\mathcal H_Z,t}\indep(\varepsilon_{\mathcal H_W,t},\varepsilon_{\cC\cup\cT,t})\mid(\xi_t,\eta,A)$; (c) $F_1$ has a density with respect to $F_0$ and there is $q_T^*$ with $\E\{q_T^*(Z_t)\mid \xi_t,P_t=0,\eta,A\}=dF_1/dF_0(\xi_t)$.

Assumption \ref{as:R} is the regularity condition on the nuisance estimates. Where Assumptions \ref{as:units} and \ref{as:periods} are both made, the noise is independent across cells given the components and the assignment: given $(\eta,\xi,A)$ the rows of the array of noise are independent by Assumption \ref{as:units} and its columns by Assumption \ref{as:periods}, and an array with independent rows and independent columns has independent entries, as the factorization of its characteristic function shows. With parts (a) of Assumptions \ref{as:U} and \ref{as:T}, $f(\varepsilon_{11},\ldots,\varepsilon_{NT}\mid\eta,\xi,A)=\prod_{i,t}f(\varepsilon_{it}\mid\eta_i,\xi_t)$, and parts (b) then hold. The correctness of the outcome bridge in a limit with one dimension fixed is defined in Section~\ref{sec:assump}.

\subsection{Estimands}\label{sec:estimands}
Throughout the appendices $\tau$ denotes the estimand of the limit under consideration, as defined in (\ref{eq:targets}): $\tau_U$, the average effect on the treated cells with the expectation over the unit components of the treated units given the time components, when the number of units increases with the periods fixed; $\tau_T$, with the expectation over the time components of the periods after the date given the unit components, when the number of periods increases with the units fixed; and $\tau_{UT}$, with the expectation over both, when both increase. Consistency in Theorems~\ref{th:NT}, \ref{th:N} and~\ref{th:T} and Proposition~\ref{prop:anyweights}, and the limiting distributions of Theorems~\ref{thm:clt} and~\ref{thm:cf}, refer to these estimands, and statements made given the components of the fixed dimension imply the same statements unconditionally for the same estimand. The three estimands coincide when the expected effect given the components is the same in all treated cells; in all simulations the effect is zero and they are equal to zero.

\subsection{Proofs of Theorems \ref{th:NT} to \ref{th:T} and of Proposition~\ref{pr:onedim}}

\paragraph{Theorem \ref{th:N} (many units).} For $i\in\cC\cup\cT$ let $R_i(\Theta)=\sum_{t\in\cO\cup\cM}\pi^\lambda_t\{Y_{it}(0)-h(W_i,W_t;\Theta)\}$. By (\ref{eq:est2}), $\hat\tau$ is the average realized effect on the treated cells plus $N_1^{-1}\sum_{i\in\cT}R_i(\hat\Theta)-N_0^{-1}\sum_{i\in\cC}q_U(Z_i;\hat\theta_U)R_i(\hat\Theta)$. Condition on the time components and on the outcomes of the proxy units. Then $\pi^\lambda_t$ and $W_t$ are fixed and, by Assumption \ref{as:units}, the records of the units in $\cC\cup\cT$ are still independent and identically distributed given $A_i$. By Assumption \ref{as:R} the two means converge to $E\{R_i(\Theta^\dagger)\mid A_i=1\}$ and $E\{q_U^*(Z_i)R_i(\Theta^\dagger)\mid A_i=0\}$. Apply Lemma~\ref{le:bal} with $\zeta=\eta_i$, $\ell=dG_1/dG_0$ and $R=R_i(\Theta^\dagger)$. Given $\eta_i$, $R$ is a function of the unit's noise in $\mathcal B_W$, through $W_i$, and in $\cO\cup\cM$; by Assumption \ref{as:U}(a) its law does not depend on $A_i$, and by (b) it is independent of $Z_i$. The other condition of the lemma is Assumption \ref{as:U}(c). The two limits are therefore equal. Finally, the average realized effect on the treated cells differs from $\tau_U$ by the average over those cells of the deviations of the effects from their expectations given the components, which converges to zero in probability by Assumption \ref{as:R}, and by the average over the treated units of the deviations of these expectations from their means given $A_i=1$ and the time components, which converges to zero in probability by the law of large numbers.

\paragraph{Theorem \ref{th:T} (many periods).} For $t\in\cO\cup\cM$ let $E_t(\Theta)=\sum_{i\in\cC\cup\cT}\pi^\omega_i\{Y_{it}(0)-h(W_i,W_t;\Theta)\}$. Then $\hat\tau$ is the average realized effect on the treated cells plus
\[
\frac1{T_1}\sum_{t\in\cM}E_t(\hat\Theta)-\frac1{T_0}\sum_{t\in\cO}q_T(Z_t;\hat\theta_T)E_t(\hat\Theta).
\]
Condition on the unit components and on the outcomes in $\mathcal B_Z\cup\mathcal B_W$. Then $\pi^\omega_i$ and $W_i$ are fixed and, by Assumption \ref{as:periods}, the period records in $\cO\cup\cM$ are still independent, with one law before the date and one after. By Assumption \ref{as:R} the means tend to $\E_1\{E_t(\Theta^\dagger)\}$ and $\E_0\{q_T^*(Z_t)E_t(\Theta^\dagger)\}$, where the subscript indicates the periods after and before the date. Apply Lemma~\ref{le:bal} with $\zeta=\xi_t$, $\ell=dF_1/dF_0$ and $R=E_t(\Theta^\dagger)$. Given $\xi_t$, $R$ is a function of the noise in the period of the units in $\mathcal H_W$, through $W_t$, and of those in $\cC\cup\cT$; by Assumption \ref{as:T}(a) its law is the same before and after the date and by Assumption \ref{as:T}(b) it is independent of $Z_t$. The other condition of the lemma is Assumption \ref{as:T}(c). The two limits are therefore equal, and the average realized effect on the treated cells differs from $\tau_T$ by a term that converges to zero in probability, as in the proof of Theorem~\ref{th:N} with periods in place of units.

\paragraph{Theorem \ref{th:NT} (many units and periods).} Write $f=\mu-Kh(\cdot,\cdot\,;\Theta^\dagger)$ and $e_{it}=Y_{it}(0)-\mu(\eta_i,\xi_t)-\{h(W_i,W_t;\Theta^\dagger)-(Kh)(\eta_i,\xi_t)\}$, so that $Y_{it}(0)-h(W_i,W_t;\Theta^\dagger)=f(\eta_i,\xi_t)+e_{it}$. By Assumption \ref{as:R}, $\hat\Theta$ may be replaced by its limit, and $\hat\tau-\tau=S_f+S_e+o_p(1)$ with $S_f=\sum_i\sum_t\pi^\omega_i\pi^\lambda_tf(\eta_i,\xi_t)$ and $S_e=\sum_i\sum_t\pi^\omega_i\pi^\lambda_te_{it}$. Because $\sum_i\pi^\omega_i=\sum_t\pi^\lambda_t=0$, the additive parts of $f$ vanish and $S_f=\sum_k\sigma_k\{\sum_i\pi^\omega_i\phi_k(\eta_i)\}\{\sum_t\pi^\lambda_t\psi_k(\xi_t)\}$. By the law of large numbers over units and Assumption \ref{as:R}, $\sum_i\pi^\omega_i\phi_k(\eta_i)=N_1^{-1}\sum_{\cT}\phi_k(\eta_i)-N_0^{-1}\sum_{\cC}q_U(Z_i;\hat\theta_U)\phi_k(\eta_i)\to\E_{G_1}(\phi_k)-\E_{G_0}(\bar q_U\phi_k)$, and likewise over periods. For $S_e$, by Assumption \ref{as:R} it suffices to take the weights at $(\theta_U^\dagger,\theta_T^\dagger)$. Let $\mathcal L$ consist of all the components and all the proxies $Z_i$ and $Z_t$; these weights are functions of $\mathcal L$. As in the proof of Proposition~\ref{pr:twoway}, $\E(e_{it}\mid\mathcal L)=0$. Moreover $e_{it}$ depends on the noise in cell $(i,t)$, in the cells of unit $i$ in $\mathcal B_W$ and in the cells of period $t$ in $\mathcal H_W$, so that $e_{it}$ and $e_{js}$ are independent given $\mathcal L$ unless $i=j$ or $t=s$. With $s^2$ a bound for $\E(e_{it}^2\mid\mathcal L)$, the Cauchy--Schwarz inequality gives
\[
\E(S_e^2\mid\mathcal L)\le s^2\Big\{\sum_i(\pi^\omega_i)^2\Big(\sum_t|\pi^\lambda_t|\Big)^2+\sum_t(\pi^\lambda_t)^2\Big(\sum_i|\pi^\omega_i|\Big)^2\Big\}.
\]
Now $\sum_i(\pi^\omega_i)^2=N_1^{-1}+N_0^{-2}\sum_{\cC}q_U(Z_i;\theta_U^\dagger)^2=O_p(N_0^{-1}+N_1^{-1})$ and $\sum_i|\pi^\omega_i|=O_p(1)$, and the same holds over periods. Hence $S_e\to0$ in probability.

\paragraph{Proposition~\ref{pr:onedim}.} Let $\bar b(\eta)=E\{b(W_i)\mid\eta_i=\eta\}$ and $\phi_k=m_k^\T\bar b$. By (\ref{eq:balU}), $\sum_i\pi^\omega_ib(W_i)=0$, so that $\sum_i\pi^\omega_i\phi_k(\eta_i)=-m_k^\T\sum_i\pi^\omega_i\{b(W_i)-\bar b(\eta_i)\}$. By Assumption \ref{as:U}(a) and (b) the terms $b(W_i)-\bar b(\eta_i)$ have mean zero given $(\eta_i,Z_i,A_i)$, and the sum converges to zero in probability by Assumption \ref{as:R}. By Proposition~\ref{pr:collapse} the bridge drops out. Apart from the difference between the average realized effect on the treated cells and $\tau_U$, which converges to zero in probability as in the proof of Theorem~\ref{th:N}, the error of the estimator is $\sum_k\sigma_k\{\sum_i\pi^\omega_i\phi_k(\eta_i)\}\{\sum_t\pi^\lambda_t\psi_k(\xi_t)\}$ plus $\sum_i\pi^\omega_i\sum_t\pi^\lambda_t\{Y_{it}(0)-\mu(\eta_i,\xi_t)\}$, since the additive terms cancel, and the second sum converges to zero in the same way.

\subsection{Proof of Theorem~\ref{thm:clt}}\label{sec:proofclt}

\paragraph{Notation.} TRIP is $\hat\tau=\sum_i\sum_t\pi^\omega_i\pi^\lambda_tr_{it}(\hat\Theta)$, with $r_{it}(\Theta)=Y_{it}-\chi(W_i)^\T\Theta\,\upsilon(W_t)$ and sums over $i\in\cC\cup\cT$ and $t\in\cO\cup\cM$, where $\pi^\omega_i=-q_U(Z_i;\hat\theta_U)/N_0$ for $i\in\cC$ and $1/N_1$ for $i\in\cT$, and $\pi^\lambda_t$ is defined in the same way from $q_T(Z_t;\hat\theta_T)$. Let $R_i=\sum_t\pi^\lambda_tr_{it}$ and $E_t=\sum_i\pi^\omega_ir_{it}$, let $\dot q_U$ and $\dot q_T$ be the derivatives of the weight functions with respect to their parameters, and write $q_U^\dagger=q_U(\cdot\,;\theta_U^\dagger)$ and $q_T^\dagger=q_T(\cdot\,;\theta_T^\dagger)$. Then
\[
J_U=\frac1{N_0}\sum_{i\in\cC}b(W_i)\dot q_U(Z_i)^\T,\qquad H_U=-\frac1{N_0}\sum_{i\in\cC}\dot q_U(Z_i)R_i,
\]
and $J_T$ and $H_T$ are the same expressions with $d(W_t)$, $\dot q_T(Z_t)$ and $E_t$ over $t\in\cO$. Let $m_{it}(\Theta)=\tilde\chi(Z_i)r_{it}(\Theta)\tilde\upsilon(Z_t)^\T$ for an untreated cell of the contrast and zero for a treated cell, so that $\hat\Theta$ solves $\sum_{i,t}m_{it}(\Theta)=0$. The estimate depends on $\Theta$ through $-\delta_\chi^\T\Theta\,\delta_\upsilon$, and by the implicit function theorem a change $\Delta m$ in the moment changes $\hat\tau$, to first order, by the sum of the products of the elements of $\hat C$ and of $\Delta m$, where, with $\delta_\chi=\sum_i\pi^\omega_i\chi(W_i)$ and $\delta_\upsilon=\sum_t\pi^\lambda_t\upsilon(W_t)$, $\hat C$ solves $\sum\chi(W_i)\tilde\chi(Z_i)^\T C\,\tilde\upsilon(Z_t)\upsilon(W_t)^\T=-\delta_\chi\delta_\upsilon^\T$, the sum being over the untreated cells of the contrast. The contribution of cell $(i,t)$ is therefore $\kappa_{it}r_{it}$, with $\kappa_{it}=\tilde\chi(Z_i)^\T\hat C\,\tilde\upsilon(Z_t)$ for these cells and $\kappa_{it}=0$ for the treated cells; this is the second term of (\ref{eq:cell}), and the unit and period totals are $a_i=\pi^\omega_iR_i+\sum_t\kappa_{it}r_{it}-H_U^\T J_U^{-1}\Phi_{U,i}$ and $b_t=\pi^\lambda_tE_t+\sum_i\kappa_{it}r_{it}-H_T^\T J_T^{-1}\Phi_{T,t}$, with $\Phi_{U,i}=\omega_i(\gamma)b(W_i)$ for $i\in\cC$, $\Phi_{U,i}=-b(W_i)/N_1$ for $i\in\cT$ and $\Phi_{T,t}$ defined in the same way. If the unit weights balance $\chi$ or the time weights balance $\upsilon$, then $\delta_\chi=0$ or $\delta_\upsilon=0$, $\hat C=0$, and the totals are those of the default form. The limit $\theta_U^\dagger$ solves $\E_0\{q_U(Z_i;\theta_U)b(W_i)\}=\E_1\{b(W_i)\}$, $\theta_T^\dagger$ solves the corresponding equation for periods, and $\Theta^\dagger$ solves the expectation of (\ref{eq:mom}) given what is conditioned on in each part.

The regularity conditions are those stated before the theorem: the weight functions are twice continuously differentiable in their parameters with derivatives dominated by functions that have finite moments of order greater than two, the sample means that appear below converge uniformly in a neighbourhood of the limits, the derivative matrices of the estimating equations have nonsingular limits, written $j_U$, $j_T$ and $j_\Theta$, the shares of treated units and of periods after the date have limits in $(0,1)$ in a dimension that grows, the variances $V_a$, $V_b$ and $V_x$ defined below are either identically zero or of exact orders $N^{-1}$, $T^{-1}$ and $(NT)^{-1}$, and, in part (iv), for some $\delta>0$ the terms $NT^{1/2}x^\circ_i$ defined in its proof have conditional absolute moments of order $2+\delta$, given the time components and the outcomes of the proxy units, that are bounded in probability uniformly over the units.

\paragraph{Constants cancel.} The first components of the balance equations are $N_0^{-1}\sum_{\cC}q_U(Z_i;\hat\theta_U)=1$ and $T_0^{-1}\sum_{\cO}q_T(Z_t;\hat\theta_T)=1$, and equal weights satisfy them, so that $\sum_i\pi^\omega_i=\sum_t\pi^\lambda_t=0$. If a constant $\bar\beta$ is subtracted from every $R_i$, then $H_U$ changes by $\bar\beta N_0^{-1}\sum_{\cC}\dot q_U(Z_i)=\bar\beta J_U^\T e_1$, with $e_1$ the first unit vector, because the first component of $b$ is one. Then $H_U^\T J_U^{-1}\Phi_{U,i}$ changes by $\bar\beta e_1^\T \Phi_{U,i}=-\bar\beta\pi^\omega_i$, which is the change in $\pi^\omega_iR_i$, so that $\pi^\omega_iR_i-H_U^\T J_U^{-1}\Phi_{U,i}$ is unchanged. A part of the residual that depends on the period alone therefore does not enter the unit totals through these two terms, and a part that depends on the unit alone does not enter $R_i$ at all. The same holds for periods. In the default form, where the totals consist of these two terms, $\hat\tau$ and the totals are unchanged if $Y_{it}$ is replaced by $Y_{it}-\alpha_i-\beta_t$ for any $\alpha_i$ and $\beta_t$.

\paragraph{Imbalance functions.} Let $f=\mu-Kh(\cdot,\cdot\,;\Theta^\dagger)$ be what the bridge leaves, with $\Theta^\dagger=0$ in the default form, and let
\begin{align*}
m_T(\eta)&=\E_{F_1}\{f(\eta,\xi_t)\}-\E_{F_0}\{\bar q_T(\xi_t)f(\eta,\xi_t)\},\\
m_U(u)&=\E_{G_1}\{f(\eta_i,u)\}-\E_{G_0}\{\bar q_U(\eta_i)f(\eta_i,u)\},
\end{align*}
with $\bar q_U$ and $\bar q_T$ as in Theorem~\ref{th:NT}. If the unit weights are correct, $\bar q_U=dG_1/dG_0$ and $m_U=0$. If the outcome model is correct in the unit direction in the default form, $f(\eta,u)=\alpha(\eta)+\beta(u)+\sum_k\sigma_k\phi_k(\eta)\psi_k(u)$ with $\phi_k=m_k^\T\bar b$ and $\bar b(\eta)=\E\{b(W_i)\mid\eta_i=\eta\}$. By Assumption \ref{as:U}(a) and (b), $\E\{b(W_i)\mid\eta_i,Z_i,A_i\}=\bar b(\eta_i)$, so that the equation for $\theta_U^\dagger$ reads $\E_{G_0}(\bar q_U\bar b)=\E_{G_1}(\bar b)$, whose first component is $\E_{G_0}(\bar q_U)=1$. Hence $m_U(u)=\sum_k\sigma_k\psi_k(u)m_k^\T\{\E_{G_1}(\bar b)-\E_{G_0}(\bar q_U\bar b)\}=0$. In the same way $m_T$ is zero if the time weights are correct, and constant if the outcome model is correct in the time direction in the default form.

\paragraph{Part (i).} Condition on the time components and on the outcomes of the proxy units. Then $\pi^\lambda_t$, $Z_t$ and $W_t$ are fixed, and by Assumption \ref{as:units} the records of the units of the contrast, which consist of $A_i$, $Z_i$, $W_i$ and the outcomes in $\cO\cup\cM$, are independent, with one law for the treated units and one for the control units. The estimates $(\hat\theta_U,\hat\Theta,\hat\tau)$ solve the balance equations, the equation $\sum_i\{\sum_tm_{it}(\Theta)\}=0$ and $\tau-N_1^{-1}\sum_{\cT}R_i+N_0^{-1}\sum_{\cC}q_U(Z_i;\theta_U)R_i=0$, which are estimating equations for two independent samples of units. Under the regularity conditions the usual expansion \citep[Theorem 5.21]{vdv1998} gives
\[
\hat\tau-\tau^\dagger=\sum_i\{a_i-\E(a_i)\}+o_p(N^{-1/2}),\qquad\tau^\dagger=\E_1(R_i)-\E_0\{q_U^\dagger(Z_i)R_i\},
\]
where $a_i$ is the unit total of the main text with the estimates and the sample derivative matrices replaced by their limits. The summands are independent with moments of order greater than two, so that by the central limit theorem of Lyapunov the sum divided by $V_a^{1/2}$ is asymptotically standard normal, where $V_a$ is the sum of the variances of the $a_i$. By the uniform convergence assumed, the within-group sample variances of $\hat a_i$ differ from those of $a_i$ by terms of smaller order, and $\hat V_U/V_a$ converges to one in probability.

It remains to show that $\tau^\dagger=\tau_U$. For a treated unit $R_i=R_i(0)+T_1^{-1}\sum_{t\in\cM}\{Y_{it}-Y_{it}(0)\}$, with $R_i(0)$ computed from untreated outcomes, and the expectation of the last term is $\tau_U$. Under the conditions of Theorem~\ref{th:N}, Lemma~\ref{le:bal} with $R=R_i(0)$ gives $\E_0\{q_U^\dagger(Z_i)R_i(0)\}=\E_1\{R_i(0)\}$, as in the proof of that theorem, for any $\Theta^\dagger$. Under the conditions of Proposition~\ref{pr:onedim} and in the default form, Assumption \ref{as:U}(a) and (b) give $\E\{R_i(0)\mid\eta_i,Z_i,A_i\}=c_0+\sum_k\sigma_kc_k\phi_k(\eta_i)$ with $c_k=\sum_t\pi^\lambda_t\psi_k(\xi_t)$ and $c_0=\sum_t\pi^\lambda_t\beta(\xi_t)$, and $\E_1\{R_i(0)\}-\E_0\{q_U^\dagger(Z_i)R_i(0)\}=c_0\{1-\E_{G_0}(\bar q_U)\}+\sum_k\sigma_kc_km_k^\T\{\E_{G_1}(\bar b)-\E_{G_0}(\bar q_U\bar b)\}=0$. When the outcome bridge is correct in this limit, $\E\{R_i(0)\mid\eta_i,Z_i,A_i\}=\sum_t\pi^\lambda_t\beta_t$, which does not depend on the unit, by the calculation in the proof of Proposition~\ref{prop:anyweights} (Appendix~\ref{app:anyweights}), and the difference is this constant multiplied by $1-\E_{G_0}(\bar q_U)=0$.

\paragraph{Part (ii).} Exchange units and periods in part (i), conditioning on the unit components and on the outcomes in the proxy blocks.

\paragraph{Part (iii).} Condition on the time components of the proxy blocks, on the unit components of the proxy units and on the outcomes of the proxy units in the proxy blocks. Let $\tilde O_i$ be the record of unit $i$ outside the contrast, that is $A_i$, $\eta_i$ and the unit's noise in the proxy blocks, and let $\tilde Q_t$ consist of $\xi_t$ and the noise of the proxy units in period $t$. Then $Z_i$ and $W_i$ are functions of $\tilde O_i$, $Z_t$ and $W_t$ are functions of $\tilde Q_t$, and under the assumptions of this part the $\tilde O_i$, the $\tilde Q_t$ and the noise of the contrast cells are mutually independent. Write $\pi_i$ and $\pi_t$ for the weights at $(\theta_U^\dagger,\theta_T^\dagger)$, $r_{it}$ for the residual at $\Theta^\dagger$, $\tau(\eta,u)$ for the expected effect given the components, $\bar\chi(\eta)=\E\{\chi(W_i)\mid\eta_i=\eta\}$, $\bar\upsilon(u)=\E\{\upsilon(W_t)\mid \xi_t=u\}$, and $\Delta_\chi$ and $\Delta_\upsilon$ for the limits of $\delta_\chi$ and $\delta_\upsilon$.

\emph{Expansion.} A Taylor expansion of $\hat\tau$ in $(\theta_U,\theta_T,\Theta)$ about the limits, with $\hat\theta_U-\theta_U^\dagger=-J_U^{-1}\sum_i\Phi_{U,i}+O_p(N^{-1})$, $\hat\theta_T-\theta_T^\dagger=-J_T^{-1}\sum_t\Phi_{T,t}+O_p(T^{-1})$ and the corresponding expansion of $\hat\Theta$, gives
\begin{equation}\label{eq:expand}
\hat\tau=\sum_i\sum_t(\pi_i\pi_t+\kappa_{it})r_{it}-H_U^\T J_U^{-1}\sum_i\Phi_{U,i}-H_T^\T J_T^{-1}\sum_t\Phi_{T,t}+\Big(\sum_i\Phi_{U,i}\Big)^\T J_U^{-\T}M J_T^{-1}\Big(\sum_t\Phi_{T,t}\Big)+r_{NT},
\end{equation}
with every term evaluated at the limits, where $M$ is the matrix of second derivatives of $\hat\tau$ with respect to $\theta_U$ and $\theta_T$, and $r_{NT}$ collects the other terms of second order.

\emph{Projections.} The first term of (\ref{eq:expand}) is a sum over the cells of a function of $(\tilde O_i,\tilde Q_t)$ and the noise and effect of the cell. Since $r_{it}$ has mean $f(\eta_i,\xi_t)-\{\chi(W_i)-\bar\chi(\eta_i)\}^\T\Theta^\dagger\bar\upsilon(\xi_t)$ given $\tilde O_i$ and $\xi_t$ in an untreated cell, the projection of $\sum_t\pi_i\pi_tr_{it}$ on $\tilde O_i$ is
\[
\pi_i\big[m_T(\eta_i)-\{\chi(W_i)-\bar\chi(\eta_i)\}^\T\Theta^\dagger\Delta_\upsilon+A_i\bar\tau_1(\eta_i)\big],\qquad\bar\tau_1(\eta)=\E_{F_1}\{\tau(\eta,\xi_t)\},
\]
and its projection on $\tilde Q_t$ is the same expression with units and periods exchanged, with $\bar\tau_2(u)=\E_{G_1}\{\tau(\eta_i,u)\}$. The sum $\sum_t\kappa_{it}r_{it}$ has a projection $\kappa^U(\tilde O_i)$ on $\tilde O_i$ and $\sum_i\kappa_{it}r_{it}$ a projection $\kappa^T(\tilde Q_t)$ on $\tilde Q_t$, both of which vanish when $\Delta_\chi=0$ or $\Delta_\upsilon=0$. What remains of the first term after the projections is a sum of terms $d_{it}$ with $\E(d_{it}\mid \tilde O_i)=\E(d_{it}\mid \tilde Q_t)=0$. Two such terms are uncorrelated unless they belong to the same cell: if $i\ne j$ and $t\ne s$ they are independent, and if $i=j$ and $t\ne s$ they are independent given $\tilde O_i$ with conditional means zero. The remainder therefore has variance of order $(NT)^{-1}$. The same decomposition applied to $H_U$ shows that $H_U=h_U+\varsigma^U_N+\varsigma^U_T$, where $h_U$ is its limit, $\varsigma^U_N$ is a centred mean over units of order $N^{-1/2}$ and $\varsigma^U_T$ is of order $T^{-1/2}$ with mean zero given the $\tilde O_i$; and likewise for $H_T$. Let
\[
a^\circ_i=\pi_i\big[m_T(\eta_i)-\{\chi(W_i)-\bar\chi(\eta_i)\}^\T\Theta^\dagger\Delta_\upsilon+A_i\bar\tau_1(\eta_i)\big]+\kappa^U(\tilde O_i)-h_U^\T j_U^{-1}\Phi_{U,i},
\]
less its expectation, let $b^\circ_t$ be the corresponding expression for periods, and let $x^\circ_{NT}$ be the sum of the $d_{it}$, of $-\varsigma^{U\T}_Tj_U^{-1}\sum_i\Phi_{U,i}$, of $-\varsigma^{T\T}_Nj_T^{-1}\sum_t\Phi_{T,t}$ and of the fourth term of (\ref{eq:expand}). In the second and third of these parts, the products of two terms of the same unit, or of the same period, are $O_p(N^{-1}T^{-1/2}+N^{-1/2}T^{-1})$ in total; we count them with the terms of smaller order below. Each remaining part of $x^\circ_{NT}$ has mean zero given the $\tilde O_i$ and given the $\tilde Q_t$, so that $x^\circ_{NT}$ is uncorrelated with $\sum_ia^\circ_i$ and $\sum_tb^\circ_t$, which are independent of each other, and its variance $V_x$ is of order $(NT)^{-1}$.

\emph{Centre.} The first term of (\ref{eq:expand}) has expectation $\tau_{UT}+\E_{G_1}(m_T)-\E_{G_0}(\bar q_Um_T)$, and the other terms have expectation zero to the order considered. Under the representation of Theorem~\ref{th:NT}, $\E_{G_1}(m_T)-\E_{G_0}(\bar q_Um_T)=\sum_k\sigma_k\Delta^U_k\Delta^T_k$, which is zero when the unit weights, the time weights or the bridge is correct. Hence $\hat\tau-\tau_{UT}=\sum_ia^\circ_i+\sum_tb^\circ_t+x^\circ_{NT}$ plus terms that remain to be bounded.

\emph{Terms of smaller order.} These are $r_{NT}$, the product $-\varsigma^{U\T}_Nj_U^{-1}\sum_i\Phi_{U,i}$ and its counterparts, and the effect of replacing the derivative matrices by their limits. Those that arise from the unit direction are of order $N^{-1}$ in general, which is of smaller order than $V_a^{1/2}$. If $a^\circ_i=0$ for the reasons given next, then, after the constant value of $m_T$ is subtracted from every $R_i$, which changes neither $\hat\tau$ nor the totals (see the paragraph on constants), their coefficients are means of quantities with mean zero given $\tilde O_i$, of order $T^{-1/2}$, and the terms are of order $N^{-1}T^{-1/2}$, which is of smaller order than $V_x^{1/2}$. The same holds with units and periods exchanged.

\emph{The two variances.} Suppose that the expected effect is constant, so that $\bar\tau_1$ and $\bar\tau_2$ drop out on centring. If the time weights are correct, $m_T=0$ and $\Delta_\upsilon=0$, because a weighting bridge balances every function of the time component; then $\kappa^U=0$ and $h_U=0$, so that $a^\circ_i=0$ and $V_a=0$. In the default form $\Theta^\dagger=0$ and $\kappa^U=0$, and if the outcome model is correct in the time direction $m_T$ is a constant, which cancels between $\pi_im_T$ and $h_U^\T j_U^{-1}\Phi_{U,i}$ as shown above; again $a^\circ_i=0$. The same arguments give $V_b=0$ if the unit weights are correct, or in the default form if the outcome model is correct in the unit direction. When the bridge has terms that the weights do not balance and neither set of weights is correct, $\Delta_\chi$ and $\Delta_\upsilon$ are not zero, and the noise of the proxies and the estimation of $\Theta$ contribute to $a^\circ_i$ and to $b^\circ_t$ even if the bridge is correct. When $V_x/(V_a+V_b)\to0$ the error is, to first order, a sum of independent terms over units plus an independent sum over periods, and the central limit theorem applies as in part (i).

\emph{The variance estimators.} Given the period records $\tilde{\mathcal Q}=(\tilde Q_t:t\in\cO\cup\cM)$, $\hat\theta_T$ is fixed, and the estimates solve estimating equations over units as in part (i). The totals $a_i$, evaluated at the limits of $\hat\theta_U$ and $\hat\Theta$ given $\tilde{\mathcal Q}$ and at $\hat\theta_T$, are independent over units, with one law in each group, and as in part (i) $\hat V_U$ is the sum of their conditional variances up to a factor that converges to one. By (\ref{eq:expand}), $a_i$ less its conditional mean is $a^\circ_i+x^\circ_i$, where $x^\circ_{NT}=\sum_ix^\circ_i$ and $x^\circ_i$ has mean zero given $\tilde{\mathcal Q}$ and given $\tilde O_i$; the fourth term of (\ref{eq:expand}) and the term in $\varsigma^T_N$ enter $x^\circ_i$ because $H_U$ and $\pi^\lambda_t$ in $a_i$ are evaluated at $\hat\theta_T$. The sum of the conditional variances is $V_a+\sum_i\mathrm{var}(x^\circ_i\mid\tilde{\mathcal Q})+2\sum_i\mathrm{cov}(a^\circ_i,x^\circ_i\mid\tilde{\mathcal Q})$. The second term is $V^U_x$, the conditional variance of $x^\circ_{NT}$ given $\tilde{\mathcal Q}$. It has expectation $V_x$, because $\E(x^\circ_{NT}\mid\tilde{\mathcal Q})=0$, and is $O_p\{(NT)^{-1}\}$, but it need not converge to $V_x$ in ratio: the parts of $x^\circ_{NT}$ that are products of a sum over units and a sum over periods, and the part of the $d_{it}$ that is a function of $\tilde O_i$ and $\tilde Q_t$, have conditional variances that are quadratic forms in sums over periods. The third is zero if $a^\circ_i=0$, and otherwise it is a sum over periods of terms with mean zero, of order $N^{-1}T^{-1/2}$, which is of smaller order than $V_a$. Hence $\hat V_U/(V_a+V^U_x)$ converges to one in probability, and the same argument given the unit records gives the limit of $\hat V_T$, with $V^T_x$ the conditional variance of $x^\circ_{NT}$ given the $\tilde O_i$.

\paragraph{Part (iv).} Under the conditions of this part $a^\circ_i=0$ and $b^\circ_t=0$, the three estimands coincide, and $\hat\tau-\tau=x^\circ_{NT}$ up to terms of order $N^{-1}T^{-1/2}+N^{-1/2}T^{-1}$, which are of smaller order than $(NT)^{-1/2}$. Condition in addition on $\tilde{\mathcal Q}$, so that the conditioning is on the time components and on the outcomes of the proxy units, as in part (i). Then $\hat\theta_T$, the $\pi_t$ and the time proxies are fixed, and to this order $x^\circ_{NT}$ is a sum $\sum_ix^\circ_i$ over the units of the contrast of terms that are independent, with one law in each group. Indeed, the sum over $t$ of the $d_{it}$ is a function of the record of unit $i$ and of $\tilde{\mathcal Q}$; in the part of $x^\circ_{NT}$ in $\varsigma^T_N$ and in the fourth term of (\ref{eq:expand}) the sum over periods is fixed and the other factor is a sum over units; and in the part in $\varsigma^U_T$ the mean over units that defines $\varsigma^U_T$ may be replaced by its conditional expectation given $\tilde{\mathcal Q}$, which is fixed, with an error of order $(NT)^{-1/2}$ that changes $x^\circ_{NT}$ by $O_p(N^{-1}T^{-1/2})$. The conditional means of the $x^\circ_i$ sum to zero, because each part of $x^\circ_{NT}$ has mean zero given $\tilde{\mathcal Q}$, and their conditional variances sum to $V^U_x$. By the regularity conditions the sum over units of the conditional absolute moments of order $2+\delta$ of the centred $x^\circ_i$ is $O_p(N^{-1-\delta}T^{-1-\delta/2})$. Since $NT\,V^U_x$ is bounded away from zero in probability, the ratio of this sum to $(V^U_x)^{1+\delta/2}$ is $O_p(N^{-\delta/2})$, and the central limit theorem of Lyapunov, applied given $\tilde{\mathcal Q}$, shows that $\mathrm{pr}\{(V^U_x)^{-1/2}x^\circ_{NT}\le z\mid\tilde{\mathcal Q}\}$ converges in probability to the standard normal distribution function at every $z$. By the argument for the variance estimators with $a^\circ_i=0$, $\hat V_U/V^U_x$ converges to one in probability: the totals are then of order $N^{-1}T^{-1/2}$, after the constant value of $m_T$ is subtracted from every $R_i$, and replacing the estimates by their limits changes them by terms of order $N^{-3/2}T^{-1/2}$. Hence the distribution function of $\hat V_U^{-1/2}(\hat\tau-\tau)$ given $\tilde{\mathcal Q}$ converges in probability to that of the standard normal law, and so does the unconditional one, by dominated convergence. In the limit the law of $(NT)^{1/2}x^\circ_{NT}$ is a mixture of normal laws with the random variance $NT\,V^U_x$, and it is normal only if this variance converges in probability to a constant. Exchanging units and periods gives the statement for $\hat V_T$.

\paragraph{Remarks.} When the expected effect varies with the unit component, $\bar\tau_1(\eta_i)$ contributes to $a^\circ_i$ for the treated units, and when it varies with the time component $\bar\tau_2(\xi_t)$ contributes to $b^\circ_t$, so that both $V_a$ and $V_b$ can be positive although both sets of weights are correct. The sum $\hat V_U+\hat V_T$ estimates $V_a+V_b+V^U_x+V^T_x$, whose expectation, $V_a+V_b+2V_x$, is at least the variance of $\hat\tau$. When $x^\circ_{NT}$ is the leading term its limit is in general a mixture of normal laws, and part (iv) gives the limit of the studentized statistic without deriving it.

\subsection{General estimating equations and the two-way variance}\label{sec:generalee}

The proof above is written in the notation of the default estimators. This subsection gives the changes needed for nuisance estimators that solve estimating equations of the form (\ref{eq:ee}), and proves the statements about $\hat V$ in part (v) of the theorem.

\paragraph{Setting.} The unit weights are $\omega_i=q_U(Z^+_i;\theta_U)/N_0$ for $i\in\cC$, and $\hat\theta_U$ solves $\sum_{i\in\cC\cup\cT}\Phi_{U,i}(\theta_U)=0$, where $\Phi_{U,i}(\theta_U)=\Phi_U(A_i,Z^+_i,W^+_i;\theta_U)$ has the dimension of $\theta_U$ and the first component of the equation is $\sum_{i\in\cC}\omega_i=1$. The time weights and $\Phi_{T,t}(\theta_T)$ are defined in the same way from the outcomes of the proxy units. The bridge is $h(w,v;\Theta)$, and $\hat\Theta$ solves $\sum\Phi_{\Theta,it}(\Theta)=0$, the sum being over the untreated cells of the contrast, where $\Phi_{\Theta,it}(\Theta)=\Phi_\Theta(Y_{it},Z_i,W_i,Z_t,W_t;\Theta)$ has the dimension of $\Theta$. The functions $q_U$, $q_T$, $h$, $\Phi_U$, $\Phi_T$ and $\Phi_\Theta$ are twice continuously differentiable in their parameters, with derivatives dominated by functions that have finite moments of order greater than two; the estimators converge in probability to limits $(\theta_U^\dagger,\theta_T^\dagger,\Theta^\dagger)$ at which the expectations of the three equations vanish and their derivative matrices have nonsingular limits $j_U$, $j_T$ and $j_\Theta$; and the other regularity conditions are those of Appendix~\ref{sec:proofclt}. The default estimators are the case $\Phi_{U,i}=\omega_i(\gamma)b(W_i)$ for $i\in\cC$, $\Phi_{U,i}=-b(W_i)/N_1$ for $i\in\cT$, $\Phi_{T,t}$ defined likewise, and $\Phi_{\Theta,it}$ the elements of $\tilde\chi(Z_i)r_{it}(\Theta)\tilde\upsilon(Z_t)^\T$. Other cases are weights $q_U(z;\theta)$ that are another positive function of $\theta^\T z$, weights that balance other functions of $W^+_i$, weights with more balance functions than parameters fitted by the generalized method of moments with a fixed weight matrix, and bridges that are not linear in $\Theta$. Estimators that are not smooth functions of a parameter of fixed dimension, such as the fallback weights or nonparametric bridges, are not covered.

\paragraph{The cell contributions.} Let $E_t=\sum_i\pi^\omega_ir_{it}$ and $R_i=\sum_t\pi^\lambda_tr_{it}$, and let
\begin{gather*}
H_{U,t}=\frac{\partial E_t}{\partial\theta_U}=-\frac1{N_0}\sum_{i\in\cC}\dot q_U(Z^+_i)r_{it},\qquad H_{T,i}=\frac{\partial R_i}{\partial\theta_T}=-\frac1{T_0}\sum_{t\in\cO}\dot q_T(Z^+_t)r_{it},\\
H_\Theta=\frac{\partial\hat\tau}{\partial\Theta}=-\sum_i\sum_t\pi^\omega_i\pi^\lambda_t\dot h(W_i,W_t),
\end{gather*}
where a dot denotes the derivative with respect to the parameter, so that $H_U=\sum_t\pi^\lambda_tH_{U,t}$ and $H_T=\sum_i\pi^\omega_iH_{T,i}$ are the derivatives of $\hat\tau$ with respect to $\theta_U$ and $\theta_T$. Let $J_U=\sum_i\partial \Phi_{U,i}/\partial\theta_U^\T$, $J_T=\sum_t\partial \Phi_{T,t}/\partial\theta_T^\T$ and $J_\Theta=\sum_{i,t}\partial\Phi_{\Theta,it}/\partial\Theta^\T$. By the implicit function theorem, a change $\Delta$ in the left side of the third equation of (\ref{eq:ee}) changes $\hat\Theta$ by $-J_\Theta^{-1}\Delta$ and $\hat\tau$ by $-H_\Theta^\T J_\Theta^{-1}\Delta$ to first order, so that cell $(i,t)$ contributes $-H_\Theta^\T J_\Theta^{-1}\Phi_{\Theta,it}$ through the bridge; for the default bridge this is $\kappa_{it}r_{it}$, with $\kappa_{it}$ as in Appendix~\ref{sec:proofclt}. In the same way unit $i$ contributes $-H_U^\T J_U^{-1}\Phi_{U,i}$ through the unit weights, which is the sum over $t$ of the third term of (\ref{eq:cell}), and period $t$ contributes $-H_T^\T J_T^{-1}\Phi_{T,t}$, the sum over $i$ of its fourth term. Because $\sum_i\Phi_{U,i}(\hat\theta_U)=0$ and $\sum_t\Phi_{T,t}(\hat\theta_T)=0$, the fourth term sums to zero over $t$ and the third over $i$, and the row and column sums of (\ref{eq:cell}) are
\[
a_i=\pi^\omega_iR_i-H_\Theta^\T J_\Theta^{-1}\sum_t\Phi_{\Theta,it}-H_U^\T J_U^{-1}\Phi_{U,i},\qquad b_t=\pi^\lambda_tE_t-H_\Theta^\T J_\Theta^{-1}\sum_i\Phi_{\Theta,it}-H_T^\T J_T^{-1}\Phi_{T,t},
\]
which for the default estimators are the totals used in Appendix~\ref{sec:proofclt}. With penalized weights $J_U^{-1}$ and $J_T^{-1}$ are replaced as in Appendix~\ref{app:penalized}, the sums of $\Phi_{U,i}$ and of $\Phi_{T,t}$ are not exactly zero, and the totals are computed from the last display.

\paragraph{Parts (i) and (ii).} Given the time components and the outcomes of the proxy units, $(\hat\theta_U,\hat\Theta,\hat\tau)$ solve $\sum_i\Phi_{U,i}(\theta_U)=0$, $\sum_i\{\sum_t\Phi_{\Theta,it}(\Theta)\}=0$ and $\tau-N_1^{-1}\sum_{\cT}R_i+N_0^{-1}\sum_{\cC}q_U(Z^+_i;\theta_U)R_i=0$. These are estimating equations for two independent samples of units, and the expansion of part (i) of Appendix~\ref{sec:proofclt} holds with $a_i$ as above; its proof uses the form of $\Phi_U$ and of $\Phi_\Theta$ only through the regularity conditions. The centre $\tau^\dagger$ equals $\tau_U$ when the limit of the unit weights is a weighting bridge, by Lemma~\ref{le:bal} as before and for any $\Theta^\dagger$, and when the outcome bridge is correct, by the argument for Proposition~\ref{prop:anyweights}. Part (ii) follows by exchanging units and periods.

\paragraph{Part (iii).} The expansion (\ref{eq:expand}) holds with $(\pi_i\pi_t+\kappa_{it})r_{it}$ replaced by $\pi_i\pi_tr_{it}-H_\Theta^\T J_\Theta^{-1}\Phi_{\Theta,it}$. The bilinear form of the default bridge was used only to write the mean of $r_{it}$ given $\tilde O_i$ and $\xi_t$. In general this mean is $f(\eta_i,\xi_t)-\{\bar h(W_i,\xi_t)-Kh(\eta_i,\xi_t)\}$ in an untreated cell, where $\bar h(w,u)=\E\{h(w,W_t;\Theta^\dagger)\mid \xi_t=u\}$, and the projection of $\sum_t\pi_i\pi_tr_{it}$ on $\tilde O_i$ is
\[
\pi_i\Big[m_T(\eta_i)-\int\{\bar h(W_i,u)-Kh(\eta_i,u)\}\{dF_1(u)-\bar q_T(u)\,dF_0(u)\}+A_i\bar\tau_1(\eta_i)\Big],
\]
with the corresponding expression for periods. The limit of $H_\Theta$ is $-\int\!\!\int K\dot h(\eta,u)\{dG_1(\eta)-\bar q_U(\eta)\,dG_0(\eta)\}\{dF_1(u)-\bar q_T(u)\,dF_0(u)\}$, which is zero when the limit of either set of weights is a weighting bridge, and the projections $\kappa^U$ and $\kappa^T$ of the bridge term then vanish. The other steps are unchanged. In particular, if the expected effect is constant and the limit of the time weights is a weighting bridge, then $dF_1-\bar q_T\,dF_0=0$, so that $m_T=0$, the integral in the last display is zero, $h_U=0$ and $a^\circ_i=0$, whence $V_a=0$; likewise $V_b=0$ when the limit of the unit weights is a weighting bridge.

\paragraph{Part (v): the two-way variance.} Under the moment conditions the $x_{it}$ are of order $(NT)^{-1}$ in mean square, uniformly in the cell, so that $\hat V_C=O_p\{(NT)^{-1}\}$. Let $\hat V_2=\hat V_U+\hat V_T-\hat V_C$, so that $\hat V=\max(\hat V_U,\hat V_T,\hat V_2)$. Since $\hat V_U=\hat V_2-(\hat V_T-\hat V_C)\le\hat V_2+\hat V_C$, and likewise for $\hat V_T$,
\[
\hat V_2\le\hat V\le\hat V_2+\hat V_C.
\]
In part (iii), $\hat V_U/(V_a+V^U_x)$ and $\hat V_T/(V_b+V^T_x)$ converge to one in probability, and $V^U_x$ and $V^T_x$ are $O_p\{(NT)^{-1}\}$. Hence, if $NT(V_a+V_b)\to\infty$, then $V^U_x/(V_a+V_b)$, $V^T_x/(V_a+V_b)$ and $\hat V_C/(V_a+V_b)$ converge to zero in probability, so that $\hat V_2/(V_a+V_b)$ and $\hat V/(V_a+V_b)$ converge to one in probability, and by the central limit theorem of part (iii) $\hat V^{-1/2}(\hat\tau-\tau_{UT})$ converges in law to a standard normal variable. In parts (i), (ii) and (iv), $\hat V\ge\hat V_U$ and $\hat V\ge\hat V_T$, so that the interval based on $\hat V$ contains the interval of that part and its limiting coverage is at least the nominal level.

Under this condition the term $\hat V_C$ is of smaller order than $V_a+V_b$, and it is subtracted because it matters in panels of moderate size. At the limits of the estimates, and with $H_{U,t}$ and $H_{T,i}$ replaced by their conditional expectations given $\tilde Q_t$ and given $\tilde O_i$, a cell contribution in the group of cells with $A_i=a$ and a period of type $p$ is $x_{it}=\alpha_{ip}+\beta_{at}+d_{it}$ up to a constant, where $\alpha_{ip}=\E(x_{it}\mid \tilde O_i)$ depends on the cell through $i$ and $p$ only, $\beta_{at}=\E(x_{it}\mid \tilde Q_t)$ through $t$ and $a$ only, and the $d_{it}$ have mean zero given $\tilde O_i$ and given $\tilde Q_t$ and are uncorrelated across cells, as in the proof of part (iii); they now include the third and fourth terms of (\ref{eq:cell}), which account for the terms in $\varsigma^U_T$ and $\varsigma^T_N$ of that proof. The sum of the $d_{it}$ is the part of $x^\circ_{NT}$ that is specific to cells, and its variance is counted in both $\hat V_U$ and $\hat V_T$. The expectation of $\hat V_C$ is this variance plus the sums of the variances of the $\alpha_{ip}$ and of the $\beta_{at}$, which are of orders $V_a/T$ and $V_b/N$. The term of second order in (\ref{eq:expand}) is also counted in both $\hat V_U$ and $\hat V_T$ and is not removed; like the excess of $\hat V_C$, it matters only when $V_a$ and $V_b$ are both zero, and then $\hat V\ge\hat V_U$, which estimates $V^U_x$ (part (iv)). When the periods are fixed and the cells are independent given the components, the expectation of $\hat V_T$ is close to that of $\hat V_C$, because a period total is then a sum of independent cell contributions, and $\hat V$ is close to $\hat V_U$; it is conservative to the extent that $\hat V_T-\hat V_C$ is positive by chance. Centring the cell contributions by rows and by columns within each group as well removes $\alpha_{ip}$ and $\beta_{at}$ from $\hat V_C$, but makes $\hat V$ more conservative when one dimension is small: in the designs of Table~\ref{tab:twoway} with many units and six periods its interval was 7 to 8\% longer than that reported, with the same coverage to within one percentage point when both dimensions are large. With the Bartlett weights of Section~\ref{sec:inference}, the products of the centred contributions of the same unit at the lags used for $\hat V_T$ are added to $\hat V_C$ with the same weights.

\begin{table}[!htp]
\centering
\caption{The variance estimators in the designs of Appendix~\ref{sec:cfsim}: standard deviation (SD) of TRIP, and coverage (\%) and mean length of the 95\% interval based on the variance estimator of the large dimension alone, on the larger of $\hat V_U$ and $\hat V_T$, and on $\hat V$ of (\ref{eq:vhat}). Where the effect varies, independent normal terms with standard deviations 0.17 and 0.10 are added to the effects of the treated units and of the periods after the date; 1000 replications when both dimensions are large and 500 otherwise}\label{tab:twoway}
\scriptsize
\begin{tabular}{lr c rr c rr c rr}
 & & & \multicolumn{2}{c}{$\hat V_U$ or $\hat V_T$} & & \multicolumn{2}{c}{$\max(\hat V_U,\hat V_T)$} & & \multicolumn{2}{c}{$\hat V$}\\
 & SD & & Cov & Len & & Cov & Len & & Cov & Len\\[3pt]
\multicolumn{9}{l}{\emph{Many units and periods}}\\
All three correct & 0.0073 & & -- & -- & & 95 & 0.028 & & 95 & 0.028\\
\quad effect varies over units & 0.0156 & & -- & -- & & 95 & 0.061 & & 95 & 0.062\\
\quad effect varies over periods & 0.0163 & & -- & -- & & 93 & 0.060 & & 93 & 0.060\\
\quad effect varies over both & 0.0218 & & -- & -- & & 85 & 0.064 & & 92 & 0.080\\
Bridge alone correct & 0.0076 & & -- & -- & & 96 & 0.030 & & 96 & 0.030\\
\quad effect varies over both & 0.0211 & & -- & -- & & 87 & 0.065 & & 94 & 0.080\\
Unit weights alone correct & 0.0131 & & -- & -- & & 92 & 0.047 & & 92 & 0.047\\
Time weights alone correct & 0.0121 & & -- & -- & & 91 & 0.040 & & 91 & 0.040\\
\multicolumn{9}{l}{\emph{Many units}}\\
All three correct & 0.0213 & & 94 & 0.079 & & 95 & 0.095 & & 95 & 0.095\\
Unit weights alone correct & 0.0413 & & 93 & 0.124 & & 97 & 0.177 & & 97 & 0.180\\
\multicolumn{9}{l}{\emph{Many periods}}\\
All three correct & 0.0185 & & 94 & 0.069 & & 96 & 0.074 & & 97 & 0.076\\
Time weights alone correct & 0.0418 & & 92 & 0.133 & & 94 & 0.140 & & 95 & 0.144\\
\end{tabular}
\end{table}

In the designs of Table~\ref{tab:twoway} with one large dimension, the interval based on $\hat V$ is 8 to 45\% longer than that based on the variance estimator of the large dimension alone, and within 3\% of that based on the larger of $\hat V_U$ and $\hat V_T$. In the design of that table with all three correct and both dimensions large, in which $V_a=V_b=0$, the intervals based on $\hat V_U$ alone and on $\hat V_T$ alone, computed for the average over splits, covered in 94 and 92\% of the 1000 samples.

\section{Penalized weights and bridge: proof of Proposition~\ref{prop:ridge}}\label{app:penalized}

(a) The weights depend on $\gamma_1$ only and are positive and sum to one by construction. The criterion is continuous in $\gamma_1$, is finite at $\gamma_1=0$, and is at least $\varpi_U\|S_U\gamma_1\|^2$, which tends to infinity with $\|\gamma_1\|$ when $S_U$ has positive diagonal; the minimum is therefore attained on a compact set.

(b) Let $F_N(\gamma_1)$ be the vector in braces in (\ref{eq:ridge}), premultiplied by $D_U$, $G_N$ its derivative, and $F$ and $G$ their limits, which exist uniformly near $\gamma^\dagger_1$ by Assumption~\ref{as:R}. The penalized estimate $\hat\gamma_{1\varpi}$ converges to $\gamma_1^\dagger$ by that assumption, and as a minimizer of a differentiable criterion it satisfies the first-order condition $G_N(\hat\gamma_{1\varpi})^\T F_N(\hat\gamma_{1\varpi})+\varpi_U S_U^2\hat\gamma_{1\varpi}=0$. Since $\varpi_U\to0$ and $S_U$ is bounded in probability, the limit of this condition is $G(\gamma_1^\dagger)^\T F(\gamma_1^\dagger)=0$, and $F(\gamma_1^\dagger)=0$ because $G(\gamma_1^\dagger)$ is nonsingular. By the uniform convergence of $F_N$ and $G_N$ near $\gamma_1^\dagger$, the equation $F_N=0$, which is (\ref{eq:balU}) with $\gamma_0$ profiled out, then has with probability tending to one a solution $\hat\gamma_{10}$ that converges to $\gamma_1^\dagger$. The first-order condition and the expansion $F_N(\hat\gamma_{1\varpi})=G_N(\bar\gamma)(\hat\gamma_{1\varpi}-\hat\gamma_{10})$, in which each row of $G_N(\bar\gamma)$ is evaluated at a point between the two, give
\[
\hat\gamma_{1\varpi}-\hat\gamma_{10}=-\varpi_U\{G_N(\hat\gamma_{1\varpi})^\T G_N(\bar\gamma)\}^{-1}S_U^2\hat\gamma_{1\varpi}=O_p(\varpi_U).
\]
The estimate is a continuously differentiable function of $\gamma_1$ with derivative bounded in probability near $\gamma_1^\dagger$, so that $\hat\tau_\varpi-\hat\tau_0=O_p(\varpi_U)=o_p(N_0^{-1/2})$. The matrix $\Psi^{-1}M$ of Section~\ref{sec:trip} converges to the same limit as $J^{-1}$, so that the totals, and hence $\hat V_U$ and $\hat V_T$, agree to first order. Exchanging units and periods gives the statement for time weights.

(c) Write $\chi_i=\chi(W_i)$, $\tilde\chi_i=\tilde\chi(Z_i)$, $\upsilon_t=\upsilon(W_t)$ and $\tilde\upsilon_t=\tilde\upsilon(Z_t)$, and let $\hat\Theta_0$ be the solution of $\Xi\,\mathrm{vec}(\Theta)=\Xi_Y$. Then $\mathrm{vec}(\hat\Theta)-\mathrm{vec}(\hat\Theta_0)=-\varpi_\Theta(\Xi^\T\Xi+\varpi_\Theta I)^{-1}\mathrm{vec}(\hat\Theta_0)$, so that $\|\hat\Theta-\hat\Theta_0\|\le\varpi_\Theta c^{-3}\|\Xi_Y\|$ when the smallest singular value of $\Xi$ exceeds $c$; the norms are Euclidean. By the Cauchy--Schwarz inequality,
\[
\|\Xi_Y\|^2\le\Bigl(\sum_i\|\tilde\chi_i\|^2\Bigr)\Bigl(\sum_t\|\tilde\upsilon_t\|^2\Bigr)\sum_{i,t}Y_{it}^2,
\]
with sums over the units and the periods of the contrast. By the scaling of the canonical variates the first factor is $r+O_p(N_1/N_0)$ and the second is $r$, so that $\|\Xi_Y\|=O_p\{(NT)^{1/2}\}$. The estimator (\ref{eq:tau}) depends on $\Theta$ through the term $-(\sum_i\pi^\omega_i\chi_i)^\T\Theta(\sum_t\pi^\lambda_t\upsilon_t)$, in which
\begin{align*}
\Bigl\|\sum_i\pi^\omega_i\chi_i\Bigr\|&\le N_1^{-1/2}\Bigl(\sum_{i\in\cT}\|\chi_i\|^2\Bigr)^{1/2}+\Bigl(r\sum_{i\in\cC}\omega_i^2\Bigr)^{1/2}=O_p(N_0^{-1/2}),\\
\Bigl\|\sum_t\pi^\lambda_t\upsilon_t\Bigr\|&\le r^{1/2}\Bigl\{T_1^{-1/2}+\Bigl(\sum_{t\in\cO}\lambda_t^2\Bigr)^{1/2}\Bigr\}=O_p(T_0^{-1/2}+T_1^{-1/2}).
\end{align*}
The two estimators therefore differ by at most the product of these two norms and $\|\hat\Theta-\hat\Theta_0\|$, which is $O_p\{\varpi_\Theta(NT)^{1/2}N_0^{-1/2}(T_0^{-1/2}+T_1^{-1/2})\}$, and $\varpi_\Theta\le100/(N_0T)$ with $N/N_0$ bounded gives the result. The bound holds for each split and so for the average over splits.

For comparison, the noise of the cells enters (\ref{eq:tau}) with the coefficients $\pi^\omega_i\pi^\lambda_t$, whose sum of squares is at least $N_0^{-1}(T_0^{-1}+T_1^{-1})$ because $\sum_{i\in\cC}\omega_i^2\ge N_0^{-1}$ and $\sum_{t\in\cO}\lambda_t^2\ge T_0^{-1}$. When the noise is independent across cells with variance at least $\sigma^2>0$, this term has standard deviation at least $\sigma\{N_0^{-1}(T_0^{-1}+T_1^{-1})\}^{1/2}$, and the effect of the penalty is of smaller order by the factor $(N_0T)^{-1/2}$. The condition on the singular value of $\Xi$ is that (\ref{eq:mom}) determines the bridge with proxies of fixed strength. It fails when a canonical correlation tends to zero, and the penalty then shrinks the corresponding coefficients towards zero.

\section{Any weights with a correct outcome bridge, and cross-fitting}\label{app:anyweights}

\subsection{Proof of Proposition~\ref{prop:anyweights}}

Let $r^*_{it}=Y_{it}-h(W_i,W_t;\Theta^\dagger)$, write $\tau(\eta,u)$ for the expected effect given the components, and consider first weights that are functions of the first proxy cells alone, such as the fallback weights (Lemma~\ref{le:kkt}) or the proxy weights at fixed values of their parameters. The contrasts $\pi^\omega$ and $\pi^\lambda$ sum to zero over units and over periods.

\emph{Many units and periods.} Let $\mathcal L$ consist of the components, the assignment and the first proxy cells, $Z^+_i$ for $i\in\cC\cup\cT$ and $Z^+_t$ for $t\in\cO\cup\cM$; the weights are functions of $\mathcal L$. Under Assumptions~\ref{as:units} and~\ref{as:periods} the noise is independent across cells given the components and the assignment (Appendix~\ref{app:proofs}), so that the noise of a cell of the contrast and the second proxies $W_i$ and $W_t$ depend on $\mathcal L$ through $(\eta_i,\xi_t)$ only, with laws that are the same for treated and control units and before and after the date by Assumptions~\ref{as:U}(a) and~\ref{as:T}(a), and $W_i$ and $W_t$ are independent given the components. Because the bridge is correct, $\mu-Kh(\cdot,\cdot\,;\Theta^\dagger)=\alpha(\eta)+\beta(u)$ for some $\alpha$ and $\beta$, and therefore
\[
E(r^*_{it}\mid\mathcal L)=\alpha(\eta_i)+\beta(\xi_t)+A_iP_t\,\tau(\eta_i,\xi_t).
\]
Since
\[
\sum_{i,t}\pi^\omega_i\pi^\lambda_t\{\alpha(\eta_i)+\beta(\xi_t)\}=0,\qquad\sum_{i,t}\pi^\omega_i\pi^\lambda_tA_iP_t\,\tau(\eta_i,\xi_t)=\frac1{N_1T_1}\sum_{i\in\cT}\sum_{t\in\cM}\tau(\eta_i,\xi_t),
\]
$\sum_{i,t}\pi^\omega_i\pi^\lambda_tr^*_{it}$ equals the average expected effect over the treated cells plus $S_e=\sum_{i,t}\pi^\omega_i\pi^\lambda_te_{it}$, with $e_{it}=r^*_{it}-E(r^*_{it}\mid\mathcal L)$. In a treated cell the deviation of the effect from its expectation given the components is kept apart from $e_{it}$; the average of these deviations over the treated cells converges to zero in probability by Assumption~\ref{as:R}, and $e_{it}$ is computed from the untreated outcome. As in the proof of Theorem~\ref{th:NT}, $e_{it}$ depends on the noise of cell $(i,t)$, of unit $i$ in $\mathcal B_W$ and of the units of $\mathcal H_W$ in period $t$, so that $e_{it}$ and $e_{js}$ are independent given $\mathcal L$ unless $i=j$ or $t=s$, and the bound of that proof gives $E(S_e^2\mid\mathcal L)\le s^2\{\sum_i(\pi^\omega_i)^2(\sum_t|\pi^\lambda_t|)^2+\sum_t(\pi^\lambda_t)^2(\sum_i|\pi^\omega_i|)^2\}$, which converges to zero in probability under the condition on the weights, and is $O_p(N_0^{-1}+N_1^{-1}+T_0^{-1}+T_1^{-1})$ for weights with the envelopes of Assumption~\ref{as:R}. The average expected effect over the treated cells differs from $\tau_{UT}$ by a term that converges to zero in probability.

\emph{Many units.} Condition on the time components and on the outcomes of the proxy units, which fix $Z^+_t$, $W_t$ and the time weights, and let $\mathcal L_U$ consist in addition of $(\eta_i,A_i,Z^+_i)$ for the units of the contrast. In this limit the bridge is correct if, for each period $t$ of the contrast and the realized $W_t$, $E\{h(W_i,W_t;\Theta^\dagger)\mid\eta_i\}=\mu(\eta_i,\xi_t)-\alpha(\eta_i)-\beta_t$, the expectation being over the noise of the unit in $\mathcal B_W$ (Section~\ref{sec:assump}). By Assumption~\ref{as:U}(a) and (b), the noise of unit $i$ in $\mathcal B_W$ and in $\cO\cup\cM$ is independent of $(A_i,Z^+_i)$ given $\eta_i$, so that $E(r^*_{it}\mid\mathcal L_U)=\alpha(\eta_i)+\beta_t+A_iP_t\,\tau(\eta_i,\xi_t)$, and the decomposition above holds with $\beta_t$ in place of $\beta(\xi_t)$. By Assumption~\ref{as:units} the sums $\sum_t\pi^\lambda_te_{it}$ are independent over units given $\mathcal L_U$, with mean zero, so that
\[
E(S_e^2\mid\mathcal L_U)\le s^2\Big(\sum_t|\pi^\lambda_t|\Big)^2\sum_i(\pi^\omega_i)^2,
\]
where $s^2$ bounds the conditional variances of the residuals (Assumption~\ref{as:R}); the right side converges to zero in probability under the condition on the unit weights, and is $O_p(N_0^{-1}+N_1^{-1})$ for weights with the envelope of that assumption. The average expected effect over the treated cells, given the time components, differs from $\tau_U$ by a term that converges to zero. This part uses Assumptions~\ref{as:units}, \ref{as:U}(a) and (b) and~\ref{as:R} only. If instead the default bridge were a two-way bridge in the sense of the limit with many units and periods, the term $-\{\sum_i\pi^\omega_i\bar\chi(\eta_i)\}^\T\Theta^\dagger\sum_t\pi^\lambda_t\{\upsilon(W_t)-\bar\upsilon(\xi_t)\}$ would remain in the error, because the noise of the time proxies does not average out over a fixed number of periods; this is why the condition is stated given the time proxies. For time proxies that are weighted sums over a number of proxy units that increases with the number of units, as the default ones are, the noise of $W_t$ is of smaller order than its systematic part, so that the two notions agree in the limit; we do not formalize this. The limit with many periods is the same with units and periods exchanged, under Assumptions~\ref{as:periods}, \ref{as:T}(a) and (b) and~\ref{as:R}.

\emph{Estimated parameters and the bridge.} The parameters of the proxy weights depend on the second proxies. By Assumption~\ref{as:R} they converge in probability and the sample means above converge uniformly over a neighbourhood of the limit, which may be the limit of penalized weights with any fixed penalties, so that the argument applies at the limit. A rule that chooses between two sets of weights gives an estimator that equals one of two consistent estimators, and is consistent. Finally, for the default bridge,
\[
\hat\tau(\hat\Theta)-\hat\tau(\Theta^\dagger)=-\Big\{\sum_i\pi^\omega_i\chi(W_i)\Big\}^\T(\hat\Theta-\Theta^\dagger)\Big\{\sum_t\pi^\lambda_t\upsilon(W_t)\Big\},
\]
in which both imbalances are bounded in probability and $\hat\Theta-\Theta^\dagger\to0$; for a bridge that is not linear in its parameter the difference converges to zero by the continuity and the envelope of Assumption~\ref{as:R}.

For the asymptotic distribution, the expansion in the proof of Theorem~\ref{thm:clt} (Appendix~\ref{sec:proofclt}) applies with the balance equations replaced by the first-order conditions of the penalized criterion (\ref{eq:ridge}). Write $G(\gamma_1)=D_U\{\sum_{i\in\cC}\omega_i(\gamma_1)\tilde b(W_i)-N_1^{-1}\sum_{i\in\cT}\tilde b(W_i)\}$ and $\dot G$ for its derivative. The penalized parameter solves $\dot G^\T G+\varpi_U S_U^2\gamma_1=0$, and its derivative with respect to the vector of balance moments is $-(\dot G^\T\dot G+\varpi_U S_U^2+R)^{-1}\dot G^\T D_U$, where $R$ collects second derivatives of $\omega_i$ multiplied by $G$ and vanishes when the balance is exact. This matrix replaces $J_U^{-1}$ in (\ref{eq:cell}); the time weights are treated in the same way. The code computes these terms.

\subsection{The average over splits: proof of Theorem~\ref{thm:cf}}

Fix the division of the untreated units into $G_1$, $G_2$ and $G_3$, which is independent of the data. In split $k$ the proxies are $Z_i=\zeta(Y_{i,\mathcal B_Z};\hat\theta_k)$ and $W_i=\zeta(Y_{i,\mathcal B_W};\hat\theta'_k)$, the loadings $\hat\theta_k$ and $\hat\theta'_k$ being computed from the outcomes of the proxy units of the split in all periods, and the time weights $\hat\lambda_k$ are functions of the outcomes of the proxy units in the periods of $\cO\cup\cM$. Write $\vartheta=(\theta,\theta',\lambda)$, and $S_k(\vartheta)=\sum_{i\in\cC_k\cup\cT}a^{(k)}_i(\vartheta)$ for the sum of the unit totals of split $k$, less $\tau_U$, when the loadings and the time weights are held at $\vartheta$; for fixed $\vartheta$, $S_k(\vartheta)$ is a sum of functions of the records of the control and treated units of the contrast only.

(i) By Theorem~\ref{thm:clt}(i), applied given the outcomes of the proxy units, $\hat\tau_k-\tau_U=S_k(\hat\vartheta_k)+o_p(N^{-1/2})$. Let $\vartheta^*$ be the limit of $\hat\vartheta_k$, which does not depend on $k$ because the groups are exchangeable. Since the unit direction or the outcome bridge is correct for all loadings and time weights near $\vartheta^*$, Theorem~\ref{th:N}, which holds for any time weights, or Proposition~\ref{prop:anyweights} gives $E\{S_k(\vartheta)\mid \xi\}=0$ for all $\vartheta$ in a neighbourhood $\mathcal N$ of $\vartheta^*$. Stochastic equicontinuity of $N^{1/2}S_k$ at $\vartheta^*$ and $\hat\vartheta_k-\vartheta^*=O_p(N^{-1/2})$ then give $S_k(\hat\vartheta_k)-S_k(\vartheta^*)=o_p(N^{-1/2})$. This is the step at which the roles of a unit as a proxy unit drop out: a proxy unit affects split $k$ only through $\hat\vartheta_k$, and the derivative of $E\,S_k(\vartheta)$ in $\vartheta$ is zero. Averaging over the twelve splits,
\[
\bar\tau-\tau_U=\sum_i\bar a^*_i+o_p(N^{-1/2}),\qquad\bar a^*_i=\frac1{12}\sum_ka^{(k)}_i(\vartheta^*),
\]
where $a^{(k)}_i(\vartheta^*)=0$ if unit $i$ is a proxy unit in split $k$. Each $\bar a^*_i$ is a function of the record of unit $i$, its group and its treatment, so that, given $\xi$, the $\bar a^*_i$ are independent within the strata of treated and untreated units with mean zero, and the Lindeberg condition follows from the moments of order greater than two. Hence $\{\sum_i\mathrm{var}(\bar a^*_i\mid \xi)\}^{-1/2}(\bar\tau-\tau_U)$ converges to a standard normal variable. The averaged totals $\bar a_i$ differ from $\bar a^*_i$ by terms that converge to zero uniformly in $i$ after multiplication by $N$, by Assumption~\ref{as:R} and the convergence of $\hat\vartheta_k$ and of the parameters of the weights, so that $\bar V_U/\sum_i\mathrm{var}(\bar a^*_i\mid \xi)\to1$ in probability.

(ii) With the units fixed and the periods increasing, every period of $\cO\cup\cM$ belongs to the contrast in every split, and its time proxies are functions of its own record, with loadings that are fixed given the outcomes in the proxy blocks. The proxy blocks are exchanged between splits but never enter the contrast, and the theorem is stated given their outcomes. The loadings of the unit proxies are computed from the outcomes of the proxy units in all periods, and so depend on the period records. As in (i), the sum of the period totals of a split at fixed loadings, less $\tau_T$, has mean zero for all loadings near their limit, and stochastic equicontinuity with the rate $T^{-1/2}$ of the loadings shows that their estimation changes $\hat\tau_k$ by $o_p(T^{-1/2})$. By Theorem~\ref{thm:clt}(ii) with the loadings at their limits, $\hat\tau_k-\tau_T=\sum_tb^{(k)}_t+o_p(T^{-1/2})$ for each $k$, so that $\bar\tau-\tau_T=\sum_t\bar b_t+o_p(T^{-1/2})$, where $\bar b_t$ is a function of the record of period $t$ given the unit components and the outcomes in the proxy blocks. The rest of the argument is that of (i), with periods in place of units.

(iii) Combine (i) and (ii) with the decomposition in the proof of Theorem~\ref{thm:clt}(iii): the projection of $\bar\tau$ on the unit records is $\sum_i\bar a^\circ_i$, that on the period records $\sum_t\bar b^\circ_t$, and the remainder is of order $(NT)^{-1/2}$. Part (iv) of that theorem is proved for a single split; the conditioning that it uses is not available for the average, in which a unit is a proxy unit in some splits and a control unit in others, and we have not extended it.

Finally, let $X_k$ be the linear term of split $k$. By Minkowski's inequality, $\mathrm{sd}(\sum_kX_k/12)\le\sum_k\mathrm{sd}(X_k)/12$, and the standard error of split $k$ is consistent for $\mathrm{sd}(X_k)$ in the regime concerned, which proves the last statement. The inequality is strict, and typically far from equality, because two splits with different control groups have nearly uncorrelated linear terms in the unit dimension.

\section{The fallback weights}\label{app:fallback}

\subsection{The fallback weights are functions of the first proxy cells}

The fallback weights $\omega^{\rm S}$ and $\lambda^{\rm S}$ are defined by (\ref{eq:w}) and (\ref{eq:l}).

\begin{lemma}\label{le:kkt}
Let $g(x;\kappa,\varrho)=\max(0,\kappa+\varrho^\T x)$. If $\zeta_U>0$, the solution of (\ref{eq:w}) satisfies $N_0\omega^{\rm S}_i=g(Z^+_i;\hat\kappa_U,\hat\varrho_U)/\{N_0^{-1}\sum_{j\in\cC}g(Z^+_j;\hat\kappa_U,\hat\varrho_U)\}$, where $(\hat\kappa_U,\hat\varrho_U)$ are functions of the cells $(\cC\cup\cT)\times\mathcal B_Z$. If $\zeta_T>0$, the solution of (\ref{eq:l}) satisfies the same representation in terms of $Z^+_t$, with coefficients that are functions of the cells $\mathcal H_Z\times(\cO\cup\cM)$.
\end{lemma}

\paragraph{Proof.} For given $\omega$ the minimizing $\omega_0$ centres the residuals over $\mathcal B_Z$. With $\dot y_t$ the mean outcome of the treated units in period $t$ and $\dot X_{tj}=Y_{jt}$, both centred over $t\in\mathcal B_Z$, (\ref{eq:w}) becomes $\|\dot y-\dot X\omega\|^2+\zeta_U^2|\mathcal B_Z|\,\|\omega\|^2$ over the simplex, which is strictly convex and has a unique minimizer. With multiplier $\nu$ for the constraint that the weights sum to one and $\delta_j\ge0$ for $\omega_j\ge0$, the Karush--Kuhn--Tucker conditions are $-2\dot x_j^\T(\dot y-\dot X\omega)+2\zeta_U^2|\mathcal B_Z|\,\omega_j-\nu-\delta_j=0$ and $\delta_j\omega_j=0$, where $\dot x_j$ is the $j$th column of $\dot X$. Let $\hat\varrho_U=2(\dot y-\dot X\omega^{\rm S})$. If $\omega^{\rm S}_j>0$ then $2\zeta_U^2|\mathcal B_Z|\,\omega^{\rm S}_j=\nu+\dot x_j^\T\hat\varrho_U$, and if $\omega^{\rm S}_j=0$ then $\nu+\dot x_j^\T\hat\varrho_U=-\delta_j\le0$; hence $\omega^{\rm S}_j$ is proportional to $\max(0,\nu+\dot x_j^\T\hat\varrho_U)$. The residuals sum to zero over $\mathcal B_Z$, so that $\dot x_j^\T\hat\varrho_U=\hat\varrho_U^\T Z^+_j$, and the constant follows because the weights sum to one. The time weights are treated in the same way, with the units of $\mathcal H_Z$ in place of the periods of $\mathcal B_Z$.

Given $(\eta_i,\xi)$, $Z^+_i$ is a function of the noise of unit $i$ in $\mathcal B_Z$, and given $(\xi_t,\eta,A)$, $Z^+_t$ is a function of the noise of the units of $\mathcal H_Z$ in period $t$. By Assumptions~\ref{as:U}(b) and~\ref{as:T}(b) they are independent of the noise that enters the contrast and the second proxies. The proofs of Theorems~\ref{th:NT}, \ref{th:N} and~\ref{th:T} in Appendix~\ref{app:proofs} use the first proxies only through this property and through Assumption~\ref{as:R}, and therefore apply to weights of the form $q_U(Z^+_i;\hat\theta_U)/N_0$ and $q_T(Z^+_t;\hat\theta_T)/T_0$, in particular to the fallback weights, whose parameters are $(\hat\kappa_U,\hat\varrho_U)$ and $(\hat\kappa_T,\hat\varrho_T)$. The proof of Proposition~\ref{prop:anyweights} in Appendix~\ref{app:anyweights} requires only that the weights be functions of the first proxy cells, up to parameters that converge, and that they satisfy the condition on their sums of squares stated there; it therefore covers the fallback weights and the proxy weights, and any rule that chooses between them. In the implementation $\zeta_T$ takes the small value used by \citet{ark2021}, for which the solution of (\ref{eq:l}) may not be unique; the representation of Lemma~\ref{le:kkt} is not needed for Proposition~\ref{prop:anyweights}.

\paragraph{The variance with fallback weights.} Let a direction use the fallback weights and suppose that the outcome bridge is correct. Given the components and the first proxy cells, the weights of that direction are fixed, and by the calculation in the proof of Proposition~\ref{prop:anyweights} the residuals $Y_{it}-h(W_i,W_t;\Theta^\dagger)$ of the contrast have conditional means that are additive in the unit and the period, which the weights remove. The error of the estimator is then a sum of terms with conditional mean zero, the totals (\ref{eq:totals}) without the terms for the estimation of the weights are its contributions by unit and by period, and their empirical variance estimates the conditional variance. When only the weights of that direction are correct, the estimation of $(\hat\kappa_U,\hat\varrho_U)$ contributes a further term, which the variance estimator of the main text omits. Appendix~\ref{sec:fixedw} shows that under the default rule, in which the fallback weights are used only in a direction that is held fixed, no such term arises.

\subsection{Weights of a direction that is held fixed}\label{sec:fixedw}

Theorem~\ref{thm:clt} is stated for nuisance estimators that solve equations of the form (\ref{eq:ee}), which the fallback weights do not, and the totals (\ref{eq:totals}) then omit the term for the estimation of those weights. This subsection shows that under the default rule no such term is needed, and states when one would be.

\begin{proposition}[Weights of a direction that is held fixed]\label{pr:fixedw}
(a) Let $N_0$ and $N_1$ increase with the periods fixed, let the unit weights and the bridge solve the first and third equations of (\ref{eq:ee}), and let the time weights be any weights that sum to one and are functions of the outcomes of the proxy units, such as the fallback time weights. Then, under its conditions on the unit direction and the outcome bridge, the conclusions of Theorem~\ref{thm:clt}(i) hold, with unit totals $a_i=\pi^\omega_iR_i-H_\Theta^\T J_\Theta^{-1}\sum_t\Phi_{\Theta,it}-H_U^\T J_U^{-1}\Phi_{U,i}$ that contain no term for the time weights.

(b) Let $T_0$ and $T_1$ increase with the units fixed, let the time weights and the bridge solve the second and third equations of (\ref{eq:ee}), and let the unit weights be any weights that sum to one and are functions of the outcomes in the proxy blocks, such as the fallback unit weights. Then, under its conditions on the time direction and the outcome bridge, the conclusions of Theorem~\ref{thm:clt}(ii) hold, with period totals that contain no term for the unit weights.

(c) In (a), let $\bar\tau$ be the average over the twelve splits and suppose that the conditions of Theorem~\ref{thm:cf} hold, with the unit direction or the outcome bridge correct for all time weights and loadings in a neighbourhood of their limits. Then its conclusions hold for $\bar\tau$ with the totals of (a).
\end{proposition}

\paragraph{Proof.} (a) The proof of Theorem~\ref{thm:clt}(i) conditions on the time components and on the outcomes of the proxy units, given which the time weights are fixed; it uses the time weights in no other way, and its expansion is over the units of the contrast alone. The centre is $\tau_U$ when the unit direction is correct, by Theorem~\ref{th:N}, which allows any such time weights, and when the outcome bridge is correct, by Proposition~\ref{prop:anyweights}. (b) Exchange units and periods: the fallback unit weights are functions of the cells $(\cC\cup\cT)\times\mathcal B_Z$, which are fixed given the outcomes in the proxy blocks. (c) In the proof of Theorem~\ref{thm:cf}(i) the time weights enter through $\vartheta$, and their estimation drops out because $E\{S_k(\vartheta)\mid \xi\}=0$ for all $\vartheta$ near its limit. This holds under either condition, since the centre is then $\tau_U$ for any time weights. The fallback time weights minimize a convex criterion that is an average over the units of $\mathcal H_Z$ and whose minimizer is of fixed dimension; they converge at the rate $N^{-1/2}$ when the minimizer of the limiting criterion is unique.

Under the default rule the fallback weights are used only in a direction with fewer than 20 control units or periods, which the limits of the main text hold fixed, so that Proposition~\ref{pr:fixedw} applies and the variance estimator of the main text needs no correction. The designs of Table~\ref{tab:tripsim} with one large dimension are of this kind: the direction that is not large uses the fallback weights, and in the four designs in which the outcome bridge is wrong and consistency rests on the weights of the large direction the interval covers in 95 to 98\% of samples.

A correction would be needed only if the fallback weights were used in a direction that increases and consistency rested on them. The fallback weights balance earlier outcomes and are not in general a weighting bridge (Proposition~\ref{prop:earlier}), so that this is not a route to consistency. If it is wanted, Lemma~\ref{le:kkt} puts the fallback unit weights in the form (\ref{eq:ee}) when the number of periods in $\mathcal B_Z$ is fixed: with $\dot Z_i$ the outcomes of unit $i$ in $\mathcal B_Z$ centred over the block, $q_i(\kappa,\varrho)=\max(0,\kappa+\varrho^\T\dot Z_i)$ and $c_N=\zeta_U^2|\mathcal B_Z|/N_0$, the parameter $(\hat\kappa_U,\hat\varrho_U)$ solves $\sum_i\Phi_{U,i}(\kappa,\varrho)=0$ with
\[
\Phi_{U,i}(\kappa,\varrho)=\frac{1-A_i}{N_0}\begin{pmatrix}q_i-1\\ -q_i\dot Z_i\end{pmatrix}+\frac{A_i}{N_1}\begin{pmatrix}0\\ \dot Z_i\end{pmatrix}-\frac1{N_0+N_1}\begin{pmatrix}0\\ c_N\varrho\end{pmatrix},
\]
which is differentiable except where $q_i=0$, with derivative of $q_i$ equal to $1(q_i>0)(1,\dot Z_i^\T)$, and the third term of (\ref{eq:cell}) is formed from it as for the proxy weights. We have not implemented this term.

\section{The scores of the unit proxies}\label{sec:scores}
In the main text the unit proxies are the $r$ combinations of a unit's outcomes in a block that best predict, among the proxy units, their outcomes in the periods outside the two blocks; they are obtained by a reduced-rank regression \citep{izenman1975} of those outcomes on the outcomes in the block, fitted to the proxy units $\mathcal H_Z\cup\mathcal H_W$ alone, so that the proxies remain functions of cells outside the contrast. The regression is on the leading $q$ principal components of the block, where $q$ is the number of periods in the block or a tenth of the number of proxy units if that is smaller, and at least $r$. With many proxy units this is the regression on the whole block; with few it guards against overfitting, and when $q=r$ the scores are those on the leading singular vectors. In the calibrated designs with 600 units of Section~\ref{sec:calib}, with and without noise added to the proxy cells, these scores gave a root mean square error smaller than that of the scores on the leading right singular vectors of the block, by up to a half, or equal to it, with coverage that was similar or higher; in the other designs the two differed little. Blocks made of alternate periods, in place of consecutive ones, raise the strength statistic several-fold, but they place every period of one proxy next to a period of the other, and the proxy conditions require the errors of the two to be independent, which serial correlation of the errors would violate. The main text therefore uses consecutive blocks.

\section{Balancing earlier outcomes with a fixed number of periods}\label{sec:earlier}

\paragraph{Proof of Proposition~\ref{prop:earlier}.} Expectations are given the time components throughout, and $\ell=dG_1/dG_0$. By Assumption~\ref{as:U}(a) the conditional law of the noise of unit $i$ given $\eta_i$ is the same in the two groups, so that the conditional law of $Y^-_i$ given $\eta_i$ does not depend on $A_i$.

(a) By the definition of $\ell$, $E_1\{\phi(\eta_i)\}=E_0\{\ell(\eta_i)\phi(\eta_i)\}$, and by iterated expectations $E_0\{q(Y^-_i)\phi(\eta_i)\}=E_0\{\bar q(\eta_i)\phi(\eta_i)\}$, so that the difference is $E_0\{(\ell-\bar q)\phi\}$. Since $E_0(\bar q^2)\le E_0(q^2)<\infty$, the function $\ell-\bar q$ is square integrable under $G_0$, and $E_0\{(\ell-\bar q)\phi\}$ vanishes for every square-integrable $\phi$ if and only if $\bar q=\ell$ almost surely.

(b) For bounded $b$,
\begin{align*}
E_1\{b(Y^-_i)\}&=E_1[E\{b(Y^-_i)\mid\eta_i\}]=E_0[\ell(\eta_i)E\{b(Y^-_i)\mid\eta_i\}]\\
&=E_0\{\ell(\eta_i)b(Y^-_i)\}=E_0[E_0\{\ell(\eta_i)\mid Y^-_i\}b(Y^-_i)],
\end{align*}
so that the balancing condition gives $q(Y^-_i)=E_0\{\ell(\eta_i)\mid Y^-_i\}$ almost surely: $q$ is the density ratio of the earlier outcomes between the two groups. Hence
\[
E_0(\ell\,\bar q)=E_0\{\ell(\eta_i)q(Y^-_i)\}=E_0[E_0\{\ell(\eta_i)\mid Y^-_i\}^2]\le E_0(\ell^2),
\]
with equality if and only if $\ell(\eta_i)=E_0\{\ell(\eta_i)\mid Y^-_i\}$ almost surely. If $\bar q=\ell$, then $E_0(\ell\,\bar q)=E_0(\ell^2)$, so that equality holds and $\ell(\eta_i)$ is almost surely a function of $Y^-_i$. Conversely, if $\ell(\eta_i)=\rho(Y^-_i)$ almost surely, then $q=\rho$ and $\bar q(\eta)=E_0\{\ell(\eta_i)\mid\eta_i=\eta\}=\ell(\eta)$.

(c) Suppose that $\ell(\eta_i)=\rho(Y^-_i)$ almost surely given $A_i=0$, and that given $\eta_i=\eta$ the vector $Y^-_i$ has a density $f(y\mid\eta)$ with respect to a measure $\nu$ that is positive for all $y$ and $\eta$. The joint law of $(\eta_i,Y^-_i)$ given $A_i=0$ then has a positive density with respect to $G_0\times\nu$, so that $\ell(\eta)=\rho(y)$ for almost all $(\eta,y)$ with respect to $G_0\times\nu$. By Fubini's theorem there is a value $y$ for which $\ell(\eta)=\rho(y)$ for $G_0$-almost all $\eta$. Thus $\ell$ is constant, and since $E_0(\ell)=1$ it equals one, that is, $G_1=G_0$.

\paragraph{Consequence for estimators.} Consider an estimator of the form (\ref{eq:tau}) with no outcome model, unit weights $\omega_j=q(Y^-_j;\hat\theta)/\sum_{k\in\cC}q(Y^-_k;\hat\theta)$ in which $\hat\theta$ converges in probability and the limit $q$ of $q(\cdot\,;\hat\theta)$ has $E_0\{q(Y^-_i)\}=1$, and any time weights that sum to one. Let the untreated mean be $\mu_0(\eta_i,\xi_t)+\phi(\eta_i)1(t\in\cM)$. The term $\phi(\eta_i)1(t\in\cM)$ does not affect the outcomes before the date, and hence does not affect the weights; since the periods after the date have total weight one and the term vanishes before the date, it contributes $N_1^{-1}\sum_{i\in\cT}\phi(\eta_i)-\sum_{j\in\cC}\omega_j\phi(\eta_j)$ to the estimator, whatever the time weights. By the law of large numbers and part (a) this converges to $E_0\{(\ell-\bar q)\phi\}$, which is therefore added to the limiting error of the estimator for the panel without the term. Kernel weights centred at each treated unit give, when averaged over the treated units, weights of this form; as their bandwidth decreases the estimator approaches matching on the earlier outcomes, for which $q$ is the density ratio of part (b).

\section{Designs of the simulations}\label{sec:cfsim}

\paragraph{Three regimes and three working models.} Unit components $\eta_i$ are bivariate, each coordinate normal with mean one and standard deviation 0.5, and a unit is treated with probability $\mathrm{expit}\{-1.3+1.5(\eta_{i1}-1)-(\eta_{i2}-1)\}$, to which $2.5(\eta_{i1}-1)^2-0.6$ is added inside the bracket when the unit weights are to be wrong. Time components $\xi_t$ are bivariate normal with mean one and unit variance before the date; after it the mean shifts by $(0.8,-0.6)$ and, when the time weights are to be wrong, the deviations from the mean are multiplied by $1.7$ and $0.5$. The untreated outcome is $L_{it}=\alpha_i+\beta_t+S_{it}+0.3\,\varepsilon_{it}$ with $S_{it}=\eta_i^\T \xi_t/3$ and standard normal $\alpha_i$, $\beta_t$ and $\varepsilon_{it}$, independent across cells; when the outcome model is to be wrong, $0.75(S_{it}-2/3)^2$ is added. The effect is zero. The proxies are computed from $L$, as described in Section~\ref{sec:layout} with $r=2$, so that they are linear in the components with normal noise. Weak proxies are obtained by adding to the cells from which the proxies are computed normal noise with standard deviation $c$ times that of the outcome noise.

\paragraph{Results for the three regimes.} Table~\ref{tab:tripsim} gives the results. The first panel has 2000 units, with eight periods in each proxy block, four in $\cO$ and two in $\cM$; the second has 50 units, with 40 periods in each proxy block, 240 in $\cO$ and 120 in $\cM$; and the third has 600 units, with 20 periods in each proxy block, 100 in $\cO$ and 50 in $\cM$. In the panel with 50 units the unit direction uses the fallback weights, because each split has about 12 control units, and the correctness of the proxy unit weights then plays no part; a panel with fewer than three control units left for the contrast, 4 to 7\% of the panels drawn, is drawn again. In the designs that satisfy the conditions for consistency, the mean length of the interval is between 0.86 and 1.24 times $3.92$ standard deviations of the estimate. The Monte Carlo standard errors of the biases are at most 0.004.

To isolate the outcome route, we also computed (\ref{eq:est2}) with fallback weights in both directions, whatever the strength of the proxies, with and without the bridge. With both sets of proxy weights misspecified and the outcome model correct, the bias without the bridge was 0.053, 0.039 and 0.009 in the three panels, and with the bridge 0.018, 0.013 and 0.001; the bias that remains arises where one direction has few periods or units from which to fit the bridge. When the outcome model was also misspecified the bridge did not reduce the bias, as expected.

We also weakened the proxies, by adding noise to the cells from which they are computed. With leading strength statistics of about 10 or below, the bias of TRIP was 0.03 to 0.16 and its intervals covered in at most 78\% of samples, and in almost none in the least favourable design; synthetic difference-in-differences on the whole panel, which uses the cells of the contrast, to which no noise was added, had bias of about 0.01. Neither the weights nor the outcome model can recover information that the proxy cells do not contain, and a small strength statistic is a warning that the interval of TRIP should not be relied upon. Finally, when the time components and the noise of the panel with many periods follow first-order autoregressions, the interval that ignores the dependence undercovers, and the estimator of \citet{neweywest} applied to the period totals restores most of the coverage.

\paragraph{Many units calibrated to the state panel.} The unemployment panel of the 50 states is fitted by a two-way model plus a term of rank four, $\alpha_i+\beta_t+\Lambda_i^\T f_t$ with an intercept, and the residuals by an autoregression of order two. A panel of $N$ units, as counties within states, draws $(\alpha_i,\Lambda_i)$ from a normal kernel estimate of the 50 fitted values, with bandwidth $1.06\,\hat\sigma N_s^{-1/5}$ in each coordinate, and keeps the fitted $\beta_t$, $f_t$ and noise process. Units are treated from 2009 with log odds $\log(1/3)+z_i$, where $z_i$ is the standardized first coordinate of $\Lambda_i$. In the shock scenario the untreated outcome gains, from 2009, $-\sigma_L(z_i^2-1)$, where $\sigma_L$, equal to 0.98 percentage points, is the standard deviation of the fitted interaction term. The blocks are 1979 to 1992 and 1993 to 2004, $\cO$ is 2005 to 2008, and the untreated units are divided into three groups as in the main text; synthetic difference-in-differences uses all periods before 2009 and the jackknife variance.

\paragraph{Panels of states and countries.}

For each of two panels, the states (unemployment rates of the Current Population Survey) and the countries (log output per head from the Penn World Table), the untreated outcome is replaced by $F_{it}+c\,e_{it}$, where $F$ is the fit of a two-way model plus a rank-four term to the panel, and $e_{it}$ follows, independently across units, an autoregression of order two whose coefficients and innovation variance are estimated from the residuals: $(\phi_1,\phi_2)=(-0.020,-0.009)$ and $\sigma=0.0096$ for the states, and $(0.797,-0.235)$ and $\sigma=0.038$ for the countries; $c=1$, or $c=2$ for doubled noise. A unit is treated from the date with probability given by a logistic function of the first left singular vector $z_i$ of $F$, standardized, with the share of treated units of the placebo panels; in the nonlinear scenario the log odds are $0.5z_i+z_i^2-1$. The effect is zero. TRIP is computed as in the main text, and synthetic difference-in-differences is fitted to the whole panel, with the jackknife variance with the weights held fixed \citep[][Algorithm 3]{ark2021}.

\paragraph{The triply robust panel estimator.} In Table~\ref{tab:calib} the triply robust panel estimator is tuned by the adaptive placebo cross-validation of the package \texttt{trop} of its authors (version 0.1.11), which treats single control units as treated in turn. It is applied once in each design, to the untreated units of a pilot panel that is not among the replications, with 100 placebo units, five values of each parameter and their rules for extending and refining the grid; as in their simulations the panel is scaled to unit standard deviation. The interval uses the standard error of their bootstrap, which resamples treated and untreated units separately, with 100 samples and the tuning values held fixed. The estimator minimizes a weighted least-squares criterion with a nuclear-norm penalty. We computed the minimizer with an accelerated proximal gradient algorithm, which is much faster than the general solver used in the package in panels of this size and agreed with it to within 0.0002 standard deviations of the outcome in the comparisons that we made with a positive penalty; a penalty of zero, for which the minimizer is not unique, was replaced by 0.001. Table~\ref{tab:calibtrop} gives the tuning values chosen, the bias, the coverage of the percentile interval as well, and the smallest root mean square error over other tuning values that we tried in the same designs. That error is at most 19\% below the error at the tuning values chosen by cross-validation, and with many units it is still at least 2.8 times that of TRIP, so that the choice of the tuning values does not explain the differences with many units in Table~\ref{tab:calib}.

\begin{table}[h]
\caption{The triply robust panel estimator in the calibrated designs of Table~\ref{tab:calib}: tuning values $(\lambda_{\rm unit},\lambda_{\rm time},\lambda_{\rm nn})$ chosen by cross-validation, for the outcome scaled to unit standard deviation; root mean square error (RMSE) and bias over 500 replications; coverage (\%) of the 95\% interval based on the bootstrap standard error (SE) and of the percentile interval (Pct), over 500 replications, or 200 where the fits are slow (600 units, or penalty zero); and the smallest root mean square error over a number of other tuning values, with 60 to 500 replications. In percentage points except for the countries}\label{tab:calibtrop}
\centering\footnotesize
\begin{tabular}{llrrrrrr}
 & & & & \multicolumn{2}{c}{Coverage} & \multicolumn{2}{c}{Other values}\\
 & Tuning values & RMSE & Bias & SE & Pct & RMSE & Tried\\[3pt]
600 units, as fitted & (3.5, 0, 1) & 0.44 & $-$0.43 & 0 & 0 & 0.39 & 3\\
600 units, nonlinear shock & (3.5, 0, 2) & 1.08 & $-$1.07 & 0 & 0 & 0.87 & 3\\
200 units, as fitted & (1.5, 0.0625, 1) & 0.43 & $-$0.41 & 3 & 2 & 0.41 & 34\\
States, as fitted & (0, 0.25, 0) & 0.48 & $-$0.42 & 54 & 42 & 0.46 & 15\\
States, noise doubled & (0.25, 0.25, 0.25) & 0.72 & $-$0.64 & 48 & 45 & 0.60 & 15\\
States, nonlinear selection & (0.25, 0.0625, 1) & 0.42 & $-$0.35 & 72 & 65 & 0.40 & 15\\
Countries, as fitted & (20, 4, 0.0625) & 0.082 & 0.067 & 85 & 81 & 0.090 & 14\\
Countries, noise doubled & (0, 2, 0.125) & 0.091 & 0.081 & 63 & 53 & 0.090 & 14\\
Countries, nonlinear selection & (8, 1, 0) & 0.065 & 0.050 & 98 & 89 & 0.069 & 14\\
\end{tabular}
\end{table}

\subsection{Weak proxies}\label{app:weakproxies}

Table~\ref{tab:weakreg} gives results in the designs of Section~\ref{sec:threelim} with noise added to the cells of the proxy blocks to weaken the proxies. The leading strength statistic of the unit proxies is about 2 in most cases. The intervals of TRIP then cover in few samples, and synthetic difference-in-differences on the whole panel, which uses the cells of the contrast, to which no noise was added, is far more accurate. TRIP does not give reliable inference with weak proxies, and the strength statistics are reported as a warning.

\begin{table}[h]
\caption{Weak proxies in the designs of Section~\ref{sec:threelim}, with all three working models correct or with the outcome model wrong, and noise of standard deviation $c=3$ or $10$ times that of the panel added to the proxy cells: median leading strength statistics, and bias, root mean square error (RMSE) and coverage (\%) of the 95\% interval for TRIP; bias and root mean square error of synthetic difference-in-differences on the whole panel (SDID); 150 replications}\label{tab:weakreg}
\centering\footnotesize\setlength{\tabcolsep}{3pt}
\begin{tabular}{llrr c rrr c rr}
 & & & & & \multicolumn{3}{c}{TRIP} & & \multicolumn{2}{c}{SDID}\\
Panel & Working models, $c$ & $F_{U1}$ & $F_{T1}$ & & Bias & RMSE & Cov & & Bias & RMSE\\[3pt]
Many periods & all correct, 3 & 2 & 12 & & 0.104 & 0.113 & 44 & & 0.011 & 0.020\\
 & all correct, 10 & 2 & 9 & & 0.132 & 0.143 & 32 & & 0.013 & 0.020\\
 & outcome wrong, 3 & 2 & 11 & & 0.128 & 0.153 & 58 & & 0.016 & 0.024\\
 & outcome wrong, 10 & 2 & 9 & & 0.153 & 0.171 & 45 & & 0.017 & 0.026\\
Many units and periods & all correct, 3 & 9 & 57 & & 0.028 & 0.044 & 68 & & 0.008 & 0.010\\
 & all correct, 10 & 2 & 9 & & 0.130 & 0.133 & 0 & & 0.007 & 0.010\\
 & outcome wrong, 3 & 10 & 56 & & 0.031 & 0.056 & 79 & & 0.009 & 0.012\\
 & outcome wrong, 10 & 2 & 9 & & 0.156 & 0.163 & 2 & & 0.008 & 0.012\\
\end{tabular}
\end{table}

\subsection{The benchmark designs of Arkhangelsky et al.}\label{sec:bench}
The estimators were applied to the placebo designs of \citet{ark2021}, which \citet{trop} also use. A panel is standardized and decomposed into a two-way term, an interaction term of rank four, and noise from a fitted autoregression of order two. Units are treated with probabilities given by a logistic regression of an observed policy indicator on the four unit loadings; at most ten units are treated, in the last ten periods, and the effect is zero. The panels are the 50 U.S. states from 1979 to 2018, with the log wage, hours or the unemployment rate as outcome, and 111 countries from 1960 to 2007, with log output. We use the code and data of the R package \texttt{synthdid}, and our implementation of synthetic difference-in-differences reproduces the results saved with that package (Table~\ref{tab:bench}, columns headed Arkhangelsky et al.). TRIP uses the 16 periods before the date for the states and the 20 periods before the date for the countries, in three blocks; synthetic difference-in-differences uses every period. With one treated unit the intervals are based on the placebo variance.

\begin{table}[h]
\caption{Benchmark designs of Arkhangelsky et al.\ (2021): root mean square error (RMSE) and bias, multiplied by 100, in units of the standard deviation of the outcome, and coverage (\%) and mean length of the 95\% interval; 1000 replications. PW is the estimator with proxy weights in both directions and no bridge. The columns headed Arkhangelsky et al.\ are the root mean square errors that those authors obtained, computed from the results distributed with their package \texttt{synthdid}; the last column is the root mean square error of the triply robust panel estimator (TROP) relative to that of synthetic difference-in-differences, as published by Athey et al.\ (2026, Table 1)}\label{tab:bench}
\centering\footnotesize\setlength{\tabcolsep}{2.2pt}
\begin{tabular}{l c rrrr c rr c rrrr c rrr c r}
 & & \multicolumn{4}{c}{TRIP} & & \multicolumn{2}{c}{PW} & & \multicolumn{4}{c}{Synthetic DiD} & & \multicolumn{3}{c}{Arkhangelsky et al.} & & TROP\\
 & & RMSE & Bias & Cov & Len & & RMSE & Cov & & RMSE & Bias & Cov & Len & & SDID & DiD & SC & & ratio\\[3pt]
Log wage, minimum wage & & 3.1 & 1.4 & 89 & 11.0 & & 3.4 & 85 & & 2.8 & 0.9 & 93 & 10.8 & & 2.8 & 4.9 & 3.7 & & 0.88\\
\quad gun law & & 2.3 & 0.2 & 96 & 9.8 & & 2.4 & 94 & & 2.5 & 0.8 & 93 & 9.6 & & 2.6 & 4.7 & 2.7 & & 0.87\\
\quad abortion law & & 2.5 & 0.7 & 93 & 9.8 & & 2.8 & 89 & & 2.4 & 0.3 & 94 & 9.5 & & 2.3 & 4.5 & 3.1 & & 0.88\\
\quad at random & & 2.4 & 0.0 & 95 & 9.7 & & 2.5 & 93 & & 2.4 & 0.0 & 93 & 9.4 & & 2.4 & 4.4 & 2.5 & & 0.89\\
Hours & & 20.7 & 12.3 & 91 & 74.0 & & 22.8 & 87 & & 19.5 & 11.3 & 88 & 64.5 & & 19.0 & 20.6 & 20.3 & & 0.84\\
Unemployment rate & & 19.4 & 7.4 & 94 & 81.3 & & 21.4 & 91 & & 18.0 & 9.2 & 87 & 61.7 & & 19.1 & 35.3 & 18.4 & & 0.95\\
One period after the date & & 5.9 & 3.5 & 88 & 19.4 & & 5.5 & 89 & & 5.0 & 1.9 & 93 & 19.0 & & 5.0 & 7.0 & 5.9 & & 0.94$^\dagger$\\
One treated unit$^\ast$ & & 7.1 & 1.2 & 92 & 25.3 & & 7.4 & 94 & & 6.8 & 0.3 & 94 & 25.9 & & 6.3 & 12.6 & 7.2 & & 0.99$^\dagger$\\
One treated unit, one period$^\ast$ & & 11.9 & 1.7 & 94 & 45.7 & & 11.5 & 94 & & 11.4 & 0.7 & 94 & 44.8 & & 11.2 & 15.3 & 12.4 & & 0.99$^\dagger$\\
200 units & & 1.5 & -0.1 & 95 & 6.3 & & 1.7 & 95 & & 1.4 & 0.0 & 94 & 5.8 & & 1.5 & 2.9 & 1.7 & & 1.02$^\dagger$\\
400 units & & 1.1 & 0.0 & 95 & 4.5 & & 1.3 & 93 & & 1.0 & -0.1 & 96 & 4.1 & & 1.0 & 2.0 & 1.4 & & 1.14$^\dagger$\\
Countries, democracy & & 3.2 & 0.3 & 95 & 12.9 & & 3.1 & 93 & & 3.2 & -0.2 & 95 & 12.6 & & 3.1 & 19.7 & 3.8 & & 0.69\\
\quad education & & 3.2 & 0.5 & 94 & 12.3 & & 3.1 & 92 & & 3.1 & -0.6 & 94 & 11.9 & & 3.0 & 17.2 & 5.3 & & 0.66\\
\quad at random & & 4.5 & -0.2 & 95 & 17.3 & & 4.4 & 94 & & 3.8 & 0.1 & 96 & 16.1 & & 3.7 & 12.9 & 4.6 & & 0.76\\
\end{tabular}
\par\smallskip{\footnotesize DiD, difference-in-differences; SDID, synthetic difference-in-differences; SC, synthetic control. Rows 1 to 11 are for the states, with the log wage as outcome and the minimum wage as indicator unless stated; rows 12 to 14 are for the countries. $^\ast$Placebo intervals, 400 replications. $^\dagger$Not reported by Athey et al.; computed with their package, with the tuning values selected by their cross-validation in the baseline design, on 1000 replications, or 250 and 100 for the designs with 200 and 400 units.}
\end{table}

The root mean square error of TRIP is smaller than that of synthetic difference-in-differences in 2 of the 14 designs and between 9\% smaller and 19\% larger overall; the largest differences are for the design with one period after the date and the countries with treatment at random. The interval of TRIP covers in 88 to 96\% of samples, and that of synthetic difference-in-differences in 87 to 96\%. The estimator with proxy weights in both directions does worse than TRIP in the panels of states, because 13 control units are too few to estimate the unit weights: in the baseline design they contribute a bias of 1.7 and the coverage falls to 85\%. With 200 or 400 units, and for the countries, TRIP uses the proxy unit weights.

In the panels of states TRIP is synthetic difference-in-differences within the layout, and what it loses relative to synthetic difference-in-differences on the whole panel is the cost of reserving cells for proxies. The triply robust panel estimator is the most accurate in these designs: in the nine common to the two papers, \citet{trop} report root mean square errors 5 to 34\% below those of synthetic difference-in-differences, and with the package \texttt{trop} of its authors (version 0.1.11) and tuning values chosen by their placebo cross-validation on a pilot panel, with a coarser grid than their default, we obtained 2.6 in the baseline design, against 2.8 for synthetic difference-in-differences, in agreement with their result. In the five designs that they do not report, its root mean square error with the same tuning values is 0.94 to 1.14 times that of synthetic difference-in-differences.

\section{School openings}\label{sec:schools}
\paragraph{Data.} The data are those of the replication repository of \citet{cks2021}: cumulative cases of COVID-19 by county and day, from \emph{The New York Times}; the opening date, teaching mode and enrolment of school districts in the autumn of 2020; and county characteristics. A district is assigned to the county of its office by the file of the National Center for Education Statistics included in the repository, which is simpler than the assignment used by the authors, and a county is classed as opening fully in person, or with remote teaching only, when districts with more than half of its enrolment did so; counties in which the mode of more than half of the enrolment is unknown are left out. This gives 506 counties in person and 529 remote; the 495 in person that opened by 14 September are used. Weeks begin on Mondays, and weekly new cases are differences of cumulative cases, with negative differences, which arise from corrections, set to zero. The covariates added to both unit proxies are the logarithm of population, the logarithm of one plus population density, median age, the proportion who report always wearing a mask, the logarithm of the ratio of Democratic to Republican votes in 2016 and the rural--urban continuum code, each standardized. In the placebo in space, a county with remote teaching is drawn as opening in person with the probability of a logistic model fitted to the real comparison, with the mean outcome in the first block, its change to $\cO$ and the logarithm of population as covariates, rescaled so that a quarter are drawn on average and truncated to lie between 0.02 and 0.9. The estimate of TRIP is the median over 30 random divisions of the untreated counties into the three roles. The leading strength statistic of the time proxies is 35, but with five periods in $\cO$ the time direction uses the fallback weights.

\paragraph{The triply robust panel estimator.} The estimator was computed with the package of its authors for 13 values of $(\lambda_{\rm unit},\lambda_{\rm time},\lambda_{\rm nn})$. Its mean error over the first 40 placebo draws in space depends strongly on the unit penalty: (0, 0, $\infty$) 0.62, (0.5, 0, $\infty$) 0.54, (2, 0, $\infty$) 0.37, (0.5, 0.5, $\infty$) 0.47, (0.5, 0, 0.5) 0.59, (2, 0.5, 0.5) 0.40, (5, 0, $\infty$) 0.25, (10, 0, $\infty$) 0.07, (20, 0, $\infty$) $-$0.13, (5, 0.5, $\infty$) 0.30, (10, 0.5, $\infty$) $-$0.03, (5, 2, $\infty$) 0.05, (10, 0, 0.5) 0.03. The values with the smallest root mean square, $(5, 2, \infty)$, were used for Table~\ref{tab:schools}, where the standard errors are from a bootstrap over counties and the placebo in space is from 100 draws with 25 bootstrap samples in each; they are chosen on the draws on which the estimator is then assessed, which favours it. Its placebo in time at these values, $-$0.25 with bootstrap standard error 0.09, is 2.8 standard errors from zero.


\begin{thebibliography}{99}
\bibitem[Abadie et~al.(2010)]{abadie2010} Abadie, A., Diamond, A. \& Hainmueller, J. (2010). Synthetic control methods for comparative case studies: estimating the effect of California's tobacco control program. \textit{Journal of the American Statistical Association} \textbf{105}, 493--505.
\bibitem[Ahn et~al.(2013)]{als2013} Ahn, S. C., Lee, Y. H. \& Schmidt, P. (2013). Panel data models with multiple time-varying individual effects. \textit{Journal of Econometrics} \textbf{174}, 1--14.
\bibitem[Amjad et~al.(2018)]{amjad} Amjad, M., Shah, D. \& Shen, D. (2018). Robust synthetic control. \textit{J. Mach. Learn. Res.} \textbf{19}, 1--51.
\bibitem[Angrist \& Pischke(2009)]{angrist2009} Angrist, J. D. \& Pischke, J.-S. (2009). \textit{Mostly Harmless Econometrics}. Princeton: Princeton University Press.
\bibitem[Arkhangelsky \& Hirshberg(2023)]{ah2023} Arkhangelsky, D. \& Hirshberg, D. (2023). Large-sample properties of the synthetic control method under selection on unobservables. \textit{arXiv}: 2311.13575.
\bibitem[Arkhangelsky \& Imbens(2022)]{ai2022} Arkhangelsky, D. \& Imbens, G. W. (2022). Doubly robust identification for causal panel data models. \textit{Economet. J.} \textbf{25}, 649--74.
\bibitem[Arkhangelsky et~al.(2021)]{ark2021} Arkhangelsky, D., Athey, S., Hirshberg, D. A., Imbens, G. W. \& Wager, S. (2021). Synthetic difference-in-differences. \textit{American Economic Review} \textbf{111}, 4088--118.
\bibitem[Arkhangelsky et~al.(2024)]{aill2024} Arkhangelsky, D., Imbens, G. W., Lei, L. \& Luo, X. (2024). Design-robust two-way-fixed-effects regression for panel data. \textit{Quantitative Economics} \textbf{15}, 999--1034.
\bibitem[Athey \& Imbens(2025)]{ai2025} Athey, S. \& Imbens, G. (2025). Identification of average treatment effects in nonparametric panel models. \textit{arXiv}: 2503.19873.
\bibitem[Athey et~al.(2021)]{abdik} Athey, S., Bayati, M., Doudchenko, N., Imbens, G. \& Khosravi, K. (2021). Matrix completion methods for causal panel data models. \textit{Journal of the American Statistical Association} \textbf{116}, 1716--1730.
\bibitem[Athey et~al.(2026)]{trop} Athey, S., Imbens, G. W., Qu, Z. \& Viviano, D. (2026). Triply robust panel estimators. \textit{Journal of Applied Econometrics} \textbf{41}, 745--60.
\bibitem[Ben-Michael et~al.(2021)]{ascm} Ben-Michael, E., Feller, A. \& Rothstein, J. (2021). The augmented synthetic control method. \textit{Journal of the American Statistical Association} \textbf{116}, 1789--1803.
\bibitem[Borusyak et~al.(2024)]{bjs} Borusyak, K., Jaravel, X. \& Spiess, J. (2024). Revisiting event-study designs: robust and efficient estimation. \textit{Rev. Econ. Studies} \textbf{91}, 3253--3285.
\bibitem[Brown \& Butts(2025)]{brownbutts2025} Brown, N. L. \& Butts, K. (2025). Dynamic treatment effect estimation with interactive fixed effects and short panels. \textit{Journal of Econometrics} \textbf{250}, 106013.
\bibitem[Callaway \& Karami(2023)]{callawaykarami2023} Callaway, B. \& Karami, S. (2023). Treatment effects in interactive fixed effects models with a small number of time periods. \textit{Journal of Econometrics} \textbf{233}, 184--208.
\bibitem[Callaway \& Sant'Anna(2021)]{cs2021} Callaway, B. \& Sant'Anna, P. H. C. (2021). Difference-in-differences with multiple time periods. \textit{Journal of Econometrics} \textbf{225}, 200--230.
\bibitem[Cameron et~al.(2011)]{cgm2011} Cameron, A. C., Gelbach, J. B. \& Miller, D. L. (2011). Robust inference with multiway clustering. \textit{Journal of Business \& Economic Statistics} \textbf{29}, 238--249.
\bibitem[Chernozhukov et~al.(2018)]{chernozhukov2018} Chernozhukov, V., Chetverikov, D., Demirer, M., Duflo, E., Hansen, C., Newey, W. \& Robins, J. (2018). Double/debiased machine learning for treatment and structural parameters. \textit{Econometrics Journal} \textbf{21}, C1--C68.
\bibitem[Chernozhukov et~al.(2021)]{cks2021} Chernozhukov, V., Kasahara, H. \& Schrimpf, P. (2021). The association of opening K--12 schools with the spread of COVID-19 in the United States: county-level panel data analysis. \textit{Proceedings of the National Academy of Sciences} \textbf{118}, e2103420118.
\bibitem[Cui et~al.(2024)]{cui2024} Cui, Y., Pu, H., Shi, X., Miao, W. \& Tchetgen Tchetgen, E. (2024). Semiparametric proximal causal inference. \textit{Journal of the American Statistical Association} \textbf{119}, 1348--59.
\bibitem[de Chaisemartin \& D'Haultf\oe uille(2023)]{dcdh2023} de Chaisemartin, C. \& D'Haultf\oe uille, X. (2023). Two-way fixed effects and differences-in-differences with heterogeneous treatment effects: a survey. \textit{Economet. J.} \textbf{26}, C1--C30.
\bibitem[Deaner(2018)]{deaner} Deaner, B. (2018). Proxy controls and panel data. \textit{arXiv}: 1810.00283.
\bibitem[Ferman \& Pinto(2021)]{fermanpinto} Ferman, B. \& Pinto, C. (2021). Synthetic controls with imperfect pretreatment fit. \textit{Quantitative Economics} \textbf{12}, 1197--221.
\bibitem[Ferman(2021)]{ferman2021} Ferman, B. (2021). On the properties of the synthetic control estimator with many periods and many controls. \textit{Journal of the American Statistical Association} \textbf{116}, 1764--72.
\bibitem[Gardner(2022)]{gardner} Gardner, J. (2022). Two-stage differences in differences. \textit{arXiv}: 2207.05943.
\bibitem[Ghassami et~al.(2022)]{ghassami2022} Ghassami, A., Ying, A., Shpitser, I. \& Tchetgen Tchetgen, E. (2022). Minimax kernel machine learning for a class of doubly robust functionals with application to proximal causal inference. In \textit{Proceedings of the 25th International Conference on Artificial Intelligence and Statistics}, \textit{Proceedings of Machine Learning Research} \textbf{151}, 7210--39.
\bibitem[Goodman-Bacon(2021)]{gb2021} Goodman-Bacon, A. (2021). Difference-in-differences with variation in treatment timing. \textit{Journal of Econometrics} \textbf{225}, 254--277.
\bibitem[Imbens et~al.(2021)]{ikm} Imbens, G., Kallus, N. \& Mao, X. (2021). Controlling for unmeasured confounding in panel data using minimal bridge functions: from two-way fixed effects to factor models. \textit{arXiv}: 2108.03849.
\bibitem[Imbens \& Viviano(2023)]{iv2023} Imbens, G. W. \& Viviano, D. (2023). Identification and inference for synthetic controls with confounding. \textit{arXiv}: 2312.00955.
\bibitem[Izenman(1975)]{izenman1975} Izenman, A. J. (1975). Reduced-rank regression for the multivariate linear model. \textit{J. Multivariate Anal.} \textbf{5}, 248--64.
\bibitem[Kallus et~al.(2021)]{kmu2021} Kallus, N., Mao, X., Uehara, M. \& Zhang, Z. (2021). Causal inference under unmeasured confounding with negative controls: a minimax learning approach. \textit{arXiv}: 2103.14029.
\bibitem[Liu et~al.(2024)]{lwx} Liu, L., Wang, Y. \& Xu, Y. (2024). A practical guide to counterfactual estimators for causal inference with time-series cross-sectional data. \textit{American Journal of Political Science} \textbf{68}, 160--176.
\bibitem[Mastouri et~al.(2021)]{mastouri2021} Mastouri, A., Zhu, Y., Gultchin, L., Korba, A., Silva, R., Kusner, M. J., Gretton, A. \& Muandet, K. (2021). Proximal causal learning with kernels: two-stage estimation and moment restriction. In \textit{Proceedings of the 38th International Conference on Machine Learning}, \textit{Proceedings of Machine Learning Research} \textbf{139}, 7512--23.
\bibitem[Mazumder et~al.(2010)]{mazumder} Mazumder, R., Hastie, T. \& Tibshirani, R. (2010). Spectral regularization algorithms for learning large incomplete matrices. \textit{J. Mach. Learn. Res.} \textbf{11}, 2287--2322.
\bibitem[Menzel(2021)]{menzel2021} Menzel, K. (2021). Bootstrap with cluster-dependence in two or more dimensions. \textit{Econometrica} \textbf{89}, 2143--88.
\bibitem[Meyer(1995)]{meyer1995} Meyer, B. D. (1995). Natural and quasi-experiments in economics. \textit{Journal of Business \& Economic Statistics} \textbf{13}, 151--61.
\bibitem[Miao et~al.(2018)]{miao2018} Miao, W., Geng, Z. \& Tchetgen Tchetgen, E. J. (2018). Identifying causal effects with proxy variables of an unmeasured confounder. \textit{Biometrika} \textbf{105}, 987--93.
\bibitem[Newey \& West(1987)]{neweywest} Newey, W. K. \& West, K. D. (1987). A simple, positive semi-definite, heteroskedasticity and autocorrelation consistent covariance matrix. \textit{Econometrica} \textbf{55}, 703--8.
\bibitem[Park \& Tchetgen~Tchetgen(2025)]{parktt} Park, C. \& Tchetgen Tchetgen, E. J. (2025). Single proxy synthetic control. \textit{Journal of Causal Inference}, doi: 10.1515/jci-2023-0079.
\bibitem[Park et~al.(2024)]{prt2024} Park, C., Richardson, D. B. \& Tchetgen Tchetgen, E. J. (2024). Single proxy control. \textit{Biometrics} \textbf{80}, ujae027.
\bibitem[Qiu et~al.(2024)]{qiu} Qiu, H., Shi, X., Miao, W., Dobriban, E. \& Tchetgen Tchetgen, E. (2024). Doubly robust proximal synthetic controls. \textit{Biometrics} \textbf{80}, ujae055.
\bibitem[Shi et~al.(2026)]{shi} Shi, X., Li, K. Q., Yu, M., Miao, W., Kuchibhotla, A. K., Hu, M. \& Tchetgen Tchetgen, E. J. (2026). Theory for identification and inference with synthetic controls: a proximal causal inference framework. \textit{Journal of the American Statistical Association}, doi: 10.1080/01621459.2026.2639734.
\bibitem[Singh(2020)]{singh2020} Singh, R. (2020). Kernel methods for unobserved confounding: negative controls, proxies, and instruments. \textit{arXiv}: 2012.10315.
\bibitem[Staiger \& Stock(1997)]{staigerstock} Staiger, D. \& Stock, J. H. (1997). Instrumental variables regression with weak instruments. \textit{Econometrica} \textbf{65}, 557--86.
\bibitem[Sun et~al.(2025)]{sxz2025} Sun, Y., Xie, H. \& Zhang, Y. (2025). Difference-in-differences meets synthetic control: doubly robust identification and estimation. \textit{arXiv}: 2503.11375.
\bibitem[Tchetgen Tchetgen \& VanderWeele(2012)]{ttvw2012} Tchetgen Tchetgen, E. J. \& VanderWeele, T. J. (2012). Robustness of measures of interaction to unmeasured confounding. \textit{COBRA Preprint Series}, Working Paper 89.
\bibitem[Tchetgen Tchetgen et~al.(2024)]{tt2024} Tchetgen Tchetgen, E. J., Ying, A., Cui, Y., Shi, X. \& Miao, W. (2024). An introduction to proximal causal inference. \textit{Statistical Science} \textbf{39}, 375--90.
\bibitem[van der Vaart(1998)]{vdv1998} van der Vaart, A. W. (1998). \textit{Asymptotic Statistics}. Cambridge: Cambridge University Press.
\bibitem[VanderWeele et~al.(2012)]{vmc2012} VanderWeele, T. J., Mukherjee, B. \& Chen, J. (2012). Sensitivity analysis for interactions under unmeasured confounding. \textit{Statistics in Medicine} \textbf{31}, 2552--2564.
\bibitem[Vansteelandt et~al.(2008)]{vvtr} Vansteelandt, S., VanderWeele, T. J., Tchetgen, E. J. \& Robins, J. M. (2008). Multiply robust inference for statistical interactions. \textit{Journal of the American Statistical Association} \textbf{103}, 1693--704.
\bibitem[Wang et~al.(2025)]{wcy2025} Wang, R., Chan, K. C. G. \& Ye, T. (2025). GMM with many weak moment conditions and nuisance parameters: general theory and applications to causal inference. \textit{arXiv}: 2505.07295.
\end{thebibliography}
\end{document}